\documentclass[11pt,a4paper]{article}

\usepackage{amssymb}
\usepackage{amsmath}
\usepackage{float}
\usepackage{url}
\usepackage{amsthm}
\usepackage[sort]{cite}
\usepackage[export]{adjustbox}
\usepackage{appendix}

\newtheorem{theorem}{Theorem}

\theoremstyle{remark}
\newtheorem{remark}{Remark}

\usepackage{dsfont}
\usepackage{xcolor}
\usepackage{graphicx}
\usepackage{bm}
\usepackage[margin=1in]{geometry}
\usepackage[colorlinks=true,citecolor=magenta,linkcolor=blue]{hyperref}

\newcommand{\be}{\begin{equation}}
\newcommand{\ee}{\end{equation}}
\newenvironment{equations}{\equation\aligned}{\endaligned\endequation}
\newcommand{\fer}[1]{(\ref{#1})}

\newcommand{\eq}{\mathrm{eq}}

\newcommand{\norm}[1]{\left\|#1\right\|}

\newcommand{\N}{\mathbb{N}}

\newcommand{\CC}{\mathcal{C}}

\title{Individual-based control of kinetic SIR-type epidemic models: containing infection heterogeneity}
\date{}

\author{Giorgio Martalò\thanks{\texttt{giorgio.martalo@unipv.it}} \\
{\small	Department of Mathematics ``F. Casorati''} \\
		{\small University of Pavia, Italy}
		\\\\
		Marco Menale\thanks{\texttt{marco.menale@unina.it}}\\
		{\small	Department of Mathematics and Applications} \\
		{\small University of Naples, Italy} \\
		\\
		Giuseppe Toscani\thanks{\texttt{giuseppe.toscani@unipv.it}}\\
		{\small	Department of Mathematics ``F. Casorati'', University of Pavia, Italy} \\
		\\
		 Mattia Zanella\thanks{\texttt{mattia.zanella@unipv.it}} \\
		{\small	Department of Mathematics ``F. Casorati''} \\
		{\small University of Pavia, Italy}}

\begin{document}
\maketitle
\begin{abstract}
We introduce a control framework for a recently developed kinetic model of SIR-type epidemics. In this model, transitions between compartments follow from elementary stochastic interactions between agents. The control, acting directly on these interactions, is designed to reproduce, at the observable level, classes of feedback controls that have been recently derived. In suitable parameters' regime, the model reduces to a system of Fokker–Planck equations whose moments up to second order evolve in closed form. We study two prototypical control strategies. We show that the control lowers the mean number of infectious individuals but changes the whole statistical distribution of the compartments. In particular, it reduces the variance and the skewness of the infectious population only when the control target is compatible with the available healthcare resources. We prove convergence of the solutions towards inverse Gamma equilibria. Finally, we calibrate the model on regional data from the first wave of COVID-19 in Italy.


\end{abstract}

\section{Introduction}
The mathematical description of the mechanisms underlying the spread of infectious diseases and the design of containment strategies to mitigate their impact are closely connected problems. While classical compartmental models provide an effective description of epidemic dynamics data \cite{hethcote2000,doi:10.1073/pnas.2004978117,giordano}, the incorporation of control mechanisms often relies on  assumptions concerning the dependence of the transmission rate on the evolution of the epidemic. At the individual level, however, the effectiveness of containment measures is closely related to their ability to modify the interactions among agents, whose frequency and intensity may exhibit substantial heterogeneity across the population \cite{brunekreef2025impact,10.1371/journal.pmed.0050074,10.1371/journal.pone.0133203,10.1371/journal.pcbi.1002673,zanella2021data,bondesan_MBE}. Understanding how these microscopic mechanisms translate into effective control strategies at the macroscopic level represents a relevant challenge in mathematical epidemiology. 

In particular, containment strategies based on the limitation of social contacts can be formulated in terms of control actions aimed at reducing the transmission of the disease, while balancing the social costs of the intervention. Within the framework of classical SIR-type compartmental models, this problem can be addressed by introducing suitable control variable $u\in \mathcal U$, being $\mathcal U$ the set of admissible controls, solution to an optimisation problem
\[
\min_{u\in \mathcal U} \int_0^T \psi(I(t))dt +\dfrac{\nu}{2} \int_0^T |u|^2dt,
\]
subject to  the evolution of the epidemic provided by 
\begin{equation}
\label{eq:SIR_control}
\begin{split}
\dfrac{d}{dt}S(t)&= -\left(\beta - u\right)S(t)I(t) + \alpha R(t), \\
\dfrac{d}{dt}I(t) &= \left(\beta - u\right)S(t)I(t) - \gamma I(t),\\
\dfrac{d}{dt}R(t) &= \gamma I(t) - \alpha R(t),
\end{split}
\end{equation}
where $S(t)$, $I(t)$ are the fraction of individuals in susceptible and infected compartments, respectively, $\nu>0$ is a penalisation coefficient, $\beta>0$ is the baseline transmission rate and $\gamma>0$ is the recovery rate and where $\psi:[0,1]\to \mathbb R^+$ is the so-called perception function. Typical choices of such function are $\psi(x) = x^p$, for which $p=1$ indicates the real estimation in the number of infected, while, for any $p>1$, the cost underestimates the number of infected.  In this direction, we mention the optimal control approach presented in \cite{albi2021control,LEE2010136} and the references therein. Within an instantaneous control approach, in \cite{albi2021control} it has been explicitly derived the feedback control 
\begin{equation}
\label{eq:feedback}
\begin{split}
u = \dfrac{1}{\kappa}S(t) I(t) \psi'(I(t)),\qquad \kappa>0.
\end{split}
\end{equation}

It can be observed that containment measures ultimately act at the individual level by modifying the mechanisms through which individuals interact, thus taking into account social and demographic contact heterogeneity  \cite{AgeSEIR2022,KuniyaWang2018}, and/or individual behavioral responses to perceived infection risk \cite{DengWei2024,ZhaoWangRuan2020}. 

This observation raises the question of how macroscopic control strategies can be consistently derived from controlled individual-based dynamics. Methods from kinetic theory have proved particularly fruitful in establishing a connection between elementary interaction mechanisms and the emergence of collective phenomena in large systems of interacting agents \cite{dellamarca23,lorenzi24,MR4527598,MR4767600,MR4766580}. In the context of mathematical epidemiology, these methods provide a natural framework for investigating the multiscale connection between epidemic spreading and population heterogeneity \cite{dimarco2021kinetic,MR4430386,MR5037379,MR4717522}.

More recently, in \cite{10.1098/rspa.2025.0633}, an individual-based foundation of classical SIR-type epidemic models was proposed. The approach relies on the construction of suitable elementary stochastic interactions governing the evolution of the statistical distributions associated with the different epidemiological compartments. A distinctive feature of this kinetic formulation is that the classical SIR-type dynamics is exactly recovered at the level of the first-order moments of the kinetic densities, while higher-order moments provide additional information on the heterogeneity of the populations. The present work builds upon this kinetic formulation and aims at extending it to the problem of controlling epidemic spreading. More precisely, we investigate how suitable control actions can be embedded into the elementary interactions responsible for disease transmission in such a way that the evolution of the mean values recovers a controlled SIR-type system. This approach provides a microscopic interpretation of macroscopic control strategies and, at the same time, makes it possible to investigate their impact on the entire statistical distribution of the populations, rather than solely on their mean behaviour.

In details, the content of the paper is as follows. In Section \ref{sec:kinetic} we briefly introduce the kinetic model considered in \cite{10.1098/rspa.2025.0633}, by discussing in some details the elementary interactions responsible of the epidemic spreading. Then, in Section \ref{sec:controlled-kinetic} we propose a controlled version of the kinetic model based on a precise additive control which acts at the level of the elementary interactions aiming at improving the evolution of the mean value of the infected population. The controlled version leads to a Fokker--Planck system which, at difference with the original one presented in \cite{10.1098/rspa.2025.0633}, has the drift operators modified by the control. This new system is derived in Section \ref{sec:FP}, where in addition the effects of this control at the level of principal moments of the population densities in the compartments is subsequently analyzed. A further detailed analysis of the consequences of the control in various scenarios is performed in Section \ref{sec:controls}. Numerical experiments and comparison with real data are presented in Section \ref{sec:numerics}. 
\section{Individual-based derivation of constrained SIR-type  models}\label{sec:kinetic}

In this section, we introduce the main kinetic framework to derive compartmental models from microscopic interaction dynamics and their agent-based control. In this direction, the methods of kinetic theory inspired the recent approach  \cite{10.1098/rspa.2025.0633} in which a system of kinetic equations have been considered to capture the evolution of expected quantities.

\subsection{Unconstrained SIR model}
We first briefly summarise the modelling setting for the individual-based derivation of the classical SIR compartmental model \cite{kermack1927}. The population is divided into the three classical epidemiological compartments of susceptible, infectious, and recovered individuals. We denote the set of compartments by $\mathcal{C}=\{S,I,R\}$.

The temporal evolution of each compartment $J \in \mathcal{C}$ is described 
by a non-negative density function $f_J(x_J, t)$, where $x_J \in \mathbb{R}_+$ 
represents the population density. Consequently, $f_J(x_J, t) \, dx_J$ denotes 
the fraction of individuals within compartment $J$ whose population density falls 
within the interval $(x_J, x_J + dx_J)$ at time $t \geq 0$. 

Without loss of generality, 
the distribution functions $f_J$, $J\in \mathcal C$, are assumed to be probability density functions, so that
\begin{equation*}
    \int_{\mathbb{R}_+} f_J(x_J,t)\,dx_J=1,
    \qquad J\in\mathcal{C}.
\end{equation*}
This choice accounts for the classical definition of moments. For every \(0 \le k\in \N\), the moment of order \(k\) of the density
\(f_J\)  is defined by
\begin{equation}
    m_J^{(k)}(t)
    :=
    \int_{\mathbb{R}_+}x_J^k f_J(x_J,t)\,dx_J.
    \label{eqmoments}
\end{equation}
Of particular interest are the first moments
\begin{equation}
    m_J(t)
    :=
    m_J^{(1)}(t)
    =
    \int_{\mathbb{R}_+}x_J f_J(x_J,t)\,dx_J,
    \label{eqmean}
\end{equation}
that represent the mean values of the spatial densities $f_J$, and the variances, given by
\begin{equation}
    V_J(t)
    :=
    \int_{\mathbb{R}_+}
    \bigl(x-m_J(t)\bigr)^2 f_J(x,t)\,dx
    =
    m_J^{(2)}(t)-\bigl[m_J(t)\bigr]^2,
    \label{eqvariance}
\end{equation}
which quantify the spreading of the densities around their mean values. The value of the variance is linked to the second moment by the relation
\begin{equation}
    m_J^{(2)}(t)
    =
    V_J(t)+\bigl[m_J(t)\bigr]^2.
    \label{eqsecondmoment}
\end{equation}
The densities $f_J$, $J\in \mathcal C$ evolve over time due to contacts between susceptible and infectious individuals, which transition individuals from the susceptible to the infectious compartment. Additionally, recovery shifts individuals from the infectious to the immune-recovered compartment, while a  final loss of immunity returns them from the recovered to the susceptible compartment. 

Susceptible--infectious interactions has been designed in \cite{10.1098/rspa.2025.0633} to lead to a decrease in the number of susceptible individuals and, conversely, to an increase in the number of infectious. This type of interactions have been considered analogous to interactions between the populations of preys (here the susceptible individuals) and predators (the infectious individuals) in the Lotka--Volterra type kinetic description considered in \cite{TosZan,BonMenTosZan}. The instantaneous microscopic transition $x_S \mapsto x'_S$ and $x_I\mapsto x'_I$ between a susceptible individual characterized by a  value $x_S$ and an infectious individual characterized by a value $x_I$  has been expressed in the form
\begin{equation} \label{cross_interactions}
    \begin{split}
        x'_S &= x_S - \Phi(x_I)x_S +  \eta_{{S}}(x_I)\, x_S,
        \\[2mm]
        x'_I &= x_I + \Phi(x_S)x_I +  \eta_{{I}}(x_S)\, x_I.
    \end{split}
\end{equation}
In \fer{cross_interactions}, the function $\Phi(y)$, $y\ge 0$ which quantifies the deterministic loss of susceptibles, is assumed of the form  
\begin{equation} \label{eq:deterministic effects}
        \Phi(y) = \beta \frac{y}{1+y}.
\end{equation}
This increasing function models  the infection rate. The value zero is assumed in the absence of infectious individuals, and, in agreement with classical approaches to epidemic modeling \cite{capasso1978, liu1986},  takes into account saturation phenomena for large numbers of infectious individuals.

The same function quantifies, in the second equation of \fer{cross_interactions}, the increase in the number of infectious, and coherently it is assumed proportional to the amount of susceptible agents having contacts with them. Here, $\beta \in (0,1)$ is a positive constant measuring the maximal infection rate.  Note in particular that  the infection rate $\Phi(\cdot)$ remains always smaller than one.  Such type  of  interactions are also in agreement with the biological literature on similar subjects, where this behavior is know under the name of Holling-type growth \cite{holling1959components, holling1966functional, beddington1975mutual, kuno1987principles, abrams2000nature}. 

Relations \fer{cross_interactions} naturally involve stochastic variations, which are modeled by  two independent random variables $\eta_{{S}}$ and $\eta_{{I}}$, having zero mean and variable bounded variances of the form
\begin{equation} \label{eq:random effects}
        \langle\eta_{{S}}^2(x_I)\rangle = \sigma_S\frac{x_I}{1+x_I}, \quad
        \langle\eta_{{I}}^2(x_S)\rangle = \sigma_I\frac{x_S}{1+x_S}.
\end{equation}
In \fer{eq:random effects} we have denoted with $\langle \cdot \rangle$ the integration with respect to the probability densities of $\eta_S$ and $\eta_I$,  while $\sigma_S, \sigma_I$ are constant positive parameters. These random effects  encode   
the possible unpredictable variations of the elementary process of epidemic spreading, due to the non uniform behavior of individuals with respect to the risks of the disease, and/or to their compliance with the prescribed lockdown measures. According to \fer{eq:random effects},  the distribution of the randomness around the mean behavior of a population is assumed proportional to the amount of the other populations. Also in this case, the choice  of a dependence from the densities like \fer{eq:deterministic effects} for the variances of $\eta_S$ and $\eta_I$ translates the fact that the random effects can not exceed (in mean) the saturation value prescribed by the constants $\sigma_S$ and $\sigma_I$. 

Last, the recovery dynamics are described through the interaction of infected individuals with a background distribution \(h(y,t)\), accounting for the availability of medical treatments. Given \(x_I\in X_I\) and \(y\sim h(y,t)\), the elementary interaction takes the form
\begin{equation}
    x_I''=x_I+\gamma\left(y-\theta x_I\right),
    \label{eqmicro4}
\end{equation}
where the constants $\gamma,\theta$ satisfy $0<\gamma < 1$ and \(\theta>1\), and
\begin{equation}
    \int_{\mathbb{R}_+}y h(y,t)\,\mathrm{d}y
    =(\theta-1)m_I(t).
    \label{redistribution}
\end{equation}
In \eqref{eqmicro4},  the positivity of the post-interaction state is guaranteed by the condition \(\gamma\theta<1\).  Correspondingly, given \(x_R\in X_R\), the population of recovered is upgraded  according to
\begin{equation}
    x_R'=x_R+\gamma x_I.
    \label{eqmicro6}
\end{equation}
Last, the loss of immunity is modeled by the elementary interaction
\begin{equation}
    x_R''=x_R-\alpha x_R+x_R\eta_R,
    \label{eqmicro7}
\end{equation}
where $0 \le\alpha < 1$, and  \(\eta_R\) is a random variable satisfying
\[
    \left\langle\eta_R\right\rangle=0,
    \qquad
    \left\langle\eta_R^2\right\rangle=\sigma_R(\alpha),
    \qquad
    \sigma_R(0)=0.
\]
The corresponding increase in the compartment of susceptible individuals is given by
\begin{equation}
    x_S''=x_S+\alpha x_R.
    \label{eqmicro8}
\end{equation}
Therefore, \(\alpha>0\) accounts for possible reinfection, whereas \(\alpha=0\) corresponds to permanent immunity.

Owing to the microscopic interactions \eqref{cross_interactions},\eqref{eqmicro4}, \eqref{eqmicro6}, \eqref{eqmicro7} and \eqref{eqmicro8}), it is a classical matter to write down a Boltzmann-type system of kinetic equations, and, in a suitable grazing limit, a related system of Fokker-Planck equations. Without going into detail, which can be deepen in \cite{10.1098/rspa.2025.0633}, the Boltzmann system for the “susceptible-infected” pair is effectively described using the weak form of the Boltzmann equations.
The weak form  corresponds to write, for any given set of smooth functions  $\varphi_J(x)$, $J \in \mathcal{C}$,  the system 
\begin{equation}
\label{weak_S}
\begin{split}
   & \dfrac{d}{dt}\int_{\mathbb{R}_+}\varphi_S(x_S)f_S(x_S,t)dx=  {\int_{\mathbb{R}_+^2}\kappa(x_I)\langle\varphi_S(x^{\prime}_S)-\varphi_S(x_S)\rangle f_S(x_S,t)f_I(x_I,t)dx_S\, dx_I} \\
    &\quad+{\int_{\mathbb{R}_+^2}(\varphi_S(x^{\prime\prime}_S)-\varphi_S(x_S))f_S(x_S,t)f_R(x_R,t) dx_S\,dx_R},
\end{split}
\end{equation}
    
\begin{equation}
\label{weak_I}
\begin{split}
&\dfrac{d}{dt}\int_{\mathbb{R}_+}\varphi_I(x_I)f_I(x_I,t)dx_I={\int_{\mathbb{R}_+^2}\kappa(x_S)\langle\varphi_I(x_I^\prime)-\varphi_I(x_I)\rangle f_S(x_S,t)f_I(x_I,t)dx_Sdx_I}\\
&\quad{\int_{\mathbb{R}_+^2}(\varphi_I(x_I^{\prime\prime})-\varphi_I(x_I))f_I(x_I,t)h(y,t) dx_Idy }.
\end{split}
\end{equation}

\begin{equation}
\label{weak_R}
\begin{split}
&\dfrac{d}{dt}\int_{\mathbb{R}_+^2}\varphi_R(x_R)f_R(x_R,t)dx_R={\int_{\mathbb{R}_+^2}(\varphi_R(x_R^\prime)-\varphi_R(x_R)) f_R(x_R,t)f_I(x_I,t)\,dx_R\, dx_I}\\
&\quad{\int_{\mathbb{R}_+}\langle\varphi_R(x_R^{\prime\prime})-\varphi_R(x_R)\rangle f_R(x_R,t)dx_R }.
\end{split}
\end{equation}
The notation $\langle \cdot\rangle$ denotes the mean value of the interaction integral with respect to the random quantities appearing in the elementary variations \fer{cross_interactions} and \fer{eqmicro7}.
In agreement with classical kinetic theory,  the  interaction integrals in  \fer{weak_S} and \fer{weak_I}  depend on the interaction frequency $\kappa$, which for susceptible individuals is consistently assumed proportional to the local density of the infectious ones, and analogously for the infectious individuals, with 
\be
\label{eq:kappa}
\kappa(x_I)=1+x_I; \quad \kappa(x_S)=1+x_S .
\ee
As shown in \cite{10.1098/rspa.2025.0633}, the evolution of the mean values $m_J(t)$, $J\in \mathcal C$, obtained from the weak form of the kinetic equations by choosing $\varphi_J(x_J) = x_J$, satisfies the classical $SIR$ evolution
\begin{equations}\label{SIR-or}
\frac{dm_S(t)}{dt}&= -\beta{m_I(t) m_S(t)} +\alpha m_R(t), \qquad m_S(0) = S_0 \ge 0,\\
\frac{dm_I(t)}{dt}&= \beta{m_I(t) m_S(t)} - \gamma m_I(t), \qquad m_I(0) = I_0 \ge 0, \\
\frac{dm_R(t)}{dt}&=  \gamma m_I(t) -\alpha m_R(t), \qquad m_R(0) = R_0 \ge 0,
\end{equations}
characterized,  for all $t\ge0$,  by the conservation property $m_S(t)+m_I(t)+m_R(t) =m_S(0)+m_I(0)+m_R(0)$.  

It is remarkable that, while classical $SIR$-type models, describe the evolution of mean quantities, thus considering a population which behaves uniformly with respect to the epidemic spreading, the kinetic description allows to follow the evolution of the set of probability densities $f_J(x,t)$, $J\in \CC$. 
Clearly, the picture provided by the densities $f_J(x,t)$ is more detailed than the simple evolution furnished by the mean values, since it allows for the knowledge of the time-evolution of higher moments, thus having a deeper vision of the spreading of the disease in terms of the population densities. 

It is important to outline the novelty of the approach in \cite{10.1098/rspa.2025.0633}, which is different from previous multiscale frameworks,  based on a derivation of $SIR$-type equations in which fast-scale fluctuations in social heterogeneity govern the evolution of the mass fractions of kinetic densities. The corresponding higher-order moments naturally encode behavioral variability and its influence on transmission dynamics, see e.g. \cite{dimarco2021kinetic,zanella2023}. 

Unlike, the kinetic description in terms of the Boltzmann-type equations \eqref{weak_S}, \fer{weak_I} and\fer{weak_R} does not allow to obtain a closed evolution of higher moments. To this extent, it is a classical matter to resort to simplified models, which, while taking into account the precise description of the elementary interactions, are based on the hypothesis that these interactions produce only a small modification of the pre-interaction values. In this case we speak of \emph{grazing interactions}.  This can be obtained by scaling the relevant parameters in \fer{cross_interactions}, \fer{eqmicro6} and \fer{eqmicro7} multiplying them by a small positive constant $\epsilon\ll 1$, and at the same time scaling the time $t \in t/\epsilon$.
For $J \in \mathcal C$ this is done by setting
\begin{eqnarray}\label{eq:scaling}
    \alpha\rightarrow\varepsilon\alpha\,,
    \qquad\beta\rightarrow\varepsilon\beta\,,\qquad\gamma\rightarrow\varepsilon\gamma.
    \qquad\sigma_J\rightarrow\varepsilon\sigma_J\,,
    \end{eqnarray}
As discussed in \cite{10.1098/rspa.2025.0633}, in the limit  $\epsilon \to 0$,  the Boltzmann-type kinetic equations can be simplified through a system of Fokker--Planck equations with time dependent coefficient of diffusion and drift. The limit system reads 
\begin{equation}\label{eq:system_PDE}
\begin{split}
\dfrac{\partial f_S(x,t)}{\partial t}&=\dfrac{\sigma_S}{2}m_I(t)\dfrac{\partial^2}{\partial x^2}\left[x^{2}f_S(x,t)\right]+\dfrac{\partial}{\partial x}\left[\left(\beta m_I(t)x-\alpha m_R(t)\right)f_S(x,t)\right]\,,\\
\dfrac{\partial f_I(x,t)}{\partial t}&=\dfrac{\sigma_I}{2} m_S(t)\dfrac{\partial^2}{\partial x^2}\left[x^{2}f_I(x,t)\right]+\dfrac{\partial}{\partial x}\left [(\left(\gamma\theta-\beta m_S(t)\right)x - \gamma(\theta-1)m_I) f_I(x,t)\right ]\,,\\
\dfrac{\partial f_R(x,t)}{\partial t}&= \dfrac{\sigma_R(\alpha)}{2}\dfrac{\partial^2}{\partial x^2}\left[x^2 f_R(x,t)\right] +  \dfrac{\partial}{\partial x} \left[(\alpha x - \gamma m_I(t))f_R(x,t) \right]\,.
\end{split}
\end{equation}
The Fokker--Planck system is complemented by no-flux boundary conditions, which guarantee mass conservation of the densities \cite{10.1098/rspa.2025.0633}. It is essential to remark that, while system \fer{eq:system_PDE} maintains most of the properties of the Boltzmann system, the mean values are still solution to the SIR model \fer{SIR-or} and we gain a closed evolution of the variance.


\subsection{Controlled case}\label{sec:controlled-kinetic}

Starting from the previous kinetic description of the disease spreading, we are in a position to study how to control it in an optimal way. 

We hereafter follow some ideas developed for tumor growth in \cite{preziosi2021control}. Specifically, we consider a control which acts at the level of the microscopic interactions \fer{cross_interactions} that rule the infectious process.  This control aims at the reduction of the mean value $m_I(t)$ of the population of infectious, in reason of the fact the mean value of the populations of infected individuals is the only target that one can reasonably assume to know. In addition, the intensity of the control should depend not only on the mean value of the infected population, but also on the infection rate among the susceptible population. Indeed, while high infection rates require a stronger control, low infection rates  require a low control.
Moreover, while the controlled scenario will be most effective in slowing disease spread, we will also act to minimize cost functionals, which need to decrease with decreased
disease spread and increase with increasing spread, so there will be a tradeoff for the policymaker to assess.

Since compartments are interacting, a control on the infected population will require a related control on the susceptible population, in the sense that a reduction of the mean value of infected will consequently lead to a less marked reduction of this population. If we further assume that the sum of the mean values of the compartments remains unchanged over time, as it is for the classical $SIR$ model, it is immediate to show that the control over the susceptible population is uniquely determined by the control of infectious. 

In the following we will consider, at the level of the elementary interactions \fer{cross_interactions}, an additive control $u$, whose effect is to modify at best the slow down of the infectious population  in an additive way.  Hence, the controlled elementary interactions \fer{cross_interactions} of the infectious  population takes the form
 \begin{equation}
x'_I=x_I+\epsilon\Phi(x_S)x_I+\epsilon\Psi(x_S)u+\eta_I(x_S)x_I\label{eqmicrocontr2}. 
 \end{equation}
Likewise, the associated controlled elementary interaction on the population of susceptible is given by
\begin{equation}
    x'_S=x_S-\epsilon\Phi(x_I)x_S-\epsilon\zeta(x_S,x_I)u+\eta_S(x_I)x_S.\label{eqmicrocontr1}
 \end{equation}
The optimal control $u^*$ on the population of infectious individuals
can be determined as the minimizer of a cost functional
\begin{equation}\label{eq:cost}
 u^* = \underset{u \in \mathcal U}{\rm{arg\,\,min}} \,\,  J(x^\prime_I, u),
\end{equation}
where $x^\prime_I$ satisfies \fer{eqmicrocontr2}. In \fer{eq:cost} the minimum is taken on the space $\mathcal U$ of all admissible
controls. In the following we will classically consider a quadratic cost functional in the form
\begin{align}
 J(x^\prime_I, u)&=\frac{1}{2}\langle(x'_I-(1-\delta (t))m_I(t))^2\rangle+\frac{\nu_\epsilon}{2}u^2\,,\label{eqJ}
\end{align}
where as usual the notation
$\langle\cdot\rangle$ denotes the mean value of the interaction integral
with respect to the random quantities appearing in the microscopic
interaction rules. The quantity $\nu_\epsilon>0$ represents the penalization coefficient in the payoff term.
 It is worth noting that the functional $J$ depends on the mean $m_I(t)$ of the compartment $I$.  In \eqref{eq:cost} $0\leq \delta(t)<1$,  $t \ge 0$ is a positive quantity that fixes the target of this control, and can depend on the mean values of the densities of the involved populations of susceptible and infectious. Finally,  the functions $\zeta$ and $\Psi$ read
\begin{equation}\label{eqcost}
 \Psi(x)=\sqrt{\frac{x}{1+x}}\,,\quad\zeta(x,y)=\dfrac{\sqrt{x(1+x)}}{1+y}
\end{equation}
As we shall see, this choice will reproduce the correct conservation in time of the sum of the mean values in the new controlled $SIR$ model.

\begin{remark}  According to \fer{eqJ}, the cost increases quadratically with the distance to a desired size. This
choice mimics the fact that more efforts are needed to contain the spreading in presence of bigger densities of populations.   It is important to observe that, while the control aims to improve the mean value of the infectious population, this can be obtained only in the mean. In other words, the control is unable to act on the random part of the elementary interaction, which is designed to take into account the personal behavior of individuals with respect to the lockdown measures, a behavior which can be determined or by a wrong perception of the risk, or, at the reverse, by a total compliance with these measures. This clearly implies that the final efficacy of the control will be heavily dependent on the values $\sigma_I$ and $\sigma_S$, characterizing the variances of the interacting populations.
\end{remark}

\begin{remark} As far as the functions  $\Psi$ and  $\zeta$ are concerned, it is important to remark that, while the intensity of control on the infected population, given by the function $\Psi$ only depends on the size of the population of susceptible, to guarantee the conservation of the sum of the mean values, the intensity of the control on the susceptible population, given by $\zeta$, depends on the sizes of both populations.
\end{remark}

In the present setting, the minimization of \fer{eq:cost} can
be classically done resorting to a Lagrange multiplier approach.

In order to derive the value $u^*$, we look for values of $u$ for which the derivative of the cost $J$ in \eqref{eqJ} with respect to the control variable vanishes. Since
\begin{align}
    \frac{\partial J}{\partial u}&=\langle x'_I-(1-\delta(t))m_I\rangle\epsilon\Psi(x_S)+\nu_\epsilon u=0\label{diffcontr},
\end{align}
from \eqref{diffcontr} one has

\begin{equation}
    \label{controlS1}
    u=-\frac{\epsilon}{\nu_\epsilon+\epsilon^2\Psi^2(x_S)}\Psi(x_S)(x_I-(1-\delta(t))m_I)-\frac{\epsilon^2}{\nu_\epsilon+\epsilon^2\Psi^2(x_S)}\Phi(x_S)\Psi(x_S)x_I.
\end{equation}
If we set for homogeneity $\nu_\epsilon = \epsilon k$, with $k>0$, identity \eqref{controlS1} rewrites
\begin{equation}
    \label{controlS2}
    u=-\frac{\Psi(x_S)}{k+\epsilon\Psi^2(x_S)}(x_I-(1-\delta(t))m_I)-\frac{\epsilon}{k+\epsilon\Psi^2(x_S)}\Phi(x_S)\Psi(x_S)x_I,
\end{equation}
that at the leading order gives

\begin{equation}\label{controlgraz}
     u^*\simeq -\frac{\Psi(x_S)}{k}(x_I-(1-\delta(t))m_I).
\end{equation}

Therefore, the controlled microscopic interactions \eqref{eqmicrocontr1}-\eqref{eqmicrocontr2} take the form

\begin{equation}\label{microcontorl1}\begin{aligned}
    x'_S &=x_S-\epsilon\Phi(x_I)x_S+\eta_S(x_I)x_S\\&+\epsilon\zeta(x_S,x_I)\left[\frac{\Psi(x_S)}{k+\epsilon\Psi^2(x_S)}(x_I-(1-\delta(t))m_I)+\frac{\epsilon}{k+\epsilon\Psi^2(x_S)}\Phi(x_S)\Psi(x_S)x_I\right],
\end{aligned}
\end{equation}

\begin{equation}\label{microcontorl2}\begin{aligned}
    x'_I &=x_I+\epsilon\Phi(x_S)x_I+\eta_I(x_S)x_I\\&-\epsilon\Psi(x_S)\left[\frac{\Psi(x_S)}{k+\epsilon\Psi^2(x_S)}(x_I-(1-\delta)m_I)+\frac{\epsilon}{k+\epsilon\Psi^2(x_S)}\Phi(x_S)\Psi(x_S)x_I\right].
\end{aligned}
\end{equation}

Finally, the Boltzmann-type kinetic description of the controlled problem in the weak form reads

\begin{equation}
\begin{aligned}
\frac{d}{dt}
\int_{\mathbb{R}_+}
\varphi_S(x_S)f_S(x_S,t)\,dx_S
={}&
\int_{\mathbb{R}_+^2}
\kappa(x_I)
\left\langle
\varphi_S(x_S')-\varphi_S(x_S)
\right\rangle
f_S(x_S,t)f_I(x_I,t)\,dx_S\,dx_I
\\
&+
\int_{\mathbb{R}_+^2}
\left(
\varphi_S(x_S'')-\varphi_S(x_S)
\right)
f_S(x_S,t)f_R(x_R,t)\,dx_S\,dx_R.
\end{aligned}
\label{eqboltzmannS}
\end{equation}

\begin{equation}
\begin{aligned}
\frac{d}{dt}
\int_{\mathbb{R}_+}
\varphi_I(x_I)f_I(x_I,t)\,dx_I
={}&
\int_{\mathbb{R}_+^2}
\kappa(x_S)
\left\langle
\varphi_I(x_I')-\varphi_I(x_I)
\right\rangle
f_S(x_S,t)f_I(x_I,t)\,dx_S\,dx_I
\\
&+
\int_{\mathbb{R}_+^2}
\left\langle
\varphi_I(x_I'')-\varphi_I(x_I)
\right\rangle
f_I(x_I,t)h(y,t)\,dx_I\,dy.
\end{aligned}
\label{eqboltzmannI}
\end{equation}

\begin{equation}
\begin{aligned}
\frac{d}{dt}
\int_{\mathbb{R}_+}
\varphi_R(x_R)f_R(x_R,t)\,dx_R
={}&
\int_{\mathbb{R}_+^2}
\left\langle
\varphi_R(x_R')-\varphi_R(x_R)
\right\rangle
f_I(x_I,t)f_R(x_R,t)\,dx_I\,dx_R
\\
&+
\int_{\mathbb{R}_+}
\left\langle
\varphi_R(x_R'')-\varphi_R(x_R)
\right\rangle
f_R(x_R,t)\,dx_R.
\end{aligned}
\label{eqboltzmannR}
\end{equation}
We may observe that, by direct computation, the evolution of mean 
values \eqref{eqmean} follows
\begin{equations}\label{eq:mean-contr}
        \dot{m}_S(t)&=-\left(\beta-\frac{\delta(t)}{k}\right) m_S(t)m_I(t)
        +\alpha m_R(t)\\ 
        \dot{m}_I(t)&=\left(\beta-\frac{\delta(t)}{k}\right) m_S(t)m_I(t)-\gamma m_I(t) \\
 \dot{m}_R(t)&=\gamma m_I(t)-\alpha m_R(t),
\end{equations}
which, under a suitable choice of $\delta(t)$ complies with \eqref{eq:SIR_control} with the feedback control defined in \eqref{eq:feedback}. It is worth pointing out that, like the uncontrolled one \eqref{SIR-or}, the system of mean values \eqref{eq:mean-contr} is such that
$m_S(t)+m_I(t)+m_R(t)=m_S(0)+m_I(0)+m_R(0)$ for all times $t>0$. 
Without loss of generality, from now on, we will assume, for any time $t>0$,
\begin{equation}\label{eq:normalization}
m_S(t)+m_I(t)+m_R(t)=1.
\end{equation}

Let $E^\infty=(m_S^\infty,m_I^\infty,m_R^\infty)$ be an equilibrium of \eqref{eq:mean-contr}.
By the third equation, $m_R^\infty=\frac{\gamma}{\alpha}\,m_I^\infty$. The second
equation then forces either $m_I^\infty=0$ or
$\big(\beta-\frac{\delta}{k}\big)m_S^\infty=\gamma$. In the first case
we obtain the disease-free equilibrium $E^\infty_0$, where
\begin{equation}\label{eq:DFE}
(m_{S}^\infty,m_{I}^\infty,m_{R}^\infty)=(1,0,0),
\end{equation}
which exists for any choice of $\delta(t)$. In the second case, the
normalization \eqref{eq:normalization} gives the endemic equilibrium $E^\infty_1$, with
\begin{equation}\label{eq:endemic-IR}
m_{I}^\infty=\frac{\alpha}{\alpha+\gamma}\,\big(1-m_{S}^\infty\big),
\qquad
m_{R}^\infty=\frac{\gamma}{\alpha+\gamma}\,\big(1-m_{S}^\infty\big).
\end{equation}
If $\delta(t)\equiv\delta$, then
\begin{equation}\label{eq:endemic-const}
m_S^\infty=\frac{\gamma k}{\beta k-\delta}.
\end{equation}
Furthermore we have
\[
m_I^\infty=\frac{\alpha}{\alpha+\gamma}\left(1-\frac{\gamma k}{\beta k-\delta}\right),
\qquad
m_R^\infty=\frac{\gamma}{\alpha+\gamma}\left(1-\frac{\gamma k}{\beta k-\delta}\right).
\]

On the other hand, if $\delta(t)=m_S(t)$, the condition
$\big(\beta-\frac{m_S^\infty}{k}\big)m_S^\infty=\gamma$ reduces to
$(m_S^\infty)^2-\beta k\,m_S^\infty+\gamma k=0$, whose roots are
\begin{equation}\label{eq:endemic-feedback}
m_{S,\pm}^\infty=\frac{\beta k\pm\sqrt{\beta^2k^2-4\gamma k}}{2}.
\end{equation}
These roots are real if and only if $\beta^2 k\ge 4\gamma$, and they
coincide, $m_S^\infty=\beta k/2$, when $\beta^2k=4\gamma$; the corresponding equilibria are denoted by $E^\infty_{1,\pm}$. Their sum
is $\beta k$ and their product is $\gamma k>0$, so both lie in
$(0,\beta k)$, and the effective infection rate $\beta-m_S^\infty/k$ is
positive at both. The number of endemic equilibria therefore depends on
where $1$ lies relative to the two roots:
\begin{itemize}
\item if $m_{S,-}^\infty\ge 1$, there is no endemic equilibrium;
\item if $m_{S,-}^\infty<1\le m_{S,+}^\infty$, there is exactly one endemic
equilibrium, with $m_S^\infty=m_{S,-}^\infty$;
\item if $m_{S,+}^\infty<1$, there are two endemic equilibria, with
$m_S^\infty=m_{S,\pm}^\infty$.
\end{itemize}
In each case, $m_I^\infty$ and $m_R^\infty$ are given by \eqref{eq:endemic-IR}.
\\
The current choice of the control quantity $\delta$ gives rise to a richer scenario. The disease-free equilibrium $E_0^\infty$ is locally asymptotically stable when 
\[
\mathcal R_0=\dfrac{\beta-\frac{1}{k}}{\gamma}<1.
\]
If $\beta\leq\gamma$, this condition holds for every admissible $k$, and no endemic equilibrium exists. For $\beta>\gamma$, it is equivalent to
\begin{equation}
    k<\dfrac{1}{\beta-\gamma}\,.
\end{equation}
An endemic equilibrium is admissible only if $0<m_{S,\pm}^\infty<1$. At either admissible equilibrium, $\beta m_{S,\pm}^\infty=\gamma+(m_{S,\pm}^\infty)^2/k$, so that $m_{S,\pm}^\infty>\gamma/\beta$: the susceptible mean is higher than in the uncontrolled endemic state, while the infectious and recovered means are lower. By using the trace-determinant method, $E^\infty_{1,-}$ is locally asymptotically stable, whereas $E^\infty_{1,+}$ is a saddle. The admissible configurations for $\beta>\gamma$ and $k>1/\beta$ are reported in Table \ref{tab:stability}.
\begin{table}[H]
\centering
\begin{tabular}{|c|c|c|c|c|}
\hline
 & Range of $k$ & $E^\infty_{0}$ & $E^\infty_{1,-}$ & $E^\infty_{1,+}$\\
\hline
$\gamma<\beta\leq2\gamma$ & $k<1/(\beta-\gamma)$ & stable & -- & --\\
\hline
$\beta>2\gamma$ & $k<4\gamma/\beta^2$ & stable & -- & --\\
\hline
$\beta>2\gamma$ & $\max\{1/\beta,4\gamma/\beta^2\}<k<1/(\beta-\gamma)$ & stable & stable & saddle\\
\hline
$\beta>2\gamma$ & $k>1/(\beta-\gamma)$ & unstable & stable & --\\
\hline
\end{tabular}
\caption{Existence and local stability of admissible equilibria for $k>1/\beta$. A dash denotes the absence of an admissible endemic equilibrium. The boundary values $k=4\gamma/\beta^2$ and $k=1/(\beta-\gamma)$ are excluded.}
\label{tab:stability}
\end{table}
The range $1/\beta<k<4\gamma/\beta^2$ is nonempty only when $\beta<4\gamma$. In particular, bistability requires $\beta>2\gamma$ and
\[
\max\{1/\beta,4\gamma/\beta^2\}<k<1/(\beta-\gamma).
\]
In this range, $\mathcal R_0<1$ ensures local stability of $E^\infty_{0}$ but does not exclude the stable endemic equilibrium $E^\infty_{1,-}$. When $\mathcal R_0>1$, only $E^\infty_{1,-}$ is an admissible endemic equilibrium, since $m_S^+>1$.
To exclude periodic orbits, we can apply the Bendixson--Dulac criterion \cite{Perko2001} with multiplier
$1/[m_Sm_I(\beta-m_S/k)]$. A direct computation gives
\begin{equation}\label{feedback-dulac}
\begin{aligned}
\frac{\partial}{\partial m_S}
 &\left[-1+\frac{\alpha(1-m_S-m_I)}
 {m_Sm_I(\beta-m_S/k)}\right]+\frac{\partial}{\partial m_I}
 \left[1-\frac{\gamma}{m_S(\beta-m_S/k)}\right]\\
&=-\frac{\alpha\left[
 m_S(\beta-m_S/k)+(1-m_S-m_I)(\beta-2m_S/k)\right]}
 {m_S^2m_I(\beta-m_S/k)^2}<0\,;
\end{aligned}
\end{equation}
in fact, the numerator is positive for $\beta-2m_S/k\geq0$; otherwise,
a lower bound is provided by
\[
m_S\left(\beta-\frac{m_S}{k}\right)
+(1-m_S)\left(\beta-\frac{2m_S}{k}\right)
=\beta-\frac{2m_S-m_S^2}{k}>0.
\]
Thus no periodic orbits occur in the interior and, in the bistable range, the stable manifold of $E^\infty_{1,+}$ separates
the two attraction basins. This means that the initial conditions play a crucial role in the evolution of the system, determining either the extinction of the disease or a reduction in mean of the number of infected individuals.\\

The evolution of higher order moments can be obtained through a suitable choice of test functions. Looking at the evolution of variances we get for the susceptible population
\begin{equation*}
\begin{split}
&\frac{dV_S}{dt}=
2\varepsilon\,(\delta(t)-\beta k)\,m_I\int_{\mathbb R_+}(x_S-m_S)\,x_S\,\frac{1+x_S}{k+(k+\varepsilon)x_S}\,f_S(x_S,t)\,dx_S
\\
&\quad+\sigma_S\,m_I\,\big(V_S+m_S^2\big)
\\
&\quad\varepsilon^2\Big[(1-\beta k)^2(m_I-1)-2(1-\beta k)(1-\delta(t))\,m_I
+\big(1-\beta k+(1-\delta(t))m_I\big)^2\int_{\mathbb R_+}\frac{f_I(x_I,t)}{1+x_I}\,dx_I\Big]+ \\
&\quad\int_{\mathbb R_+}\frac{x_S^2(1+x_S)^2}{\big(k+(k+\varepsilon)x_S\big)^2}\,f_S(x_S,t)\,dx_S+\alpha^2\big(V_R+m_R^2\big).
\end{split}
\end{equation*}
while, for the infected/infectious  population, we get
\begin{equation*}
\begin{split}
&\frac{dV_I}{dt}=
2\varepsilon\,(\beta k-1)\,V_I\int_{\mathbb R_+}\frac{x_S(1+x_S)}{k+(k+\varepsilon)x_S}\,f_S(x_S,t)\,dx_S
\\
&+\varepsilon^2\Big[(1-\beta k)^2\,V_I+(\delta-\beta k)^2\,m_I^2\Big]
\int_{\mathbb R_+}\frac{x_S^2(1+x_S)}{\big(k+(k+\varepsilon)x_S\big)^2}\,f_S(x_S,t)\,dx_S
\\
&+\sigma_I\,m_S\,\big(V_I+m_I^2\big)
-\gamma\theta(2-\gamma\theta)\,V_I+\gamma^2\big(V_I+m_I^2\big).
\end{split}
\end{equation*}
and finally for the recovered population
\begin{equation*}
\begin{split}
&\frac{dV_R}{dt}=
-\big(2\alpha-\alpha^2-\sigma_R(\alpha)\big)\,V_R
+\gamma^2\big(V_I+m_I^2\big)
+\big(\alpha^2+\sigma_R(\alpha)\big)\,m_R^2 .
\end{split}
\end{equation*}
The evolution of variances involves therefore information from the kinetic densities $f_S,f_I$ making their dynamics not closed. In order to obtain a closed formulation of the second order moments we introduce, in the next section, a suitable regime of parameters. 

\section{Reduced complexity Fokker-Planck-type model}\label{sec:FP}
To get a closed evolution of second order moment we follow the approach of \cite{10.1098/rspa.2025.0633}. In detail, we can obtain, in the grazing regime
\eqref{eq:scaling} and with scaled penalisation
\[
\nu_\epsilon= \epsilon k,
\]
the Fokker-Plank system for the controlled evolution of the densities $f_I(x_J,t)$, $J \in \mathcal C$. 
Since all coefficients depend on
the other compartments only through their means, the moments up to order two satisfy a
closed system of ODEs. This is consistent with the Boltzmann-type control approach of
\cite{MR3351435,MR3268062}, where the instantaneous binary control survives the grazing
limit thanks to the scaling of the penalisation. The controlled system of Fokker--Planck equations reads

\begin{equation}\label{FP1}
\begin{aligned}
    \frac{\partial f_S(x,t)}{\partial t}&=\frac{\sigma_S}{2}m_I(t)\frac{\partial^2}{\partial x^2}[x^2f_S(x,t)]
    +\frac{\partial}{\partial x}\left\{\left[\left(\beta -\frac{\delta(t)}{k}\right)m_I(t)x-\alpha m_R(t))\right]f_S(x,t)\right\},
\end{aligned}
\end{equation}

\begin{equation}\label{FP2}
\begin{aligned}
   & \frac{\partial f_I(x,t)}{\partial t}=\frac{\sigma_I}{2}m_S(t)\frac{\partial^2}{\partial x^2}[x^2f_I(x,t)]\\
   &
    +\frac{\partial}{\partial x}\left\{\left[\left(\gamma\theta-{\left(\beta-\dfrac{1}{k}\right)} m_S(t)\right)x-\left(\frac{m_S(t)}{k}(1-\delta(t))+\gamma(\theta-1)\right)m_I(t))\right]f_I(x,t)\right\},
\end{aligned}
\end{equation}

\begin{equation}\label{FP3}
    \frac{\partial f_R(x,t)}{\partial t}=\frac{\sigma_R(\alpha)}{2}\frac{\partial^2}{\partial x^2}[x^2f_R(x,t)]
    +\frac{\partial}{\partial x}\left\{[\alpha x-\gamma m_I(t)]f_R(x,t)\right\}.
\end{equation}

In the previous equations, the penalization coefficient $k$ is related to the maximal infection rate $\beta$, and must be consistently chosen to satisfy the lower bound $k \ge 1/\beta$.

The description of the epidemic spreading in terms of  the Fokker-Planck system \eqref{FP1}--\eqref{FP3} allows for a closed form of the time evolution of the principal moments of the densities $f_J(x_J,t)$, $J\in\mathcal C$, solutions of the Fokker--Planck system. In particular, the evolution of the mean values of the densities of the controlled Fokker--Planck system corresponds to \eqref{eq:mean-contr}, consistently with the Boltzmann-type model. 

\subsection{Time evolution of higher moments}

Further information on the action of the control can be obtained by looking at higher moments of the densities. As usual in a statistical setting, the variances allow for a precise description of the spreading of the populations around their mean values, thus adding knowledge of the effect of the random behavior of the populations in the various compartments with respect to the expected mean values.
Some straightforward tedious computations reveal that the variances of the densities solve the system

\begin{equations}\label{eq:var-con}
    \dot{V}_S(t)&=\left[\sigma_S-2\left(\beta-\frac{\delta(t)}{k}\right)\right]m_I(t)V_S(t)+\sigma_Sm_I(t)m_S^2(t),\\
    \dot{V}_I(t)&=\left\{\left[\sigma_I+2\left(\beta-\frac{1}{k}\right)\right]m_S(t)-2\gamma \theta\right\}V_I(t)+\sigma_Im_S(t)m_I^2(t),\\\
    \dot{V}_R(t)&=(\sigma_R(\alpha)-2\alpha)V_R(t)+\sigma_R(\alpha)m_R^2.
\end{equations}
At an endemic equilibrium, with $\alpha>0$ and $m_I^\infty>0$, the equilibrium variances are given by
\begin{equation}\label{eq:vareq-con}
\begin{aligned}
V_S^\infty&=\frac{\sigma_S(m_S^\infty)^2}
{2(\beta-\delta^\infty/k)-\sigma_S},\\
V_I^\infty&=\frac{\sigma_I m_S^\infty(m_I^\infty)^2}
{2\gamma\theta-[\sigma_I+2(\beta-1/k)]m_S^\infty},\\
V_R^\infty&=\frac{\sigma_R(\alpha)(m_R^\infty)^2}
{2\alpha-\sigma_R(\alpha)},
\end{aligned}
\end{equation}
provided that the denominators are positive. When $\alpha=0$, $V_R(t)=V_R(0)$, while the susceptible variance is given by \eqref{eq:memS} below and retains memory of its initial value. Moreover, $V_I(t)\to0$ provided that $2\gamma\theta>[\sigma_I+2(\beta-1/k)]m_S^\infty$.
It can be readily observed that, in the case of immunity loss, the introduction of a control leads to an increase in the variance of the susceptible compartment, while simultaneously reducing the variance of the recovered compartment. A last remark concerns the range of $\sigma_S$ values for which the asymptotic variance $V_S^\infty$ is finite. Compared with the uncontrolled case, this range becomes narrower, with the threshold shifting from $2\beta$ to $2\left(\beta-\delta^\infty/k\right)$.

\subsection{Sparsity assessment}
The knowledge of the evolution of mean values and variances of the densities of the populations in the various compartment allows for a better understanding of their statistical variations due both to spreading of the disease and to its control. 
In many cases, this can be done by resorting to the concept of sparsity  \cite{hurley2009comparing},
where sparsity reflects how mass is concentrated in
a small subset of components, so that high sparsity corresponds to an unequal distribution
of a quantity, such as income, between individuals or groups. Although related to variability,
sparsity focuses on concentration rather than dispersion around a central value, and it can be
applied in any field of science that studies a distribution. 

A simple measure of sparsity is represented by the coefficient of variation, which is a standardized measure of the relative variability of a time--dependent probability density $f(x,t)$ of mean value $m(t)$ and variance $V(t)$, calculated by dividing the standard deviation by the mean
\begin{equation}\label{eq:CV_general}
C(t)  = \frac{\sqrt{V(t)}}{m(t)}.
\end{equation}
Because it is unitless and scaled to the average, health researchers and clinicians use it to compare spread across different measurements, populations, or time periods.

Public health teams use CV to compare fluctuation in disease rates, vaccine uptake, or health outcomes across regions or time--even when baseline averages differ sharply \cite{srivastava2014geographic,elie2022source}.

Among others, the coefficient of variation has been recently used in \cite{menale2025measuring} to measure the time evolution of inequality in a system of Fokker--Plank equations modeling society-oriented Lotka--Volterra-type kinetic equations.

The coefficient of variation constitutes a useful alternative to Gini index \cite{gini1914sulla,gini1921measurement,auricchio2026measure}, a well--known measure of inequality taking values on the interval $[0,1]$, being its value increasing with increasing inequality.  
 As far as models of epidemic spreading are concerned, some recent paper introduces Gini and other inequality indexes to characterize the time-evolution of the disease \cite{ruz2023amazing,ruz2026role}.

In the present setting, it is immediate to show that, at difference with Gini index, the explicit evolution in time of the coefficient of variation can be easily obtained from equations \eqref{eq:mean-contr} and \eqref{eq:var-con}. For the population of infectious, provided $m_I(t)>0$, one obtains
\begin{equation}\label{eq:relI}
\frac{d}{dt} C_I(t)^2
=\left[\sigma_I m_S(t)-2\gamma(\theta-1)
-\frac{2m_S(t)}{k}(1-\delta(t))\right]C_I^2(t)
+\sigma_I m_S(t).
\end{equation}
We remark that in \eqref{eq:relI} the explicit contribution of $\beta$ cancels, although the dependence on the infection rate remains through the dependence of the mean values on it. This identity holds for both choices of $\delta(t)$ and shows that a decrease in $V_I(t)$ does not necessarily imply a decrease in $C_I(t)$.

Further, if $\alpha =0$, 
the coefficient of variation of the population of susceptibles satisfies the equation
\[
\frac{d}{dt}\left(1+C_S^2(t)\right)
=\sigma_Sm_I(t)\left(1+C_S^2(t)\right).
\]
Using $\dot m_R(t)=\gamma m_I(t)$ and integrating, we obtain, for either choice of $\delta(t)$,
\begin{equation}\label{eq:memS}
C_S^2(t)=
\left(1+C_S^2(0)\right)
\exp\left[\frac{\sigma_S}{\gamma}(m_R(t)-m_R(0))\right]-1.
\end{equation}
Therefore, if $\alpha=0$, the depletion of the susceptible population due to the spread of the epidemic results in an increase of the coefficient of variation (and thus in sparsity) of the susceptible compartment.

\subsection{Equilibrium and quasi-equilibrium states}

In addition to the principal moments of the first two orders, the Fokker--Planck system allows to obtain the time evolution of an important class of probability densities related to the Fokker--Planck system,  the so--called quasi-equilibria.
The quasi-equilibria are obtained from the Fokker-Planck system \eqref{FP1}--\eqref{FP3} by setting the left--hand sides equal to zero. Specifically, the quasi-equilibria solve the differential equations
\begin{equations}\label{eq:q-ec}
    &\frac{\sigma_S}{2}m_I(t)\frac{\partial^2}{\partial x^2}[x^2f_S(x,t)]
    +\frac{\partial}{\partial x}\left\{\left[\left(\beta -\frac{\delta(t)}{k}\right)m_I(t)x-\alpha m_R(t))\right]f_S(x,t)\right\}=0 \\
    &\frac{\sigma_I}{2}m_S(t)\frac{\partial^2}{\partial x^2}[x^2f_I(x,t)]+\\&
    +\frac{\partial}{\partial x}\left\{\left[\left(\gamma\theta-\left(\beta-\dfrac{1}{k}\right) m_S(t)\right)x-\left(\frac{m_S(t)}{k}(1-\delta(t))+\gamma(\theta-1)\right)m_I(t))\right]f_I(x,t)\right\}=0\\
    &\frac{\sigma_R(\alpha)}{2}\frac{\partial^2}{\partial x^2}(x^2f_R(x,t))
    +\frac{\partial}{\partial x}\left[(\alpha x-\gamma m_I(t))f_R(x,t)\right]=0.
\end{equations}
Under the no-flux boundary conditions, the previous differential
equations can be integrated once. As in the uncontrolled case, if all constraints are fulfilled, the corresponding quasi-equilibria result to be inverse Gamma distributions $f_J^{eq}(x,t)$, $J\in \mathcal C$. These time-dependent inverse Gamma distributions are probability densities of the form
\begin{equation}\label{eq:inverse}
  f(x,\nu(t), \omega(t))=
\frac{\omega(t)^{\nu(t)}}{\Gamma\left(\nu(t)\right)}
\left(\frac{1}{x}\right)^{\nu(t)+1}
\exp\left(-\frac{\omega(t)}{x}\right),  
\end{equation}
characterized in terms of two relevant parameters: the shape $\nu(t) >0$ and the scale parameter $\omega(t)>0$.  Principal moments are expressed in terms of these parameters. In particular, the shape parameter is linked to the number of moments which are bounded.

 More precisely, for the susceptible individuals, the quasi-equilibrium $f_S^{eq}(x,t)$ is an inverse Gamma density of shape parameter $\nu_S(t)$ and scale parameter $\omega_S(t)$ given by
\begin{equation}\label{eqqe1}
\nu_S(t) =
1+\frac{2}{\sigma_S}
\left(\beta-\frac{\delta(t)}{k}\right), \qquad
\omega_S(t) =
2\frac{\alpha m_R(t)}{\sigma_Sm_I(t)}.
\end{equation}
The knowledge of the the shape and scale parameters permits  to compute the mean value $m_S^{\eq}(t)$ and the variance $V_S^{\eq}(t)$. One obtains
\begin{align}
m_S^q(t)
&=\frac{\omega_S(t)}{\nu_S(t)-1}
=\frac{\alpha m_R(t)}{\left(\beta-\frac{\delta(t)}{k}\right)m_I(t)},
\label{eq:mean-qeS}\\
V_S^q(t)
&=\frac{\omega_S^2(t)}{[\nu_S(t)-1]^2[\nu_S(t)-2]}
=\frac{\sigma_S\alpha^2 m_R^2(t)}
{\left(\beta-\frac{\delta(t)}{k}\right)^2m_I^2(t)
\left[2\left(\beta-\frac{\delta(t)}{k}\right)-\sigma_S\right]}.
\label{eq:variance-qeS}
\end{align}
For the infectious population, the quasi-equilibrium is the inverse Gamma density  $f_I^{\eq}(x,t)$
of shape parameter $\nu_I(t)$ and scale parameter $\omega_I(t)$ given by
\begin{equation}\label{eqqe2}
\begin{aligned}
\nu_I(t)
&=
1+\frac{2}{\sigma_Im_S(t)}
\left[\gamma\theta-\left(\beta-\dfrac{1}{k}\right) m_S(t)\right],\\
\omega_I(t)
&=
\frac{2}{\sigma_Im_S(t)}
\left[\frac{m_S(t)}{k}(1-\delta(t))+\gamma(\theta-1)\right]m_I(t).
\end{aligned}
\end{equation}
The mean value and the variance take the values
\begin{align}
m_I^q(t)
&=\frac{\omega_I(t)}{\nu_I(t)-1}
=\frac{\left[\frac{m_S(t)}{k}(1-\delta(t))+
\gamma(\theta-1)\right]m_I(t)}
{\gamma\theta-\left(\beta-\frac{1}{k}\right)m_S(t)},
\label{eq:mean-qeI}\\
V_I^q(t)
&=\frac{\omega_I^2(t)}{[\nu_I(t)-1]^2[\nu_I(t)-2]}\notag\\
&=\frac{\sigma_I m_S(t)}
{2\gamma\theta-\left[2\left(\beta-\frac{1}{k}\right)+\sigma_I\right]m_S(t)}
\left[
\frac{\left[\frac{m_S(t)}{k}(1-\delta(t))+\gamma(\theta-1)\right]m_I(t)}
{\gamma\theta-\left(\beta-\frac{1}{k}\right)m_S(t)}
\right]^2.
\label{eq:variance-qeI}
\end{align}
Last, if \(\alpha>0\), the quasi-equilibrium of the recovered
population is the inverse Gamma density $f_R^{eq}(x,t)$
of shape parameter $\nu_R(t)$ and scale parameter $\omega_R(t)$ given by
\begin{equation}\label{eqqe3}
\nu_R=
1+\frac{2\alpha}{\sigma_R(\alpha)},\qquad
\omega_R(t)=
\frac{2\gamma m_I(t)}{\sigma_R(\alpha)},
\end{equation}
with mean value and variance given by
\begin{align}
m_R^q(t)
&=\frac{\omega_R(t)}{\nu_R-1}
=\frac{\gamma m_I(t)}{\alpha},
\label{eq:mean-qeR}\\
V_R^q(t)
&=\frac{\omega_R^2(t)}{(\nu_R-1)^2(\nu_R-2)}
=\frac{\sigma_R(\alpha)\gamma^2m_I^2(t)}
{\alpha^2[2\alpha-\sigma_R(\alpha)]}.
\label{eq:variance-qeR}
\end{align}
The distributions $f_J^q(x,t)$, $J\in \mathcal C$ are well defined
provided that
\[
\nu_J(t)>0,
\qquad
\omega_J(t)>0,
\qquad J\in\{S,I,R\}.
\]
Considering nonnegative initial data such that $m_J(0)<+\infty$, $J \in \mathcal C$, we get that some constants $0<c_J<C_J<+\infty$, $J \in \mathcal C$, exist such that 
\[
c_J\le \omega_J\le C_J
\]
and from \eqref{eq:mean-qeS}-\eqref{eq:mean-qeI}-\eqref{eq:mean-qeR} we have
\begin{equation}
\label{eq:convergence_mJ}
m_J^q\to m_J^\infty, \qquad\textrm{as}\quad t\to +\infty\quad  J \in \mathcal C,
\end{equation}
with $m_J^\infty$ defined in \eqref{eq:endemic-IR}. From these results we get that \eqref{eq:variance-qeS}-\eqref{eq:variance-qeI}-\eqref{eq:variance-qeR} are such that 
\[
V_J^q \to V_J^\infty, 
\]
as $t\to +\infty$ where $V_J^\infty$ are defined in \eqref{eq:vareq-con}. Combining the results in \eqref{eq:convergence_mJ} with the formulation of quasi-equilibrium states \eqref{eq:inverse} with suitable shape and scale parameters as in \eqref{eqqe1}-\eqref{eqqe2}-\eqref{eqqe3} yields
\begin{equation}
\label{eq:convergence_infty_L1}
\| f_J^q - f_J^\infty\|_{L^1}\to 0, 
\end{equation}
as $t\to +\infty$, where 
\begin{equation}
\label{eq:equilibriumJ}
f_J^\infty = \dfrac{(\omega_J^\infty)^{\nu_J^\infty}}{\Gamma(\nu_J^\infty)}\left( \dfrac{1}{x}\right)^{\nu_J^\infty+1}\exp\left( -\dfrac{\omega_J^\infty}{x}\right)
\end{equation}

{We remark once more that an inverse Gamma density does not have finite moments of all orders, and that a moment of order \(r>0\) is finite if and only if
\(\nu_J(t)>r\).} Thus,  the mean values are finite if and only if
\(\nu_J(t)>1\), a condition that is satisfied for any $J \in \mathcal C$. 

Differently, since the variance is  finite if and only if $\nu(t) >2$ in \fer{eq:inverse}, their boundedness require a detailed balance between the values of the parameters $\sigma_J, J \in \mathcal C$, and the value of the difference $\beta - \delta(t)/k$. Hence, the boundedness of the variance requires  a suitable smallness of the variance of the unpredictable part of the elementary interactions\fer{cross_interactions}. 

\begin{remark}
We remark that, for the infectious population the shape parameter is decreasing in terms of the term  $\left(\beta - \frac{1}{k}\right)$, thus playing against of a bounded variance and promoting heterogeneity through the control strategy. Furthermore,  for the susceptible population the shape parameter is increasing in terms of the difference  $\left(\beta - \frac{\delta(t)}{k}\right)$, thus playing in favor of an unbounded variance. 
\end{remark}
\begin{remark}
For the inverse Gamma density \eqref{eq:inverse}, the value of the coefficient of variation is given by the formula
\begin{equation}\label{eq:CV}
 C\left(  f(x,\nu(t), \omega(t))\right) = \frac 1{\sqrt{\nu(t)-2}}.
\end{equation}
Hence, for the inverse Gamma density the coefficient of variation is dependent on the shape parameter only, and it is well-defined when $\nu(t) >2$.
In this case, it is comparable to resort to Gini index, since for an inverse gamma density is written in close form as
\begin{equation}\label{eq:Gini}
 G\left(  f(x,\nu(t), \omega(t))\right) = \frac{\Gamma\left(\nu(t)-\frac 12\right)} {{\sqrt{\pi}}\Gamma(\nu(t))}.
\end{equation}
Hence, for the inverse Gamma density also Gini index depends on the shape parameter only, and it is well-defined when $\nu(t) >1$. We remark that a relevant consequence of an analysis of the efficacy of the considered control in terms of Gini index is that its evaluation does not depend on the scale parameter of the densities.
\end{remark}

\subsection{Large time behaviour}

Convergence to equilibrium for Fokker–Planck-type equations is a fascinating issue that links statistical mechanics with classical inequalities. The standard approach is based on entropy methods, in which a Lyapunov functional  decreases along the flow, \cite{MR1842428}. Examples are the logarithmic Sobolev inequality and the Poincaré inequality  \cite{MR420249,MR1760620,MR4443116}. For systems, the coupling between components may break this structure. One then needs modified Lyapunov functionals to recover quantitative convergence toward equilibrium states. Proceeding as in \cite{10.1098/rspa.2025.0633} we define the $\dot{H}_{-p}$ norm as
\[
\| f\|_{\dot{H}_{-p}}^2 = \int_{\mathbb R}|\xi|^{-2p}|\hat{f}(\xi)|^2d\xi, \qquad p>\frac{1}{2},
\]
being $\hat{f}$ the Fourier transform of the probability density $f$. The following result holds. 
\begin{theorem}\label{th:conv}
Let $f_J(x,0)$, $J \in \mathcal C$, be  probability density functions on $\mathbb R_+$, such that $0<m_J(t) = \int_{\mathbb R_+}xf_J(x,t)<+\infty$ and $\sum_{J \in \mathcal C}m_J=1$. Provided $\| f_J(x,0)-f_J^\infty(x)\|_{\dot{H}_{-p}}<+\infty$ for $\frac{1}{2}<p<1$, with $f_J^\infty(x)$ given in \eqref{eq:equilibriumJ}. Then, the solution to the system of Fokker-Planck equations \eqref{FP1}-\eqref{FP2}-\eqref{FP3} is such that 
\[
\sum_{J \in \mathcal C}\| f_J-f_J^\infty\|_{\dot{H}_{-p}} \to 0, 
\]
as $t\to +\infty$ and $\frac{1}{2}<p<1$. 
\end{theorem}

\begin{proof}
We refer for the Appendix \ref{app:A} for the proof. 
\end{proof}

\section{Asymptotic Effects of the Control Beyond the Mean}\label{sec:controls}

\subsection{Case $\delta(t)=\delta$}

\begin{figure}[H]
    \centering
    \includegraphics[width=\textwidth]{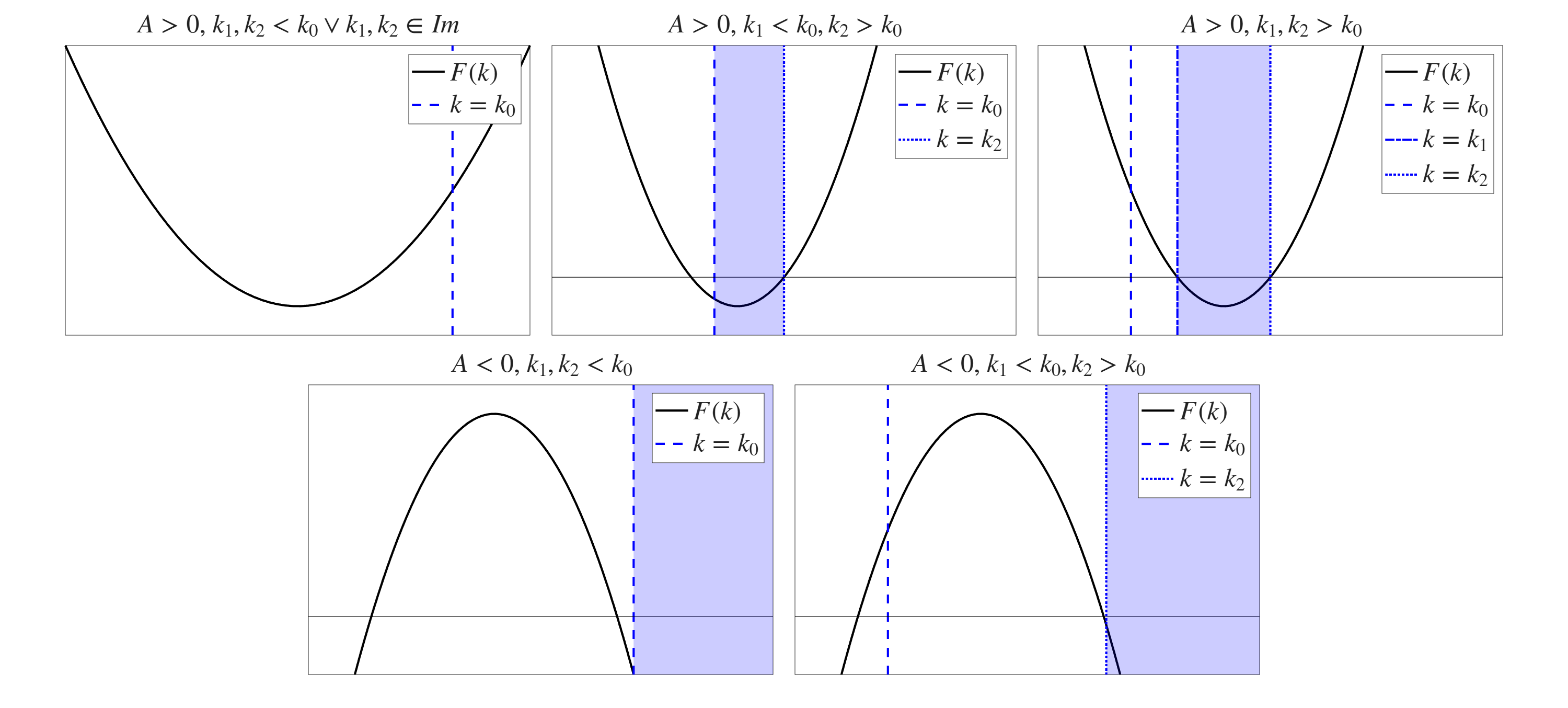}
    \caption{Location of the roots $k_1$ and $k_2$ of $F$  with respect to the threshold $k_0$ for varying parameters. The blue regions indicate the ranges of $k$ for which $V^{\infty}_{I,c}<V^{\infty}_{I,n}$ is satisfied, under condition \eqref{cond_var_ske}.”}
    \label{parabola}
\end{figure}

If the control strategy is assumed to be constant in time, i.e. when $\delta(t)=\delta>0$, the evolution of the controlled system is governed by the usual SIR model (when $\alpha=0$) and by the SIRS description (when $\alpha>0$) with a lower maximal infection rate.\\
In the latter case, when the loss of immunity is included, the system admits the disease free equilibrium $E_0^\infty$ and the endemic one $E_1^\infty$. It is easy to notice that, as expected, the control leads, at the equilibrium, to a reduction of infectious and recovered individuals. Furthermore, the basic reproduction number $\mathcal{R}_0=\frac{\beta-\delta/k}{\gamma}$ decreases, again showing a reduction of the infection process.\\
Despite the positive results on the average behavior, it is nevertheless interesting to to investigate, at least in the asymptotic state, higher-order moments, such as the variance and skewness, in order to gain insight into the distribution of the populations around their mean values and into the possible presence of heavier tails.\\
Here, we will denote the equilibrium quantities by $c$ for the controlled case and by $n$ for the uncontrolled case. More specifically, the variances for compartment $I$ can be rewritten as
\begin{align}
        V^{\infty}_{I,c}&=\frac{\sigma_I(m_{I,c}^\infty)^2}{2(\beta-\frac{\delta}{k})\theta-(\sigma_I+2(\beta-\frac{1}{k}))}\,,\quad m_{I,c}^\infty=\dfrac{\alpha}{\alpha+\gamma}\left[1-\dfrac{\gamma}{\beta-\delta/k}\right]\\
        V^{\infty}_{I,n}&=\frac{\sigma_I (m_{I,n}^{\infty})^2}{2\beta\theta-(\sigma_I+2\beta)}\,,\quad m_{I,n}^\infty=\dfrac{\alpha}{\alpha+\gamma}\left[1-\dfrac{\gamma}{\beta}\right]\,,
\end{align}
where both variances are assumed to be strictly positive and finite.\\
It is straightforward to see that the variance in the controlled case can be rewritten as follows
\begin{equation}
    V^{\infty}_{I,c}=\frac{\sigma_I [m_{I,N}^{\infty}-(m_{I,N}^{\infty}-m_{I,c}^{\infty})]^2}{2\beta\theta-(\sigma_I+2\beta)+\frac{2}{k}(1-\delta\theta)}\,,
\end{equation}
where $m_{I,N}^{\infty}>m_{I,c}^{\infty}$; hence, the condition
\begin{equation}\label{cond_var_ske}
    1-\delta\theta>0
\end{equation}
guarantees a reduction of the infectious variance in the presence of control, i.e. $V^{\infty}_{I,c}<V^{\infty}_{I,n}$. Furthermore, under the constraint \eqref{cond_var_ske}, the range of $\sigma_I$ values that ensure a finite controlled variance $V_{I,C}^\infty$ is wider than in the uncontrolled case.\\
If the condition \eqref{cond_var_ske} is not satisfied, several scenarios may arise. Indeed, if we regard the variances as functions of the parameter $k$, the sign of the difference $V^{\infty}_{I,c}-V^{\infty}_{I,n}$ is given by the sign of the function
\begin{equation}
    F(k)\,=\,Ak^2+Bk+C\,,
\end{equation}
where
\begin{align}
    A\,=\,\beta c_3[2\delta c_1c_3(c_3-\beta)+\beta c_2]\,,\quad B=\delta[\delta c_1(\beta^2-c_3^2)-2\beta c_2c_3^2]\,,\quad C=\delta^2c_2c_3^2>0\,,
\end{align}
with
\begin{align}
    c_1=2\beta\theta-(\sigma_I+2\beta)>0\,,\quad c_2=-2(1-\delta\theta)>0\,,\quad c_3=\beta-\gamma>0\,,
\end{align}
in the range $k>k_0=\max\left\{1/\delta,B/A\right\}$.\\
The possible scenarios, depicted in Figure \ref{parabola}, depend on on the sign of the coefficient $A$ (and hence on the concavity of the parabola defined by $F$) and on the positions of the roots $k_1$ and $k_2$ of $F$, if they exist, with respect to the threshold $k_0$, and clearly show that the reduction in the variance as a result of the controlled dynamics is not always possible. The range for parameter $k$, guaranteeing $V^{\infty}_{I,c}<V^{\infty}_{I,n}$, is highlighted with the blue region. 

\begin{figure}[H]
    \centering
    \includegraphics[width=\textwidth]{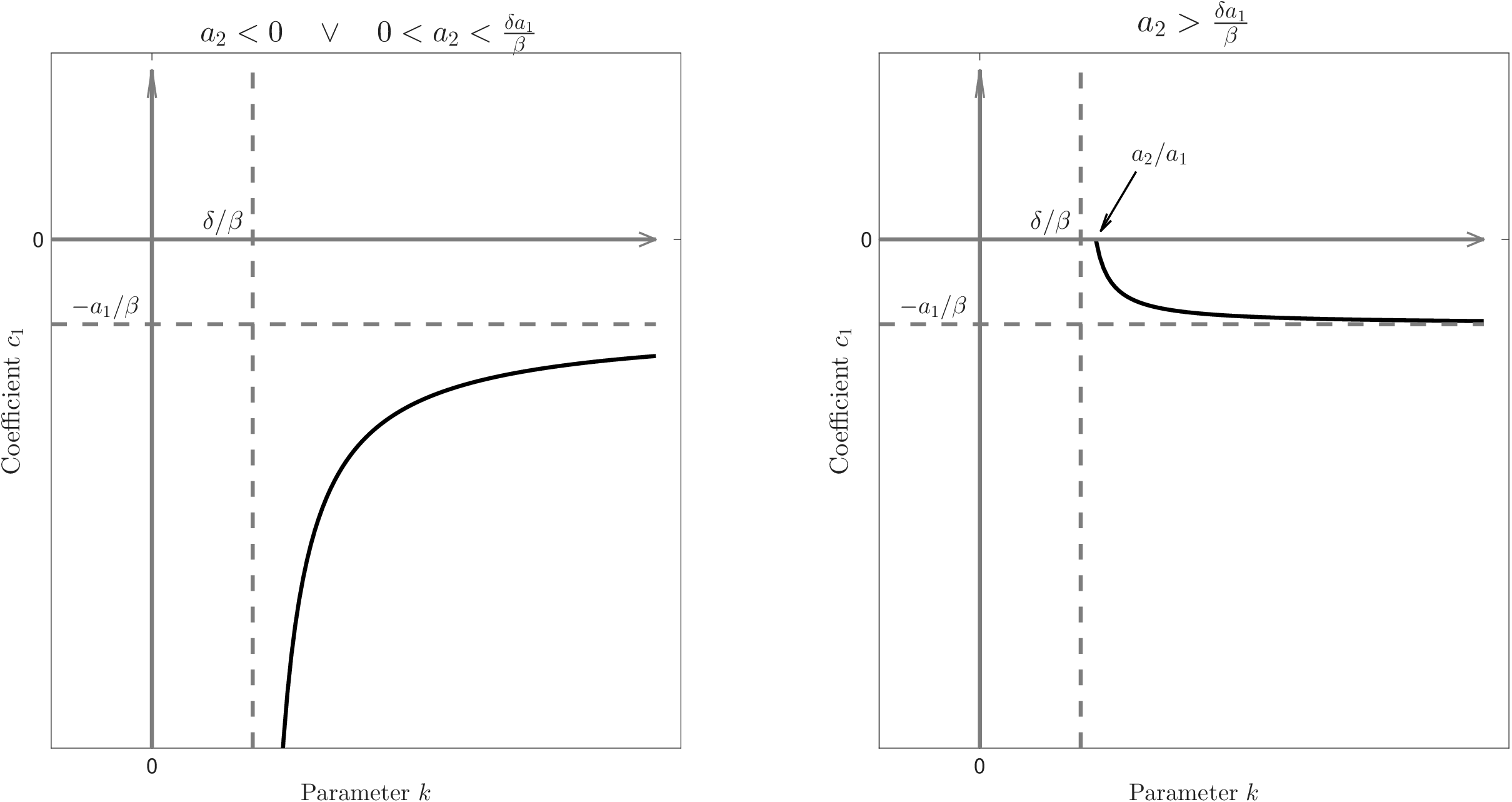}
    \caption{Plot of the coefficient $c_1$ as a function of the control parameter $k$ (see Eq. \eqref{coeff_c1}) for different parameter values.}
    \label{iperbole}
\end{figure}

With regard to skewness, for the inverse gamma distributions, it is defined as
\begin{equation}
    Sk(\nu)=\frac{4\sqrt{\nu-2}}{\nu-3}
\end{equation}
where the argument $\nu$ ($\nu>3$) denotes the shape parameter. Since this function is decreasing in its argument, a reduction in skewness requires the shape parameter in the controlled case to be higher than that in the uncontrolled case.\\
We can observe that 
\begin{equation}
    \nu_{I,c}=1+\dfrac{2\beta(\theta-1)}{\sigma_I}+\dfrac{2(1-\delta\theta)}{k\sigma_I}=\nu_{I,n}+\dfrac{2(1-\delta\theta)}{k\sigma_I}\,,
\end{equation}
and hence $\nu_{I,c}>\nu_{I,n}$ under the constraint \eqref{cond_var_ske}. Therefore, condition \eqref{cond_var_ske} guarantees a reduction in both the variance and skewness of compartment $I$ following the implementation of control, provided that the prescribed target (related to parameter $\delta$) is compatible with the available background resources (related to parameter $\theta$). Consequently, anomalous behaviors deviating from the mean behavior become progressively less likely. When condition \eqref{cond_var_ske} is not satisfied, a reduction in the mean does not necessarily guarantee a simultaneous reduction in the variance. Furthermore, the skewness is higher for any admissible value of $k$. These scenarios are therefore expected to exhibit greater variability and a higher probability of observing anomalous behavior.\\
When the loss of immunity is not included in the model, the solution approaches a disease-free equilibrium selected by the initial data; the population experiences an epidemic wave that dies out, moving part of the susceptible population into the recovered compartment. The asymptotic value of $m_R$, which is solution of 
\begin{equation}
    1-m_R^\infty-m_S(0)\exp\left\{-\dfrac{\beta-\delta/k}{\gamma}(m_R^\infty-m_R(0))\right\}=0\,,
\end{equation}
is lower with respect to the uncontrolled case, clearly showing that the epidemic wave affected a smaller number of individuals; the corresponding susceptible variance must instead be evaluated through \eqref{eq:memS}, and its ordering cannot be inferred from that of $m_S^\infty$ alone. Furthermore, even in the controlled case, the asymptotic equilibrium values exhibit a dependence on the initial condition.\\
In the absence of reinfection ($\alpha=0$), one has
\begin{equation}
    \dfrac{dm_I}{dm_S}=-1+\dfrac{\gamma}{\beta-\delta/k}\,\dfrac{1}{m_S}\,,
\end{equation}
and the epidemic peak occurs when $m_S=m_S^*=\dfrac{\gamma}{\beta-\delta/k}$, or, equivalently, when $m_S=m_S^*=\dfrac{1}{R_0}$, with $R_0=\dfrac{\beta-\delta/k}{\gamma}$ being the basic reproduction number under control; the classical value of the basic reproduction number ($\beta/\gamma$) is recovered in the limit $k\rightarrow +\infty$.\\
By integration, we can explicitly derive
\begin{equation}
    m_I(m_S)=1-m_s+\dfrac{1}{R_0}\log m_S\,,
\end{equation}
and hence, when $m_S=m_S^*$, we obtain the value of the infectious peak
\begin{equation}
    m_I=m_I^*=1-\dfrac{1+\log(R_0)}{R_0}\,;
\end{equation}
in the regime individuated by the pair $(m_S,m_I)=(m_S^*,m_I^*)$, the variance of the infectious compartment evolves as
\begin{equation}
    V_I(t)=C\exp(c_1\,t)-c_2/c_1\,,
\end{equation}
where $c_1=\left[\sigma_I+2\left(\beta-\frac{1}{k}\right)\right]m_S^*-2\gamma \theta$, $c_2=\sigma_Im_S^*(m_I^*)^2$ and $C$ is a proper constant depending on the initial condition.\\
In the absence of reinfection, the epidemic dies out, implying that the variance must also vanish asymptotically. This requires the coefficient $c_1$ to be negative for all admissible values of $k$; moreover, it is of particular interest to investigate how the asymptotic decay rate depends on the control parameter.\\
As a function of the parameter $k$, the coefficient $c_1$ describes a hyperbola
\begin{equation}\label{coeff_c1}
    c_1(k)=\dfrac{-a_1k+a_2}{\beta k-\delta}\,,
\end{equation}
where $a_1=-\gamma[\sigma_I-2\beta(\theta-1)]>0$ and $a_2=-2\gamma(1-\delta\theta)$, and its trend for increasing control parameter depends on the choice of the remaining ones. The possible scenarios, depicted in Figure \ref{iperbole}, indicate that, even in the absence of reinfection, the condition \eqref{cond_var_ske} results in a faster decrease in the variance of the infectious compartment, when the control is active. Conversely, when this condition is not met, the decrease can be slower under the constraint 
\begin{equation}
    \delta>\dfrac{2\beta}{\sigma_I+2\beta}\,;
\end{equation}
in other words, the threshold in the objective functional given by $\delta$ should not be set too high if the control is also expected to have a beneficial effect on the infectious variance.
Let us consider now the time dependent case.\\ 

\subsection{Case $\delta(t) = m_S(t)$}\label{rem:var_mS}
Let $\delta(t)=m_S(t)$, $\alpha>0$, and let
$E_{1,-}^\infty-=(m_{S,-}^\infty,m_{I,-}^\infty,m_{R,-}^\infty)$ be the admissible endemic equilibrium, which
exists for $k>\max\{1/\beta,4\gamma/\beta^2\}$ with $m_{S,-}^\infty<1$. Since the
variance equation in \eqref{eq:var-con} for the infectious compartment
does not depend explicitly on $\delta(t)$, the target enters the
asymptotic variance only through the mean values. Using the equilibrium
relation $\beta m_{S,-}^\infty -(m_{S,-}^\infty)^2/k=\gamma$ in \eqref{eq:vareq-con}, we
obtain
\begin{equation}\label{eq:VI_mS}
V^\infty_{I,c}=\frac{\sigma_I\,(m_{I,-}^\infty)^2}
{2\beta(\theta-1)-\sigma_I+\frac{2}{k}\left(1-\theta m_{S,-}^\infty\right)},
\qquad
V^\infty_{I,n}=\frac{\sigma_I\,(m^\infty_{I,n})^2}
{2\beta(\theta-1)-\sigma_I},
\end{equation}
which has the same structure as in the case of a constant target, with
$\delta$ replaced by $m_{S,-}^\infty$. Since $m_{S,-}^\infty>\gamma/\beta$, we have
$m_{I,-}^\infty<m^\infty_{I,n}$, and therefore the condition
\begin{equation}\label{eq:cond_mS}
1-\theta m_{S,-}^\infty>0
\end{equation}
guarantees $V^\infty_{I,c}<V^\infty_{I,n}$. Moreover, the shape parameter
of the infectious equilibrium satisfies
$\nu_{I,c}=\nu_{I,n}+2(1-\theta m_{S,-}^\infty)/(k\sigma_I)$, so that
\eqref{eq:cond_mS} also implies a reduction of the skewness. Finally,
by \eqref{eq:CV}, the asymptotic coefficient of variation reads
\begin{equation*}
\left(C^\infty_{I,c}\right)^2=\frac{1}{\nu_{I,c}-2}
=\frac{\sigma_I}{2\beta(\theta-1)-\sigma_I+\frac{2}{k}\left(1-\theta m_{S,-}^\infty\right)},
\end{equation*}
and hence $C^\infty_{I,c}<C^\infty_{I,n}$ if and only if
\eqref{eq:cond_mS} holds. Therefore, \eqref{eq:cond_mS} is sufficient for
the reduction of the variance and the skewness, and it is necessary and
sufficient for the reduction of the relative heterogeneity of the
infectious population.

At variance with the case of constant $\delta$, the target is now
endogenous. Differentiating the equilibrium relation, we get
\[
\frac{d m_{S,-}^\infty}{dk}=-\frac{(m_{S,-}^\infty)^2}{k^2\left(\beta-2m_{S,-}^\infty/k\right)}<0,
\]
since $m_{S,-}^\infty<\beta k/2$. Hence $m_{S,-}^\infty$ increases from $\gamma/\beta$
(as $k\to+\infty$) to $2\gamma/\beta$ (as $k\to 4\gamma/\beta^2$) when
the control becomes stronger. Three regimes follow:
\begin{itemize}
\item if $\beta\ge 2\gamma\theta$, then $m_{S,-}^\infty<1/\theta$ for every
admissible $k$, and the control reduces the coefficient of variation of
the infectious compartment;
\item if $\gamma\theta<\beta<2\gamma\theta$, condition
\eqref{eq:cond_mS} holds if and only if $k>k^*$, where
\[
k^*=\frac{1}{\theta(\beta-\gamma\theta)};
\]
\item if $\beta\le\gamma\theta$, condition \eqref{eq:cond_mS} is never
satisfied.
\end{itemize}
In particular, in the intermediate regime, a stronger control, i.e.\
$k<k^*$, lowers the mean number of infectious individuals but increases
their relative heterogeneity. 

As done in the previous case, also here we can analyze the scenario without loss of immunity. Once again, the solution approaches a disease-free equilibrium selected by the initial data and the population experiences an epidemic wave. As expected, the asymptotic value of $m_R$, solution of 
\begin{equation}
    1-m_R^\infty-\dfrac{k\beta m_S(0)e^{-\frac{\beta}{\gamma}(m_R^\infty-m_R(0))}}{k\beta -m_S(0)+m_S(0)e^{-\frac{\beta}{\gamma}(m_R^\infty-m_R(0))}}=0\,,
\end{equation}
is lower with respect to the uncontrolled case, and a smaller number of individuals has been affected.

\begin{figure}
    \centering
    \includegraphics[width=0.48\linewidth]{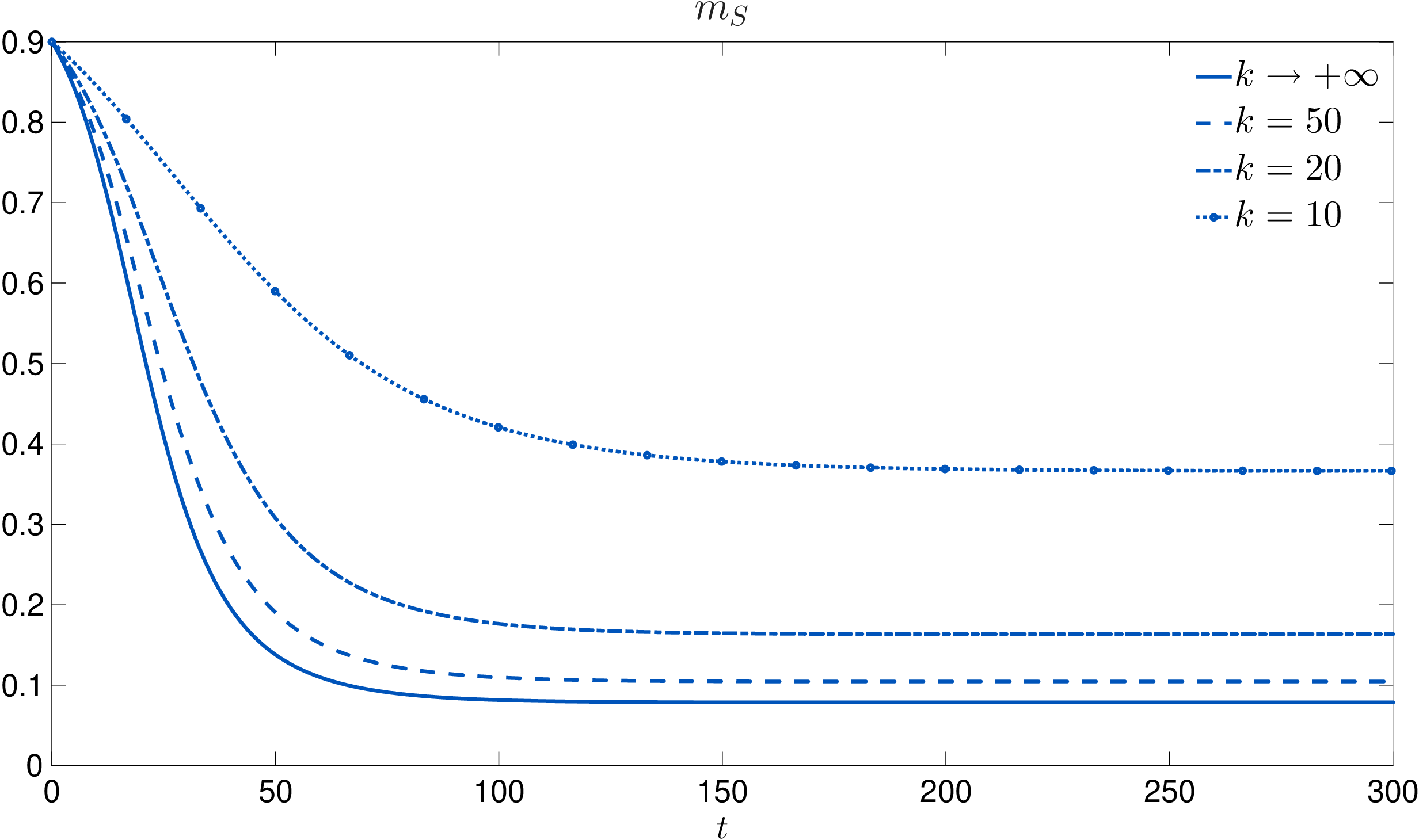}\hfill
    \includegraphics[width=0.48\linewidth]{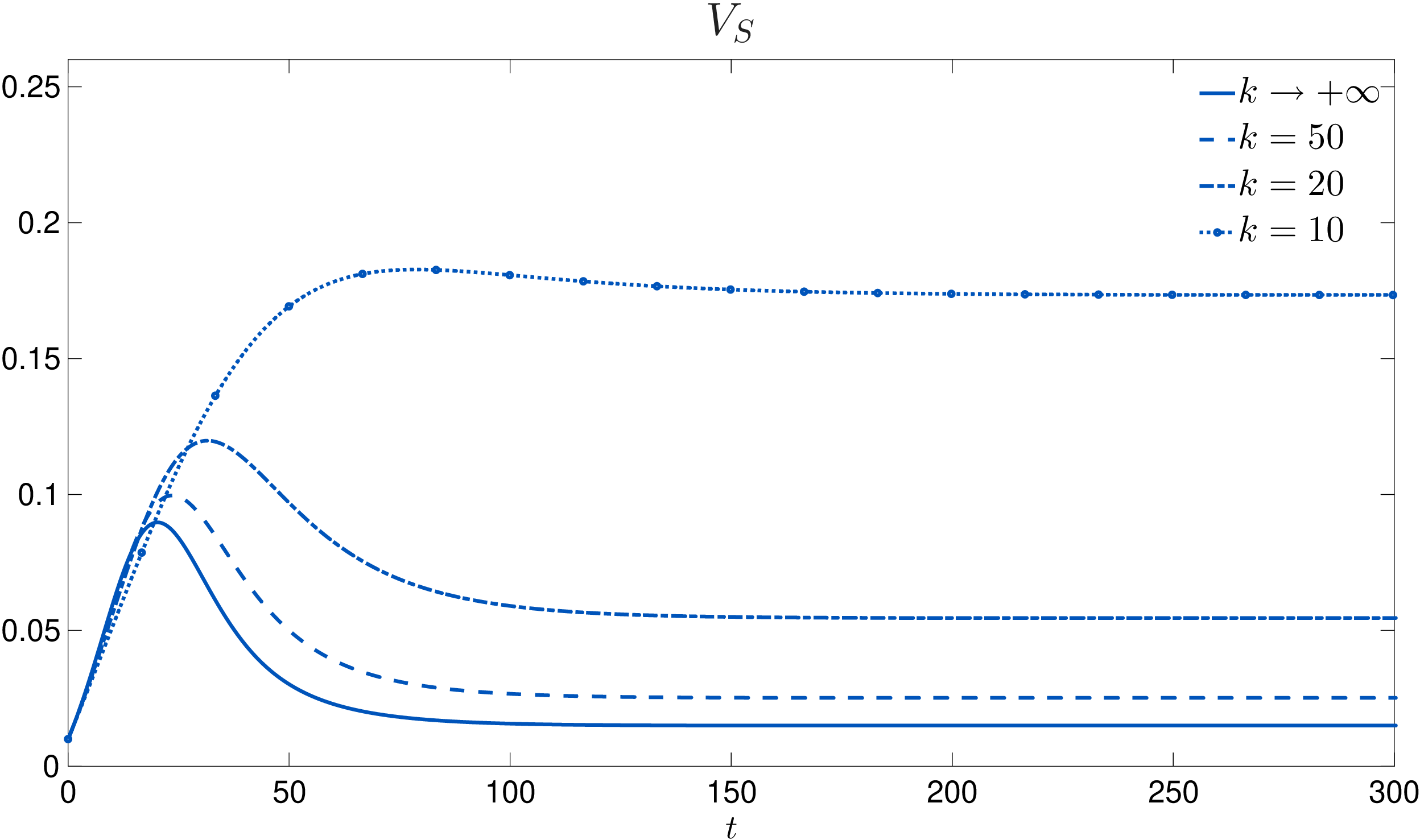}\par\smallskip
    \includegraphics[width=0.48\linewidth]{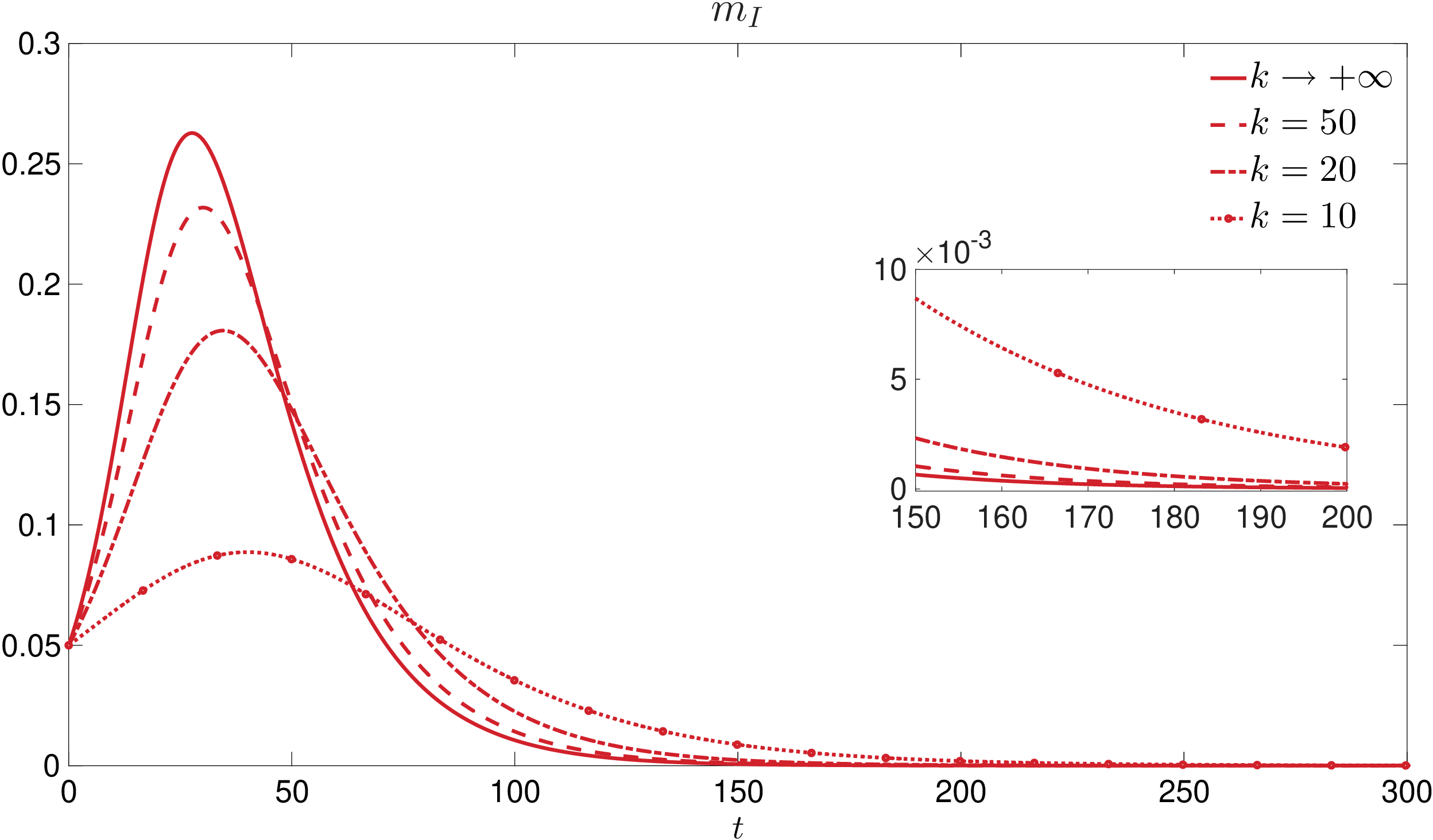}\hfill
    \includegraphics[width=0.48\linewidth]{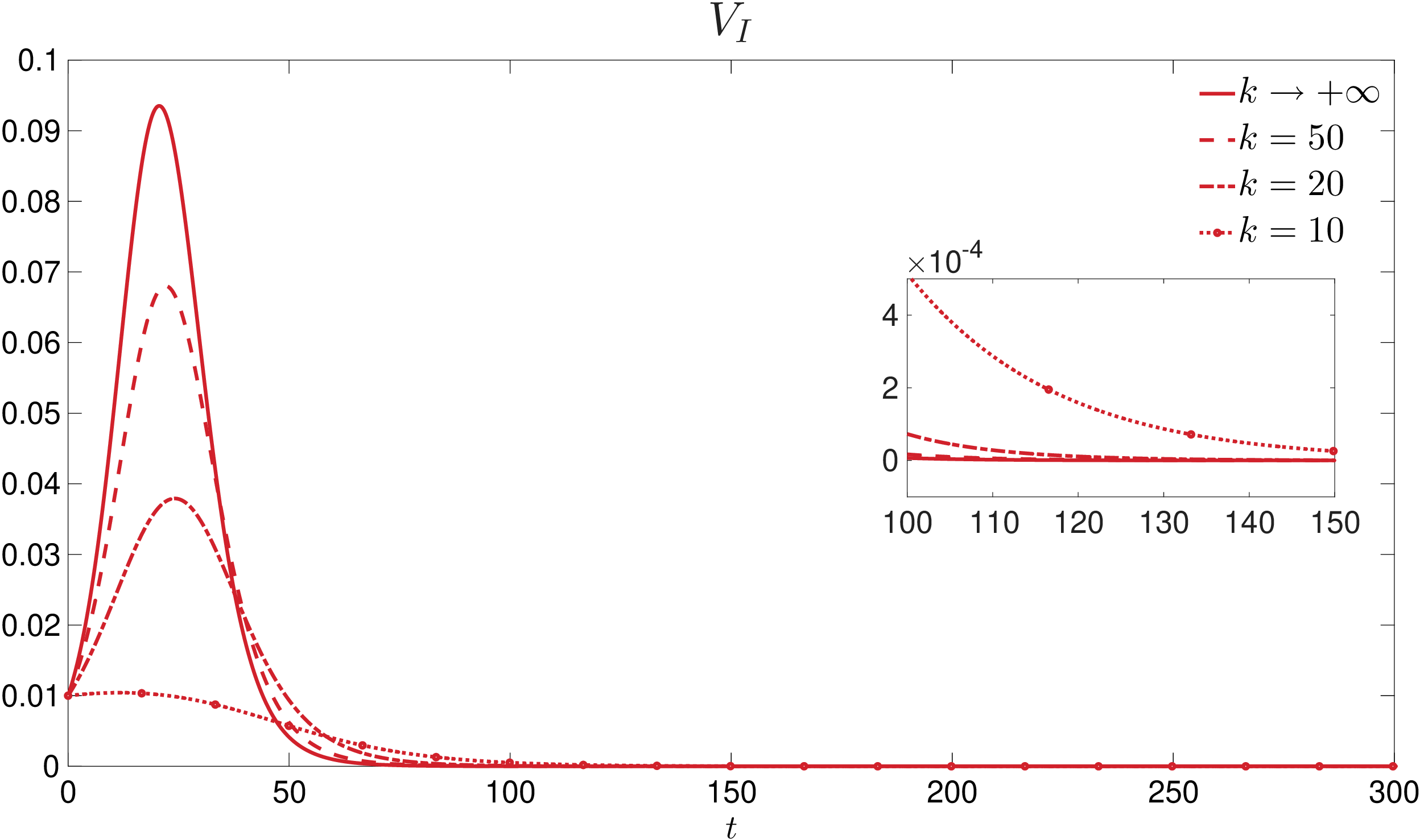}\par\smallskip
    \includegraphics[width=0.48\linewidth]{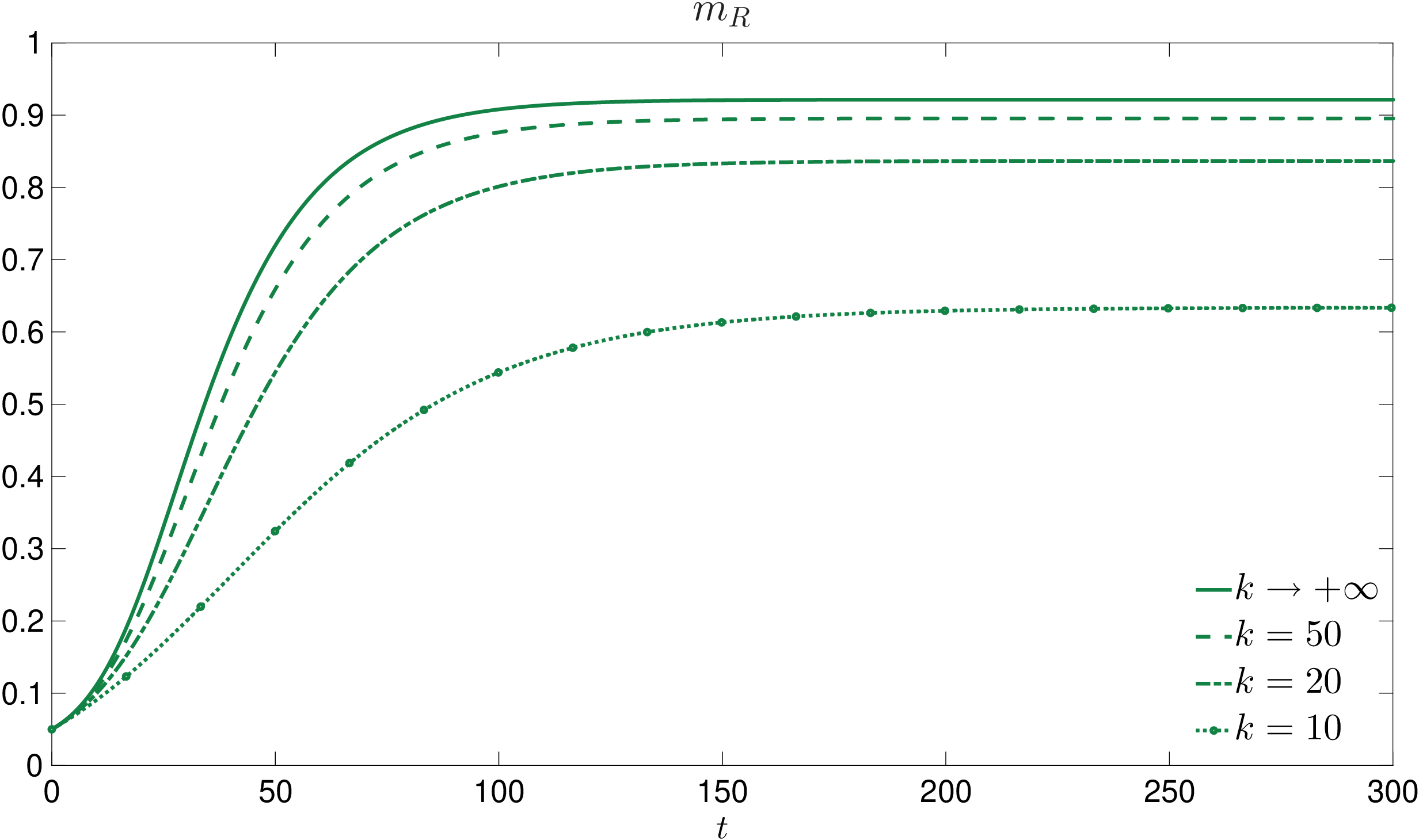}\hfill
    \includegraphics[width=0.48\linewidth]{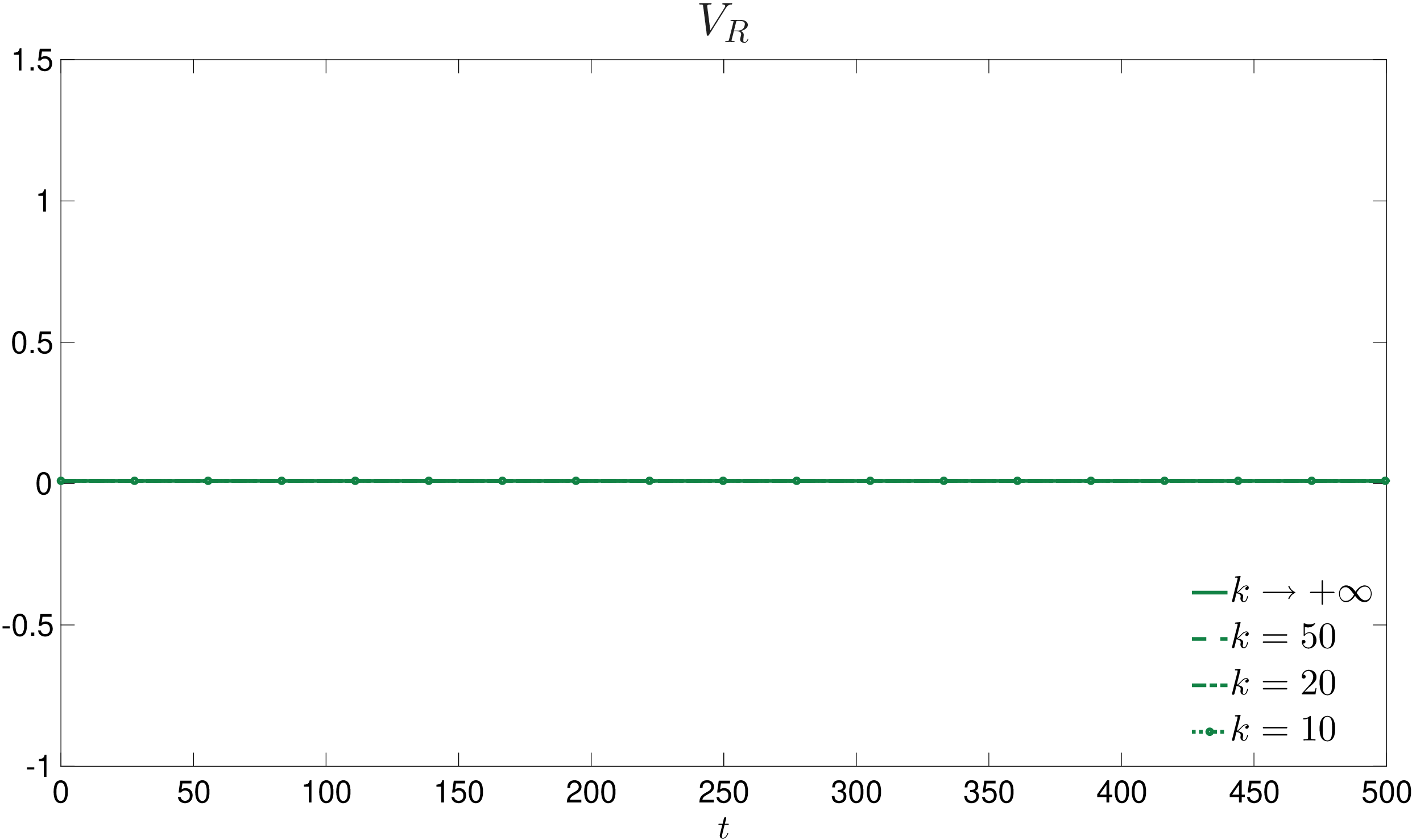}
    \caption{\textbf{Test I}. Time evolution of the mean (left) and variance (right) for susceptible (top), infectious (middle), and recovered (bottom) compartments, when the control is assumed to be constant ($\delta=0.9$) and no re-infection is taken into account ($\alpha=0$). The parameter $\theta$ related to the availability of medical treatments is set equal to 2. Each panel compares the uncontrolled case with the
    controlled runs.}
    \label{deltaconst_noreinfection}
\end{figure}

\section{Numerical Tests}
\label{sec:numerics}
In this section, we illustrate the theoretical results obtained in the previous section and we show how the presented approach can describe real scenarios.  In more detail, in Section \ref{sect:caseI} we propose several numerical experiments in the case of a constant in time control strategy. In Section \ref{sect:caseII} we consider the case in this the control is proportional to the quantity $m_S(t)$ as originally developed in \cite{albi2021control}. 
In Section \ref{sect:caseIII}  we consider real data of the COVID-19 pandemic in Italy. Data will define the diffusion of the infection in the 20 regions. A summary of the setup of numerical results is provided in Section \ref{sect:setup}. 

\subsection{Setup of Numerical Results}\label{sect:setup}

The model parameters are chosen in agreement with \cite{10.1098/rspa.2025.0633}, 
\begin{equation}
    \beta=\frac{2}{10},\qquad \gamma=\frac{1}{14},\qquad 
\alpha=\frac{1}{50},\qquad \sigma_S=\sigma_I=\frac{1}{10},\qquad
\sigma_R(\alpha)=\alpha\,.
\label{parameters_values}
\end{equation}
The moment equations are then solved using a classical Runge–Kutta method, with time step $\Delta t=0.1$ and initial data prescribed as 
\begin{equation}
    (m_S(0),m_I(0),m_R(0))=(0.9,0.05,0.05)\,,\qquad V_S(0)=V_I(0)=V_R(0)=0.01\,.
    \label{initial_conditions}
\end{equation}
We vary the parameter \(\theta\) over the range \((1,\infty)\) to explore different scenarios. For structure preserving schemes, we consider a uniform grid over the interval $[0,L]$, \textcolor{red}{$L = 12$?}, which is discretized with $N_x = 801$ grid points. We implement a sixth-order discretization in space with step $\Delta x$ and a second order semi-implicit discretization in time with step $\Delta t = 0.5\Delta x$. We define the initial distributions as the following lognormal densities
\begin{equation}
\begin{split}
\label{eq:init_f}
f_S(x,0) &= \dfrac{1}{x\sigma\sqrt{2\pi}}\exp\left\{ -\dfrac{(\ln(x) - \mu)^2}{2\sigma^2}\right\}, \qquad \sigma = 0.01, \mu = 0.9, \\
f_I(x,0) &= f_R(x,0) = \dfrac{1}{x\sigma\sqrt{2\pi}}\exp\left\{ -\dfrac{(\ln(x) - \mu)^2}{2\sigma^2}\right\}, \qquad \sigma = 0.01, \mu = 0.05. 
\end{split}
\end{equation}

\begin{figure}
    \centering
    \includegraphics[width=0.32\linewidth]{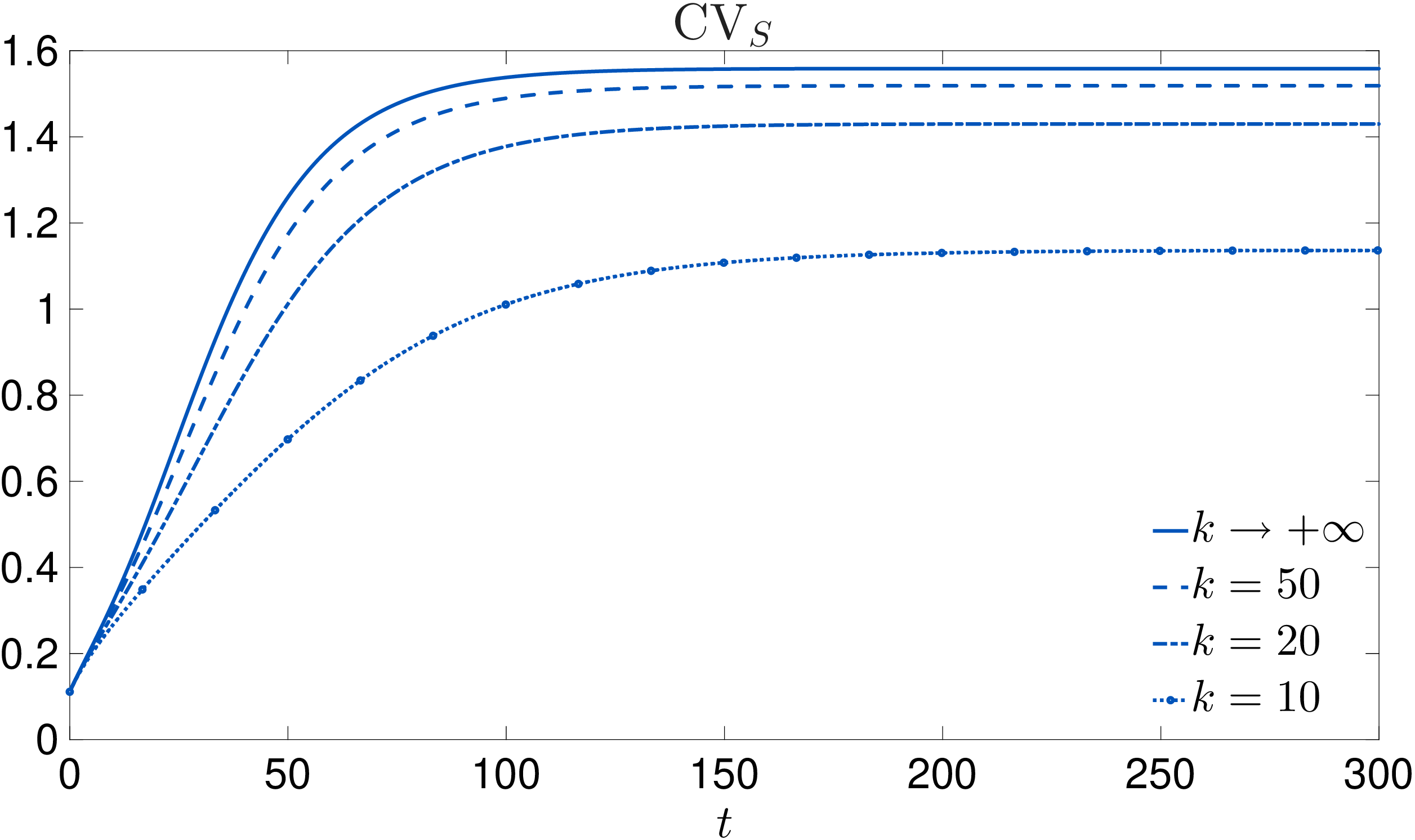}\hfill
    \includegraphics[width=0.32\linewidth]{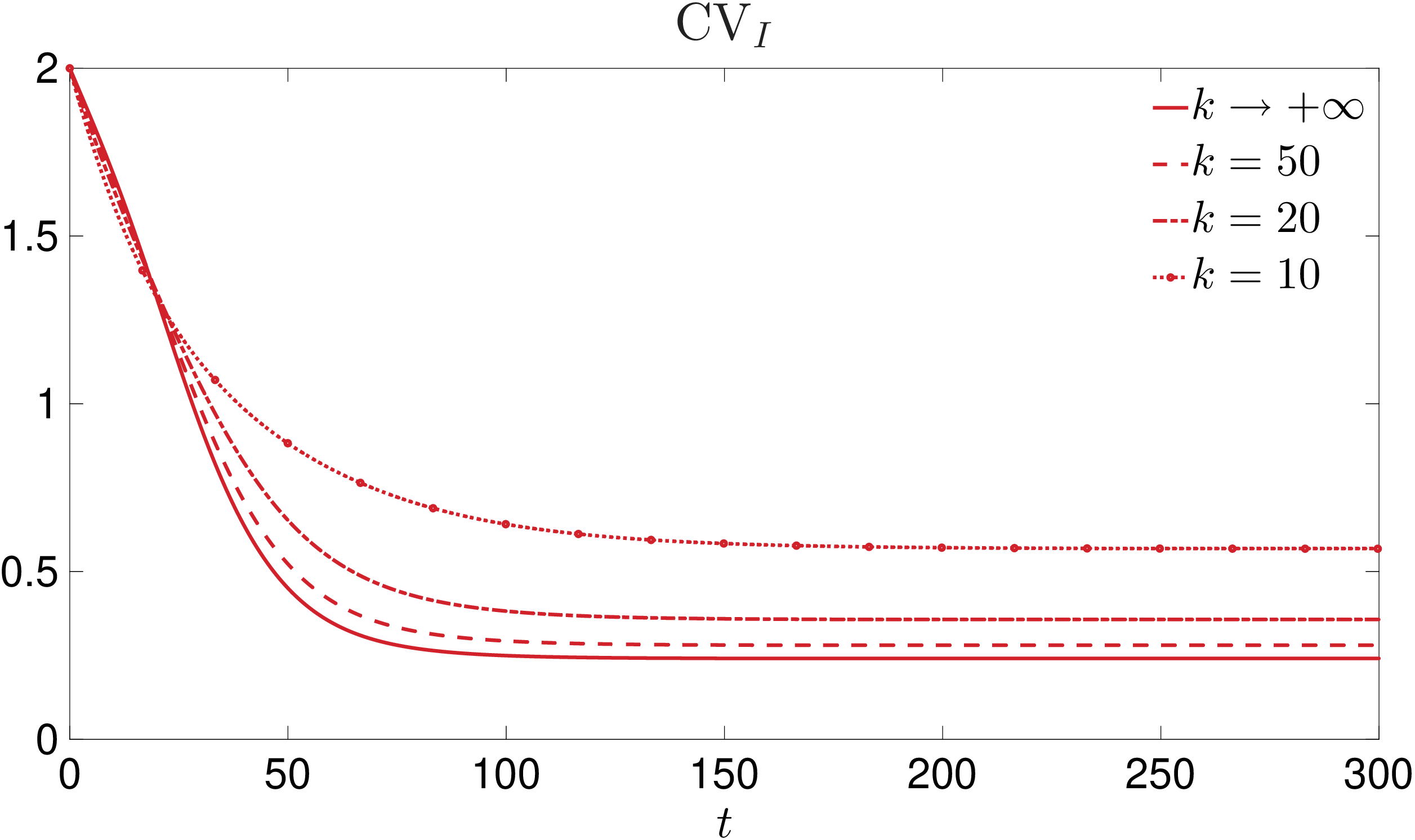}\hfill
    \includegraphics[width=0.32\linewidth]{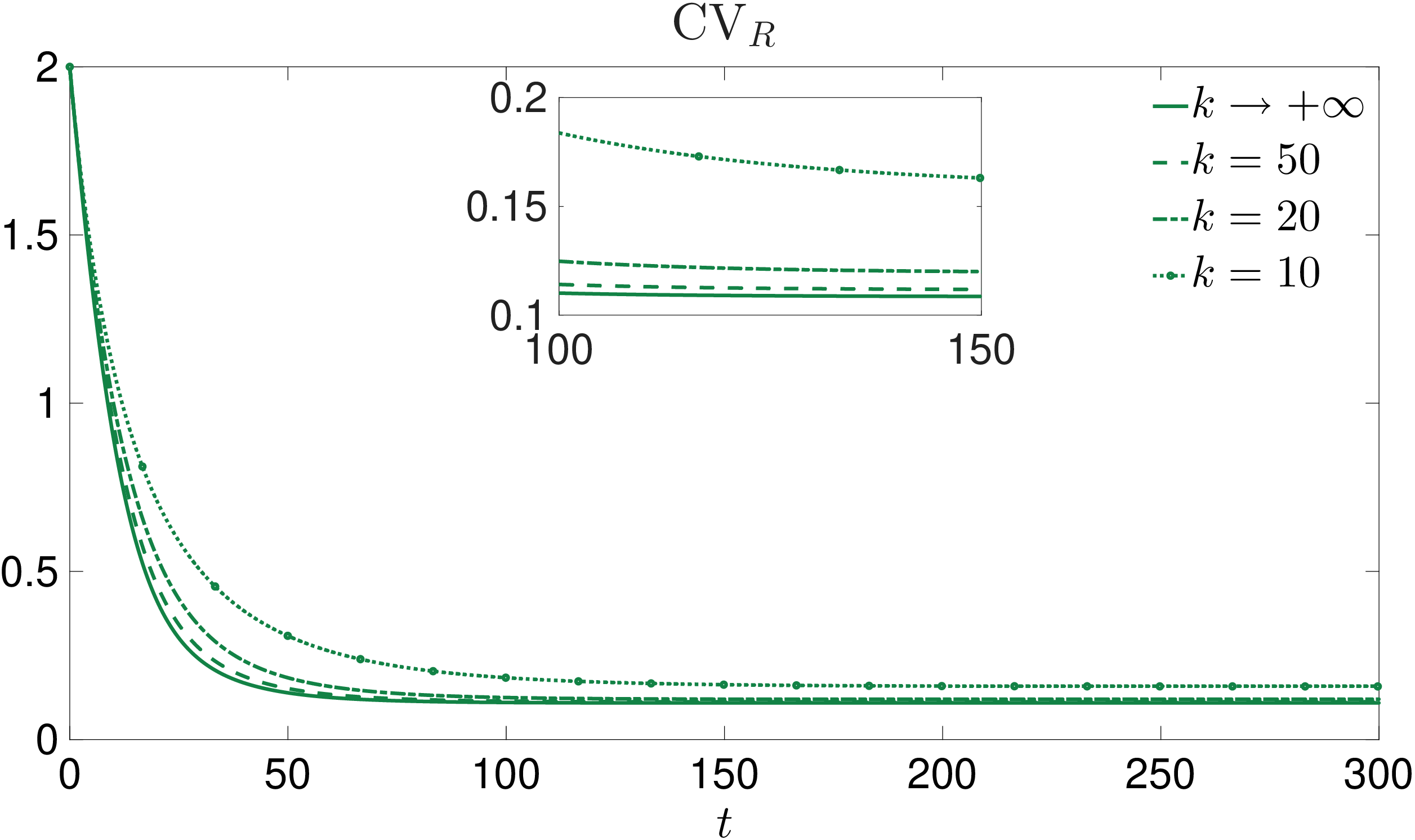}
    \caption{\textbf{Test I}. Time evolution of the coefficient of variation for susceptible (left), infectious (middle), and recovered (right) compartments, when the control is assumed to be constant ($\delta=0.9$) and no re-infection is taken into account ($\alpha=0$). The parameter $\theta$ related to the availability of medical treatments is set equal to 2. Each panel compares the uncontrolled case with the
    controlled runs.}
    \label{CV_noreinfection}
\end{figure}

\subsection{Test I: constant $\delta$}\label{sect:caseI}

We first consider the case of constant $\delta=0.9$. We first consider the scenario in which reinfection is absent ($\alpha=0$). Figure \ref{deltaconst_noreinfection} illustrates the evolution of the moments of the three compartments for different values of the parameter $k$, confirming the extinction of the epidemic over long time horizons. The results also highlight the effectiveness of the control strategy in reducing the mean number of infected individuals compared with the uncontrolled scenario. Furthermore, the epidemic peak decreases as $k$ decreases. This behaviour reflects the role of $k$ in the control strategy: lower values of $k$ assign less weight to operational costs and place greater emphasis on achieving the prescribed threshold, thereby resulting in a more stringent control intervention. Despite the reduction in the epidemic peak observed for decreasing values of $k$, the system exhibits a slower convergence towards its equilibrium state. This effect is particularly evident in the temporal evolution of both the mean and the variance of the infected compartment.

\begin{figure}
    \centering
    \includegraphics[width=0.48\linewidth]{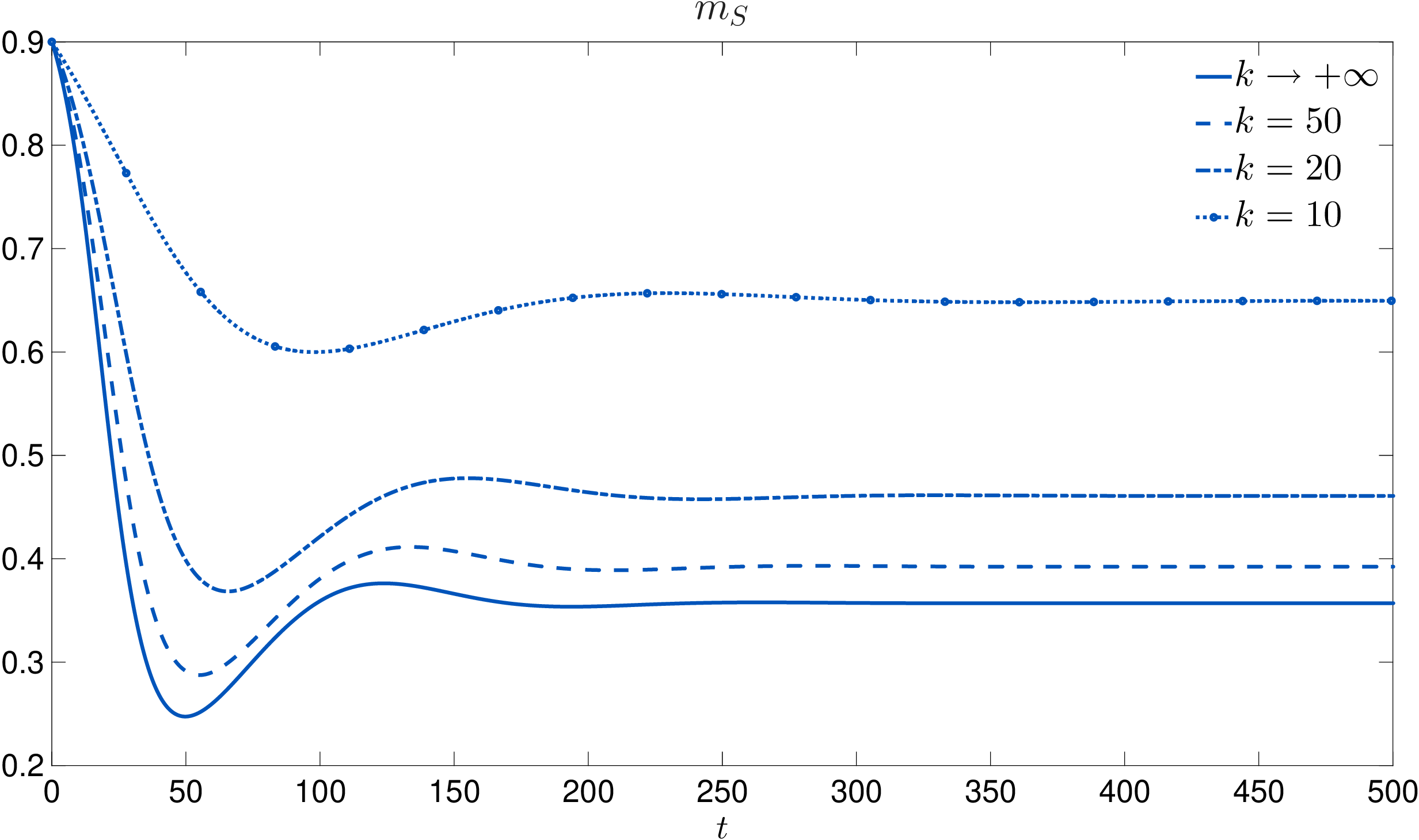}\hfill
    \includegraphics[width=0.48\linewidth]{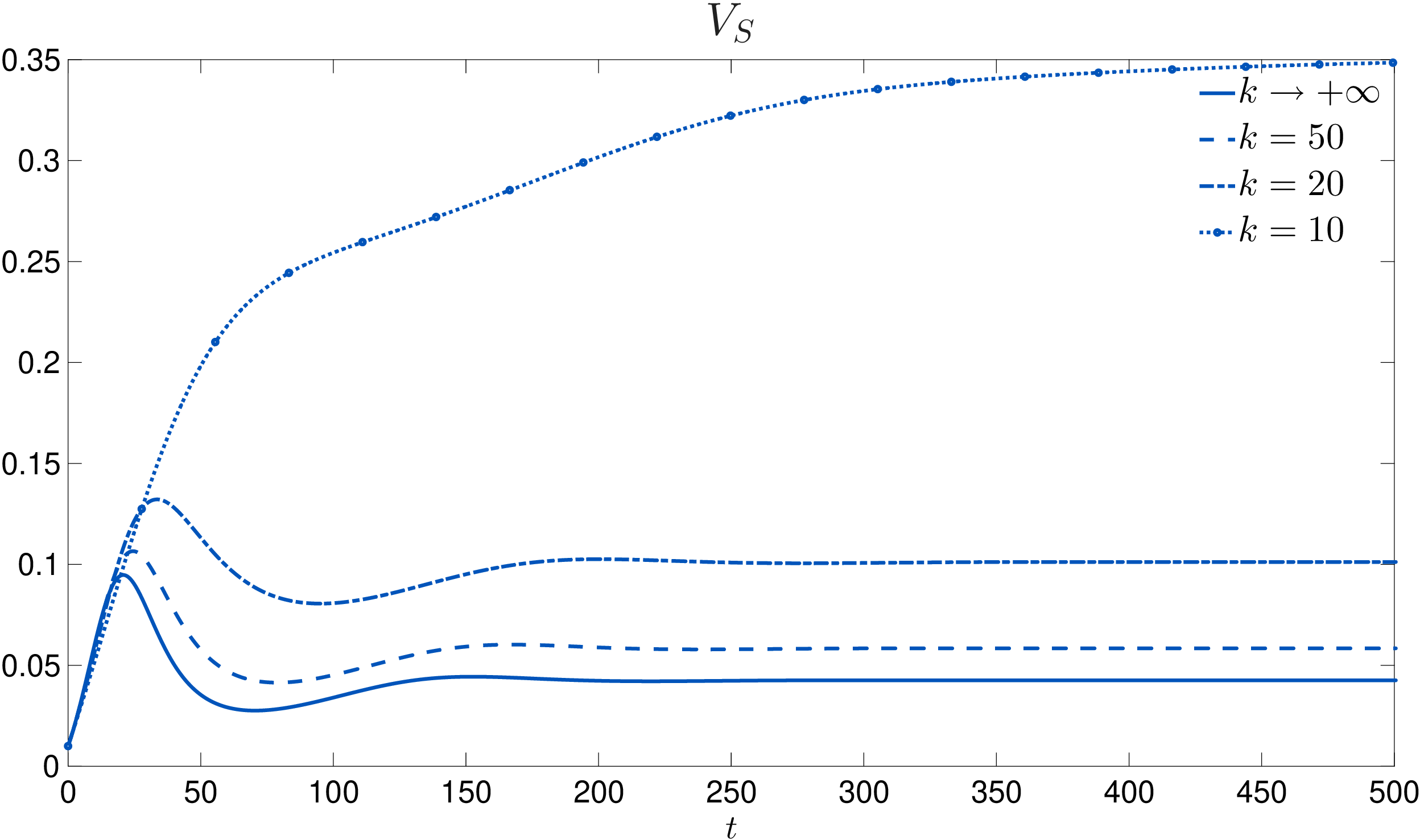}\par\smallskip
    \includegraphics[width=0.48\linewidth]{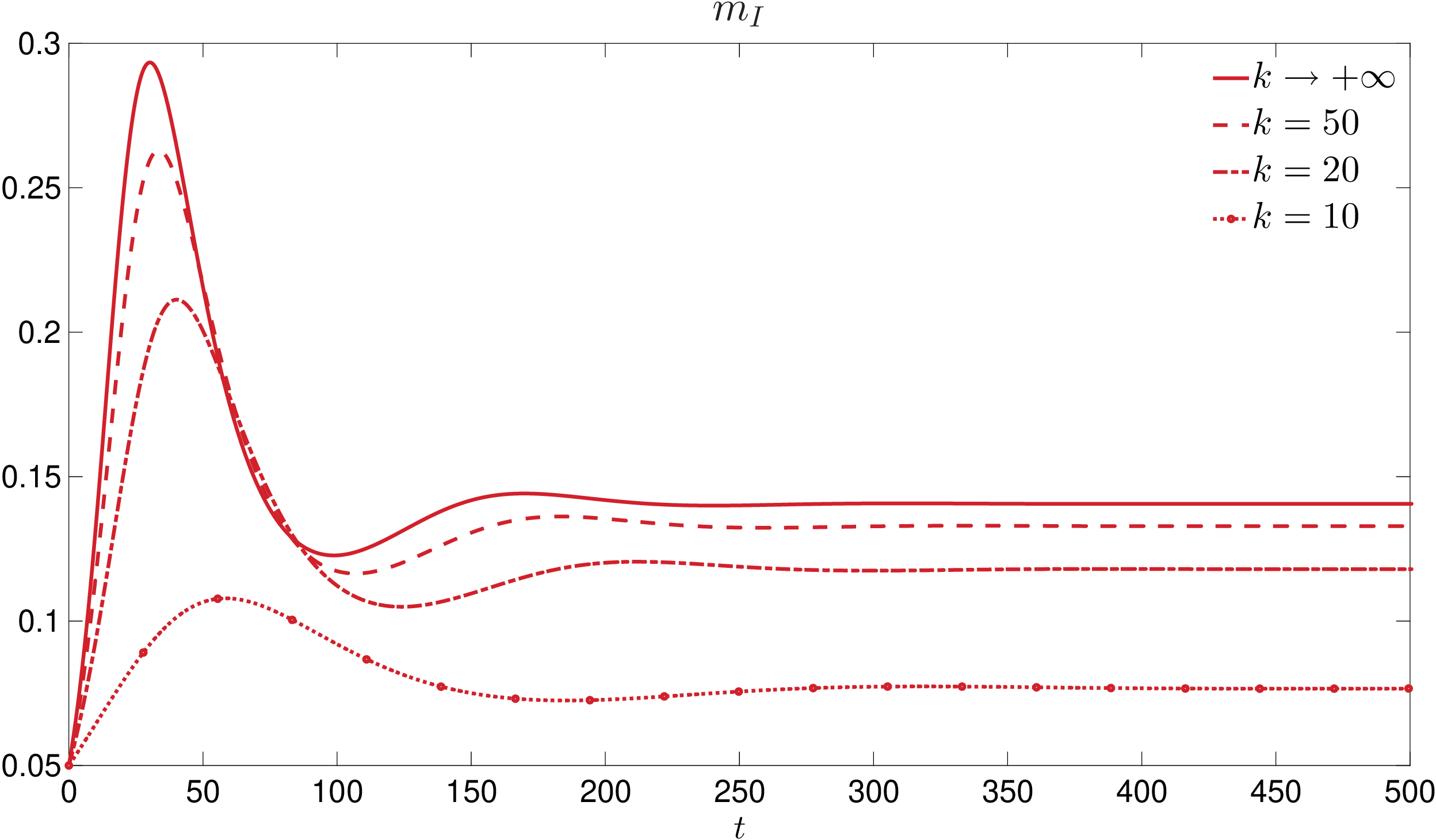}\hfill
    \includegraphics[width=0.48\linewidth]{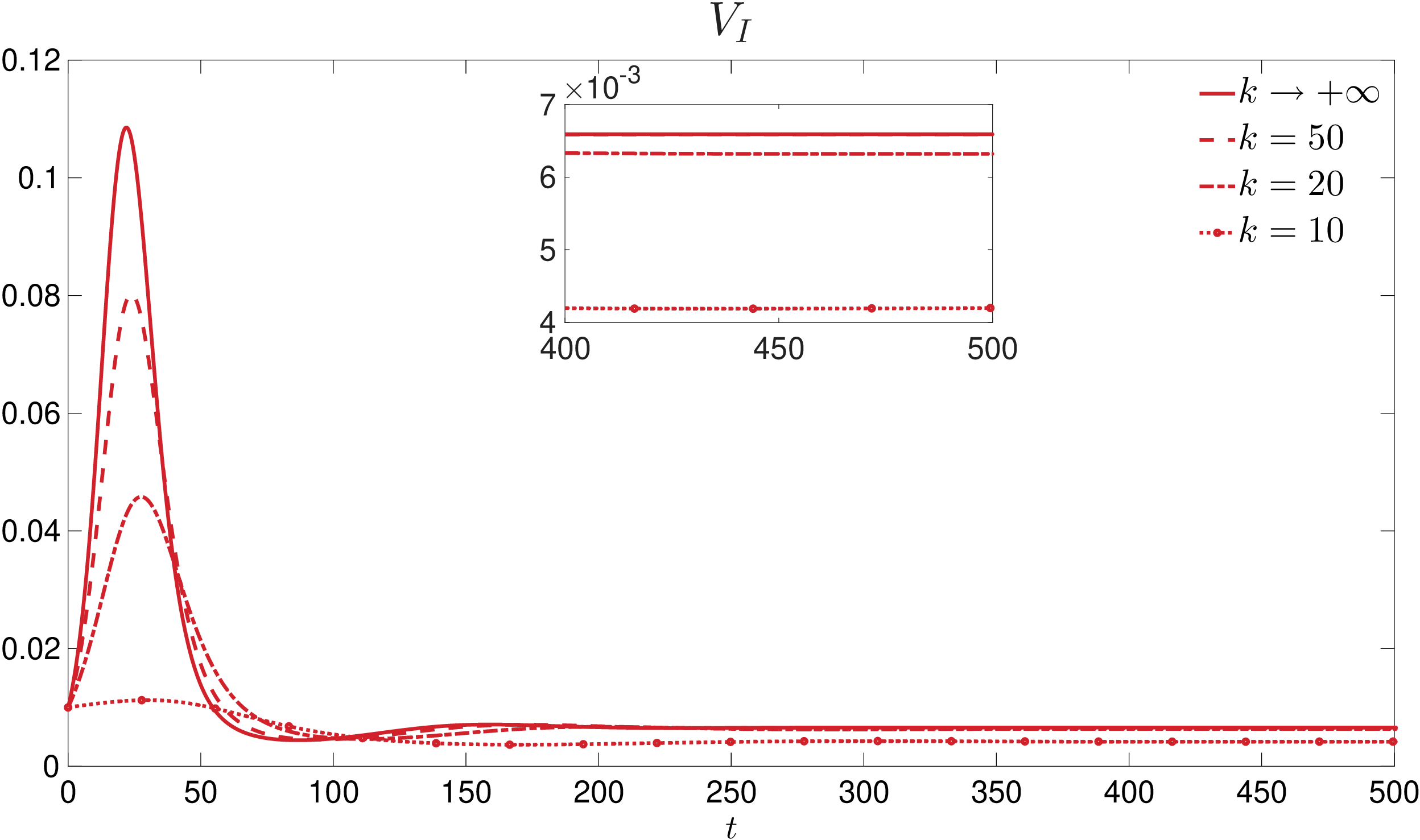}\par\smallskip
    \includegraphics[width=0.48\linewidth]{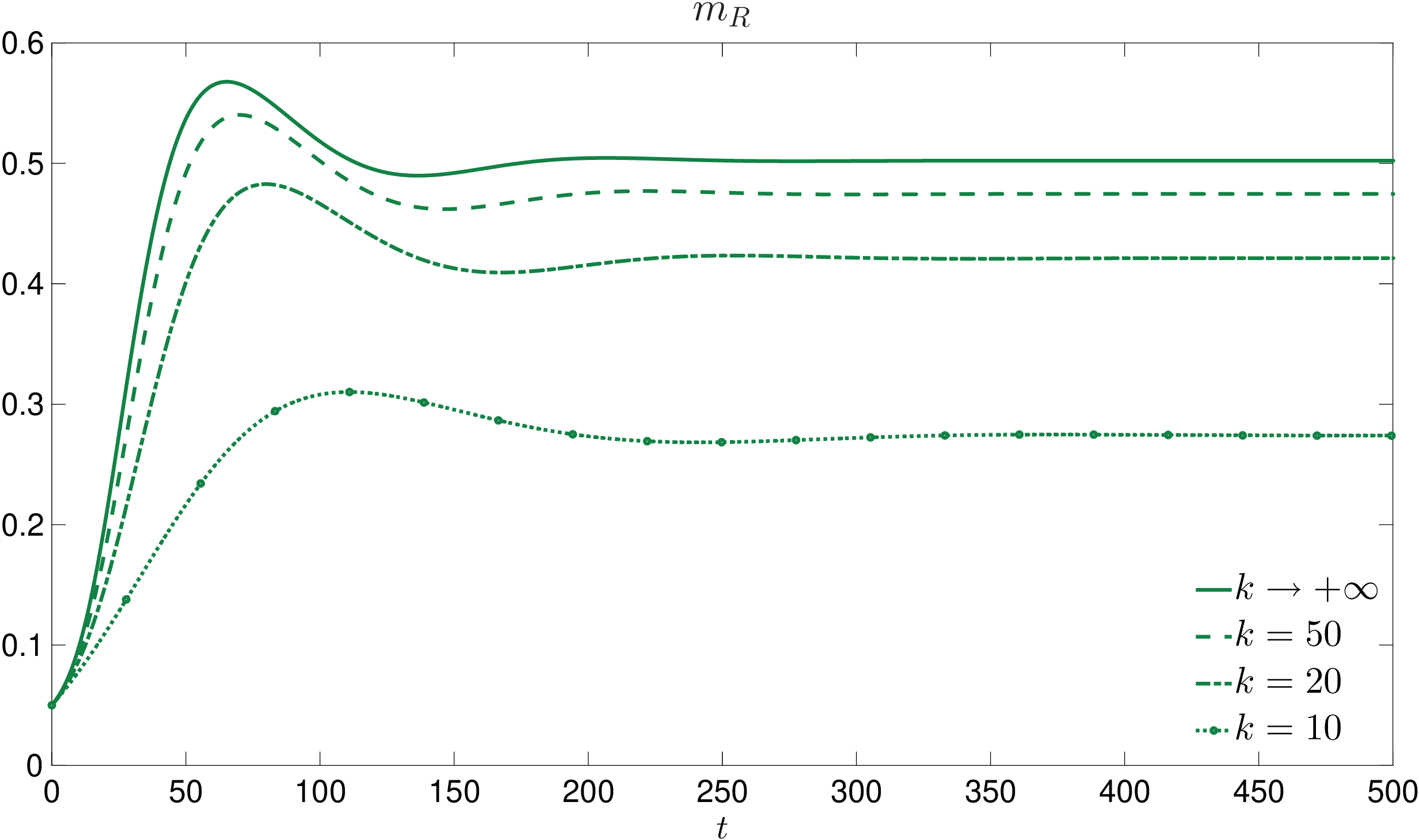}\hfill
    \includegraphics[width=0.48\linewidth]{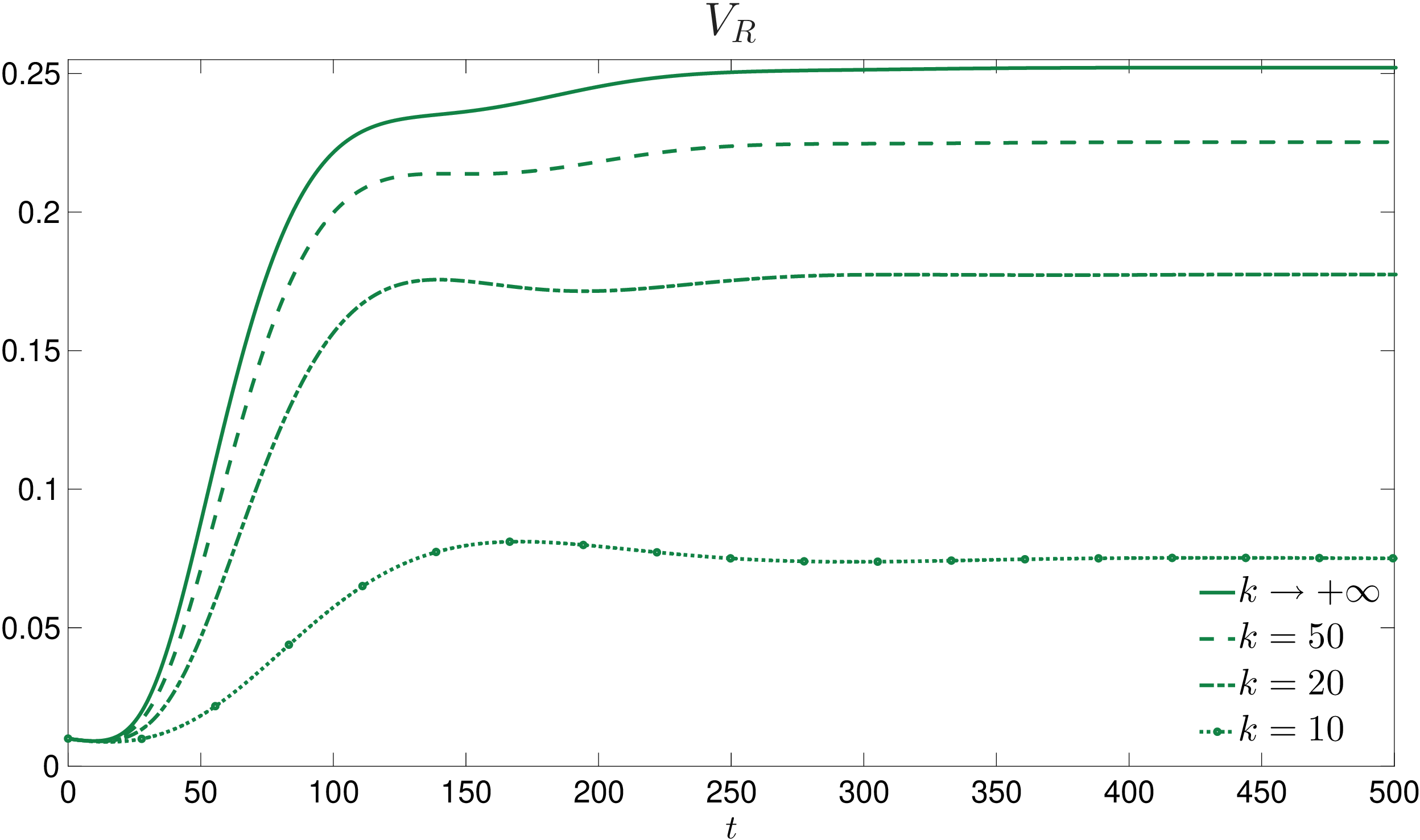}
    \caption{\textbf{Test I}. Time evolution of the mean (left) and variance (right) for susceptible (top), infectious (middle), and recovered (bottom) compartments, when the control is assumed to be constant ($\delta=0.9$) and the re-infection process is active ($\alpha=1/50$). The parameter $\theta$ related to the availability of medical treatments is set equal to 2. Each panel compares the uncontrolled case with the
    controlled runs.}
    \label{deltaconst_theta_2p0}
\end{figure}

\begin{figure}[!h]
    \centering
    \includegraphics[width=0.32\linewidth]{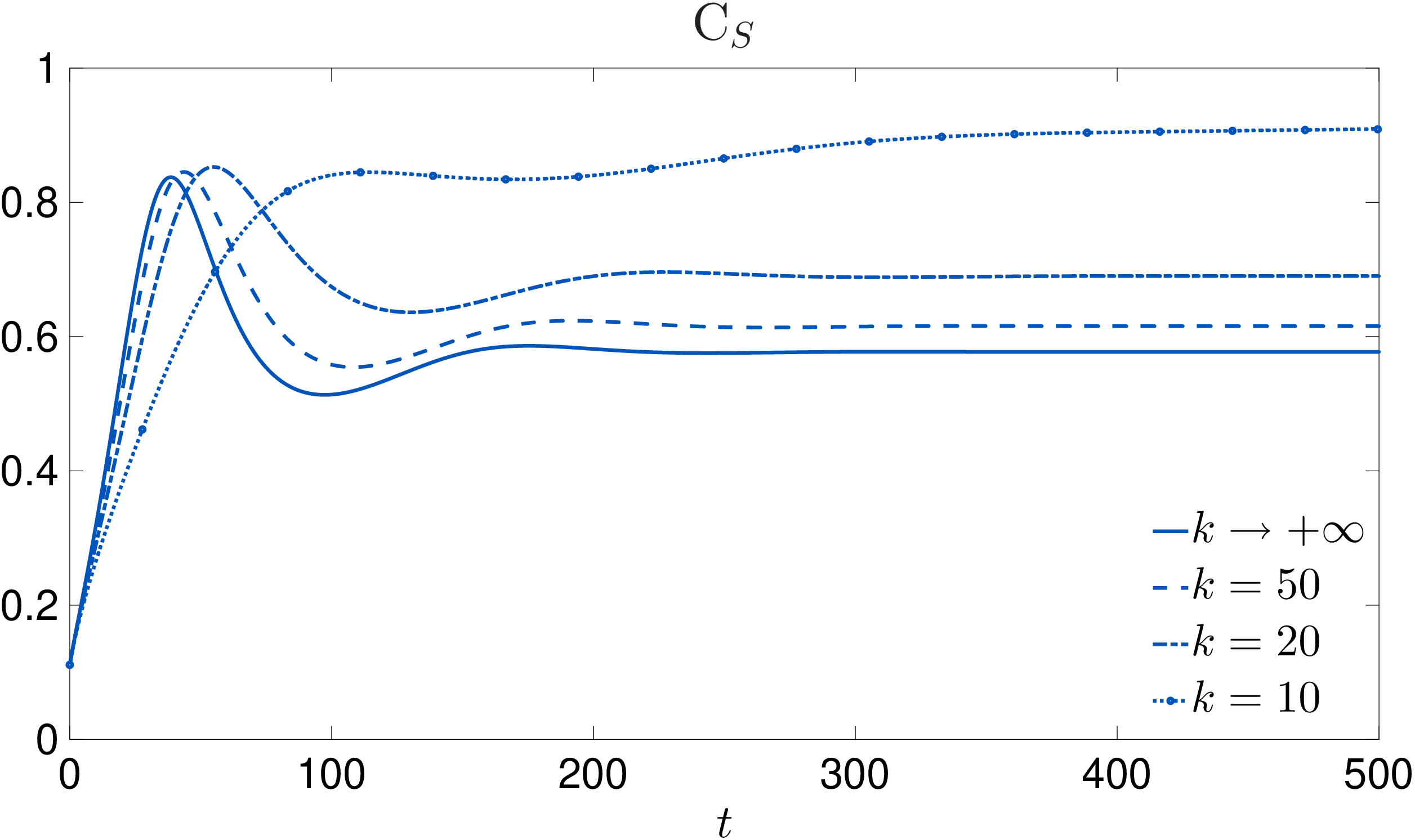}\hfill
    \includegraphics[width=0.32\linewidth]{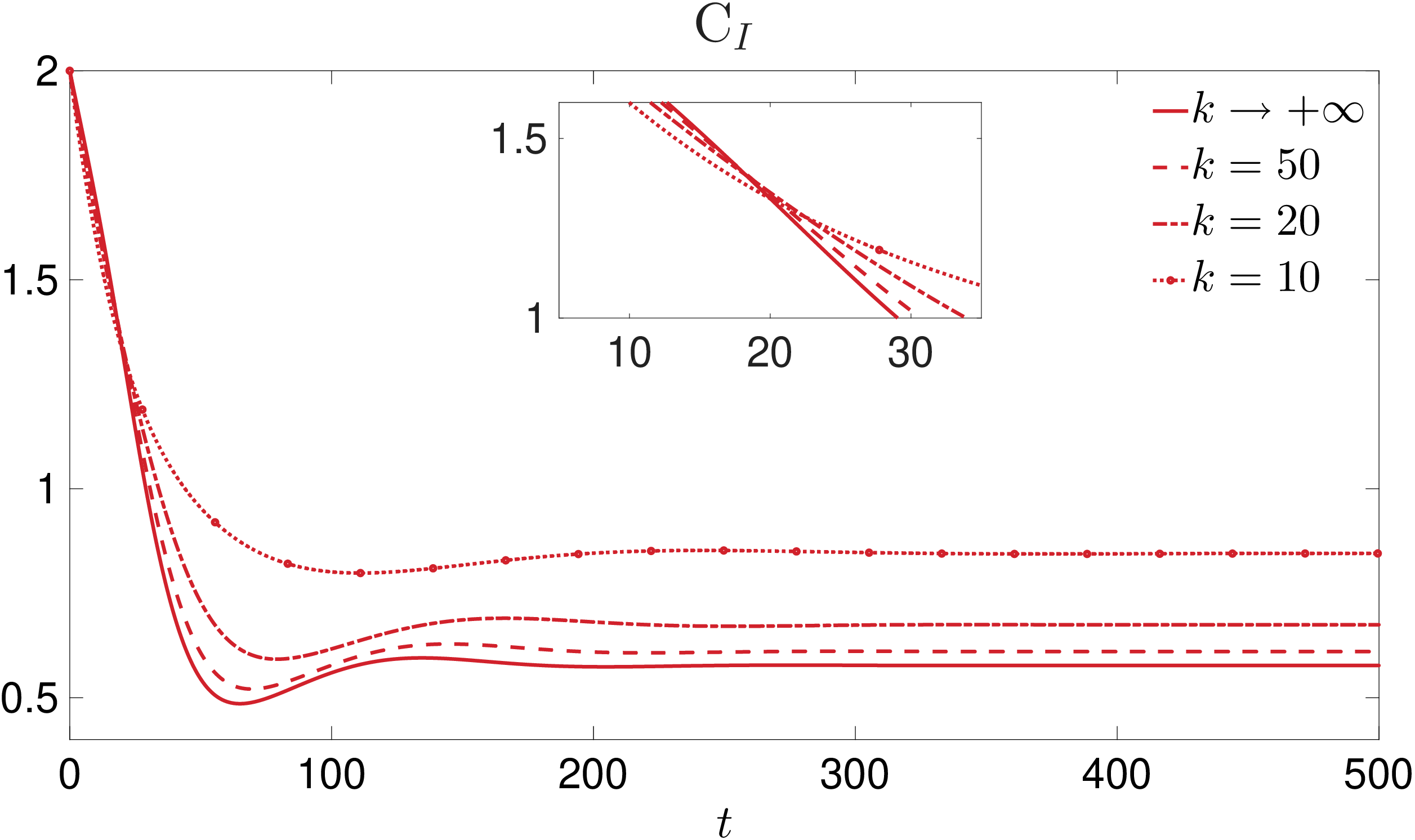}\hfill
    \includegraphics[width=0.32\linewidth]{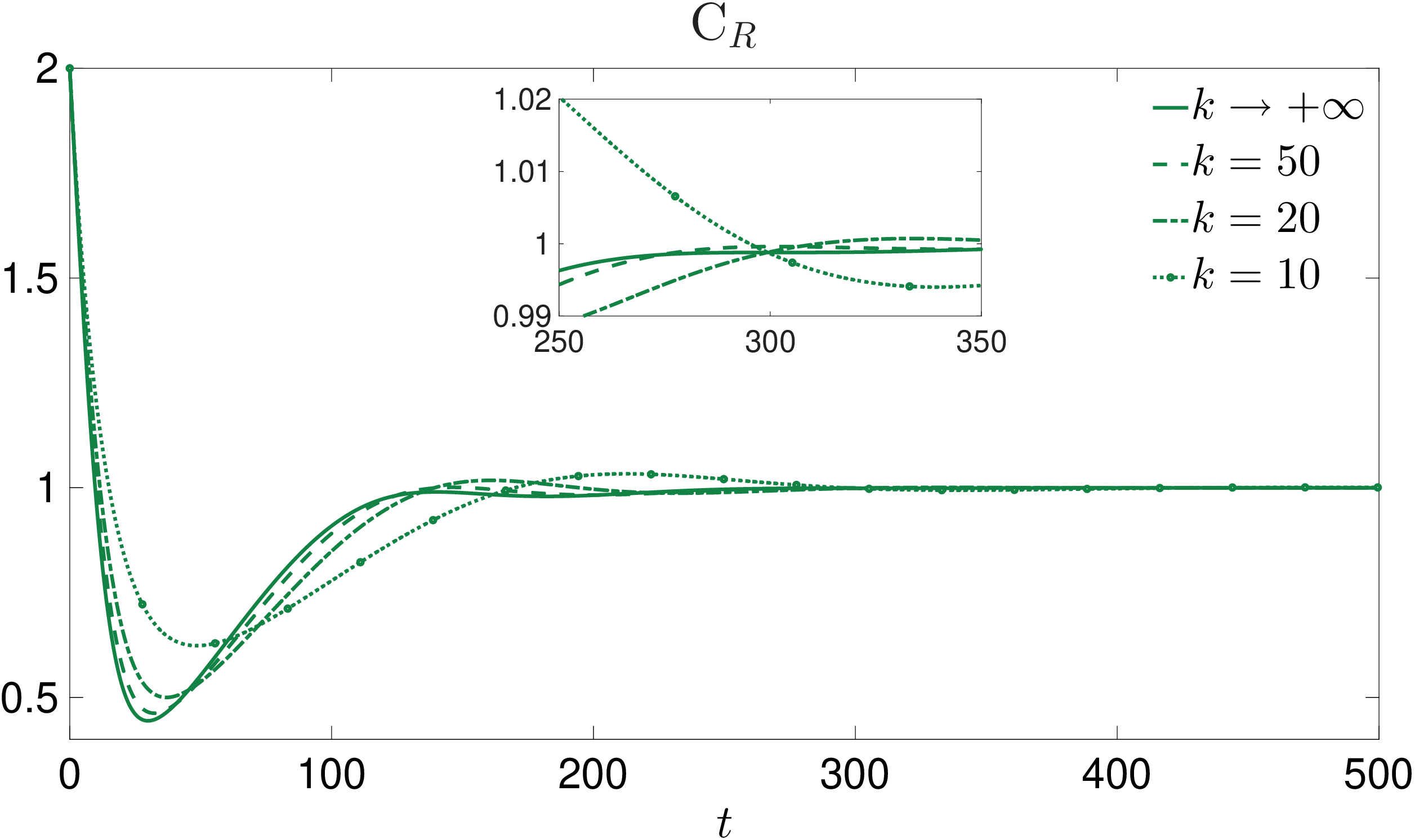}
    \caption{\textbf{Test I}. Time evolution of the coefficient of variation for susceptible (left), infectious (middle), and recovered (right) compartments, when the control is assumed to be constant ($\delta=0.9$) and the re-infection process is active ($\alpha=1/50$). The parameter $\theta$ related to the availability of medical treatments is set equal to 2. Each panel compares the uncontrolled case with the
    controlled runs.}
    \label{CV_theta_2p0}
\end{figure}

We now consider the scenario in which reinfection is possible, with rate $\alpha=1/50$. Figures \ref{deltaconst_theta_2p0} and \ref{CV_theta_2p0}
show the time evolution of moments and coefficients of variation. Consistently with the previous case, the effectiveness of the control strategy in mitigating the epidemic is proved again. In particular, decreasing $k$ leads to a reduction in both the epidemic peak and the long-term asymptotic level of infection. It is of particular interest the impact of resource availability on the long-term behaviour of the variance. Specifically, high resource availability ($\theta=2$) not only reduces the mean number of infected individuals but also leads to a low variance within the infected compartment. 

{We represent the evolution of the distributions $f_S$, $f_I$, and $f_R$ for three different values of $k$. 
For each value of $k$, we use the initial distributions
defined in \eqref{eq:init_f}. The results are provided in Figure \ref{fig:FP_xt_deltaconst_theta_2p0}, where we can observe how for a decreasing value of the penalisation parameter $k>0$ the distributions lower their mean and variances as discussed in the previous sections. 

\begin{figure}[htbp]
    \centering

    \includegraphics[width=0.32\textwidth]{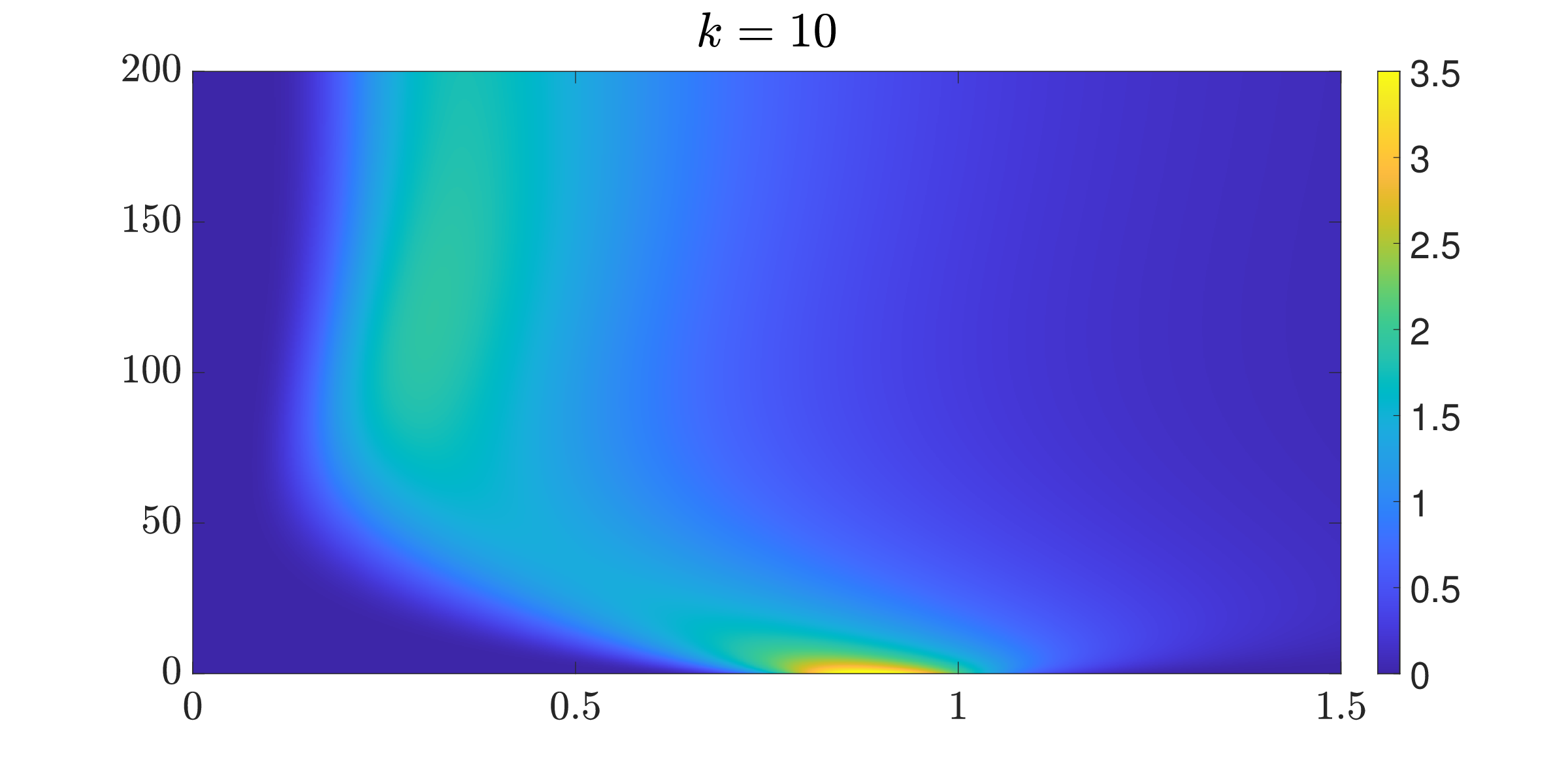}
    \hfill
    \includegraphics[width=0.32\textwidth]{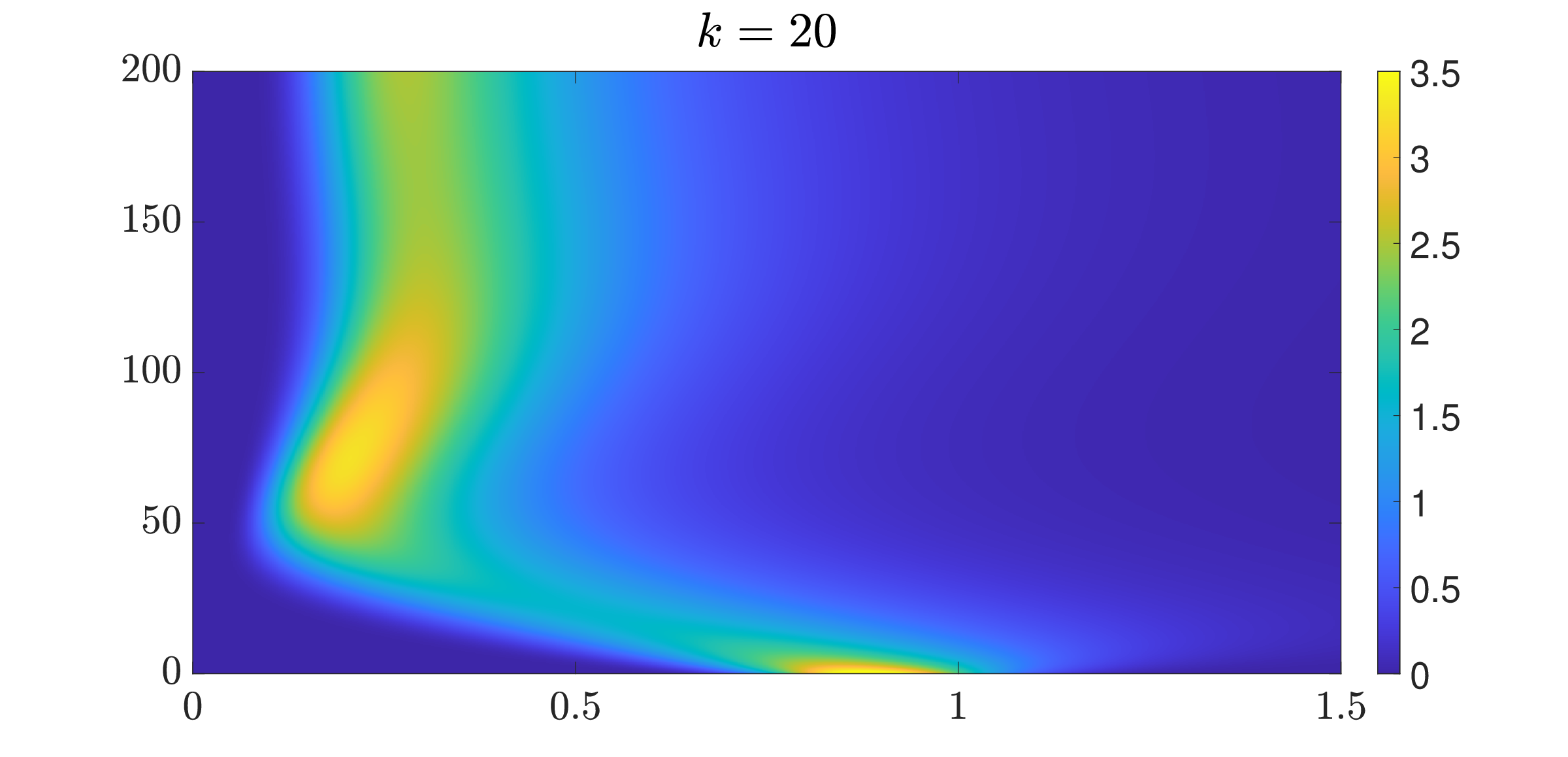}
    \hfill
    \includegraphics[width=0.32\textwidth]{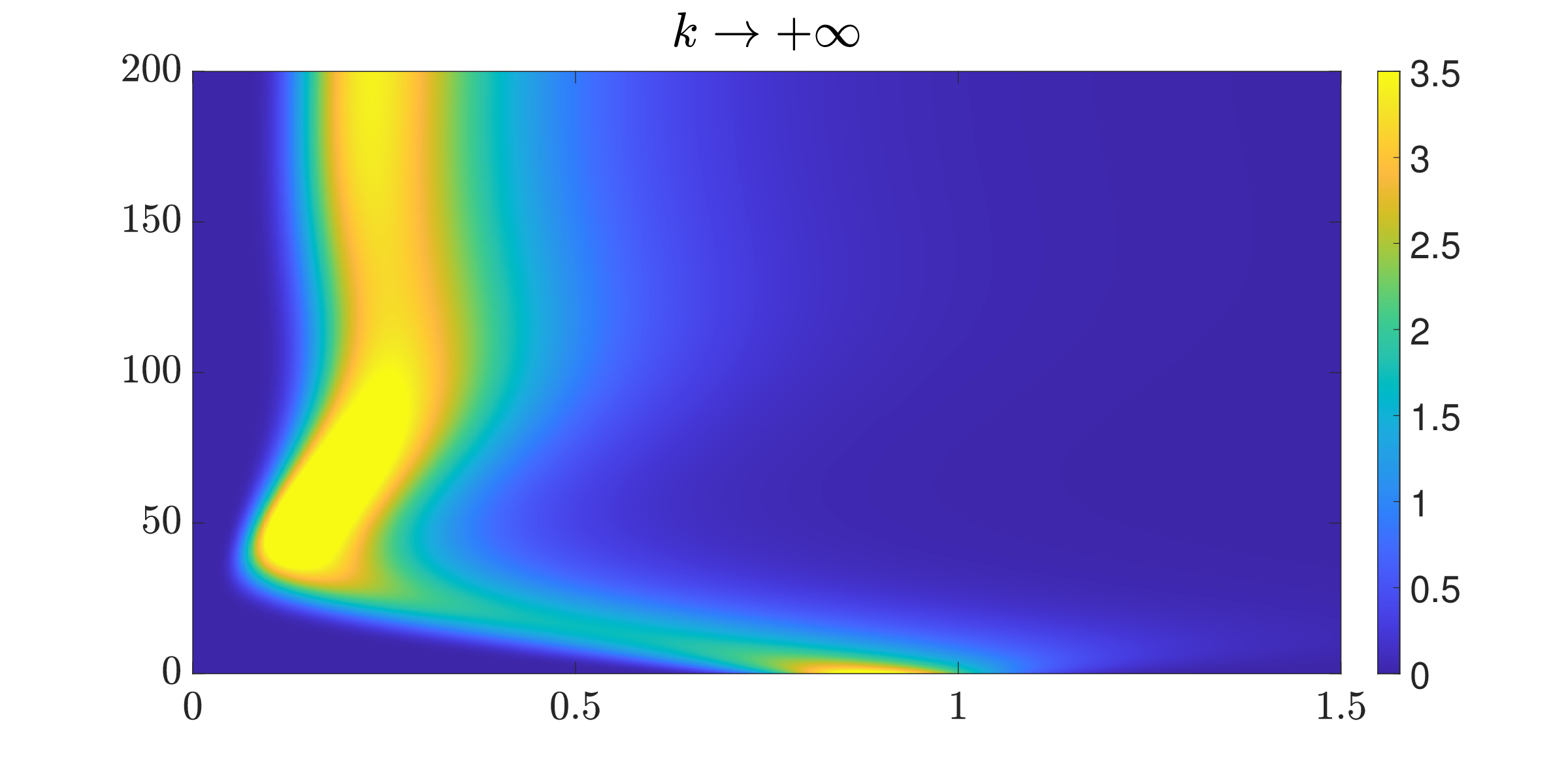}

    \vspace{0.3cm}

    \includegraphics[width=0.32\textwidth]{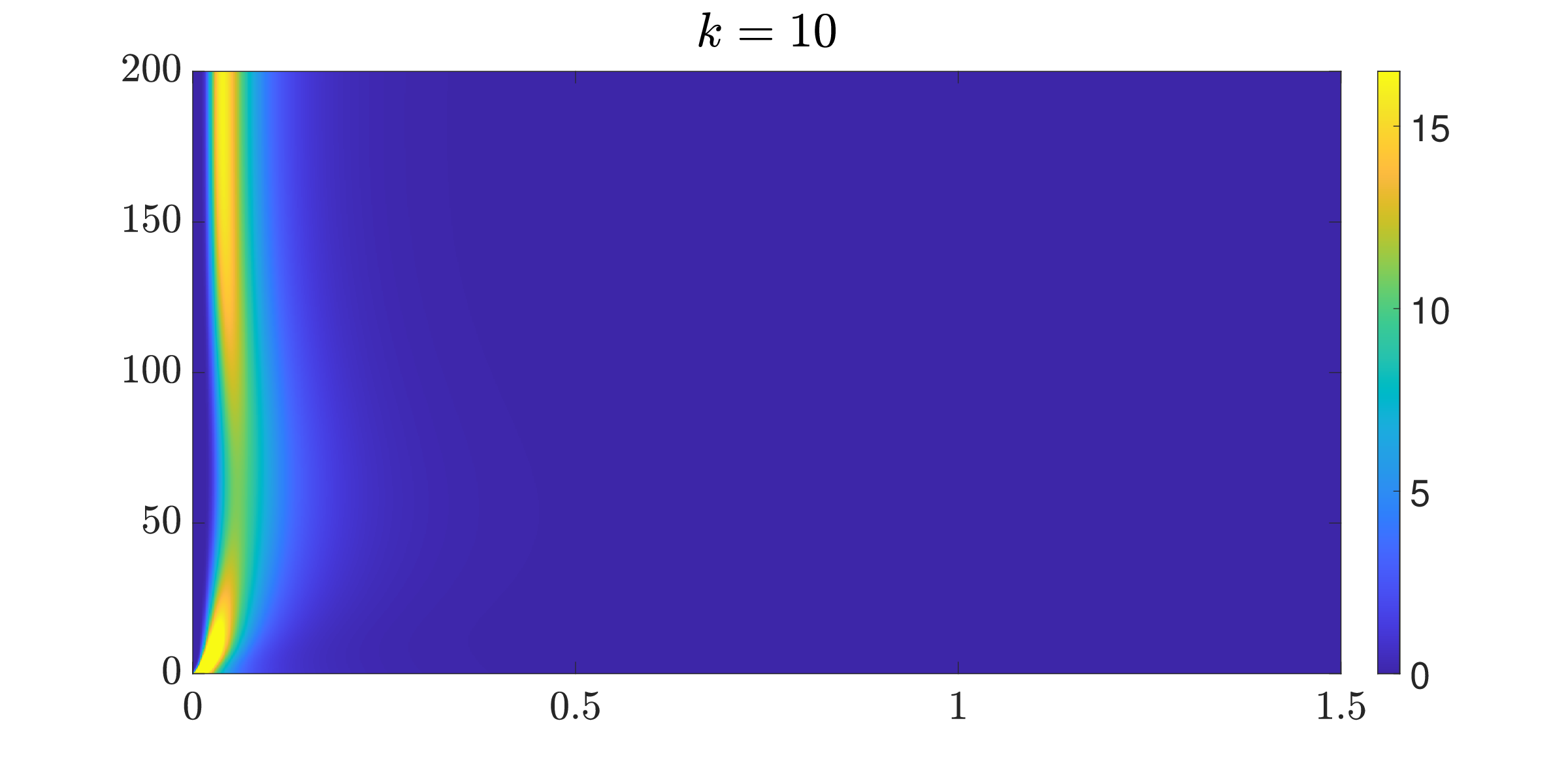}
    \hfill
    \includegraphics[width=0.32\textwidth]{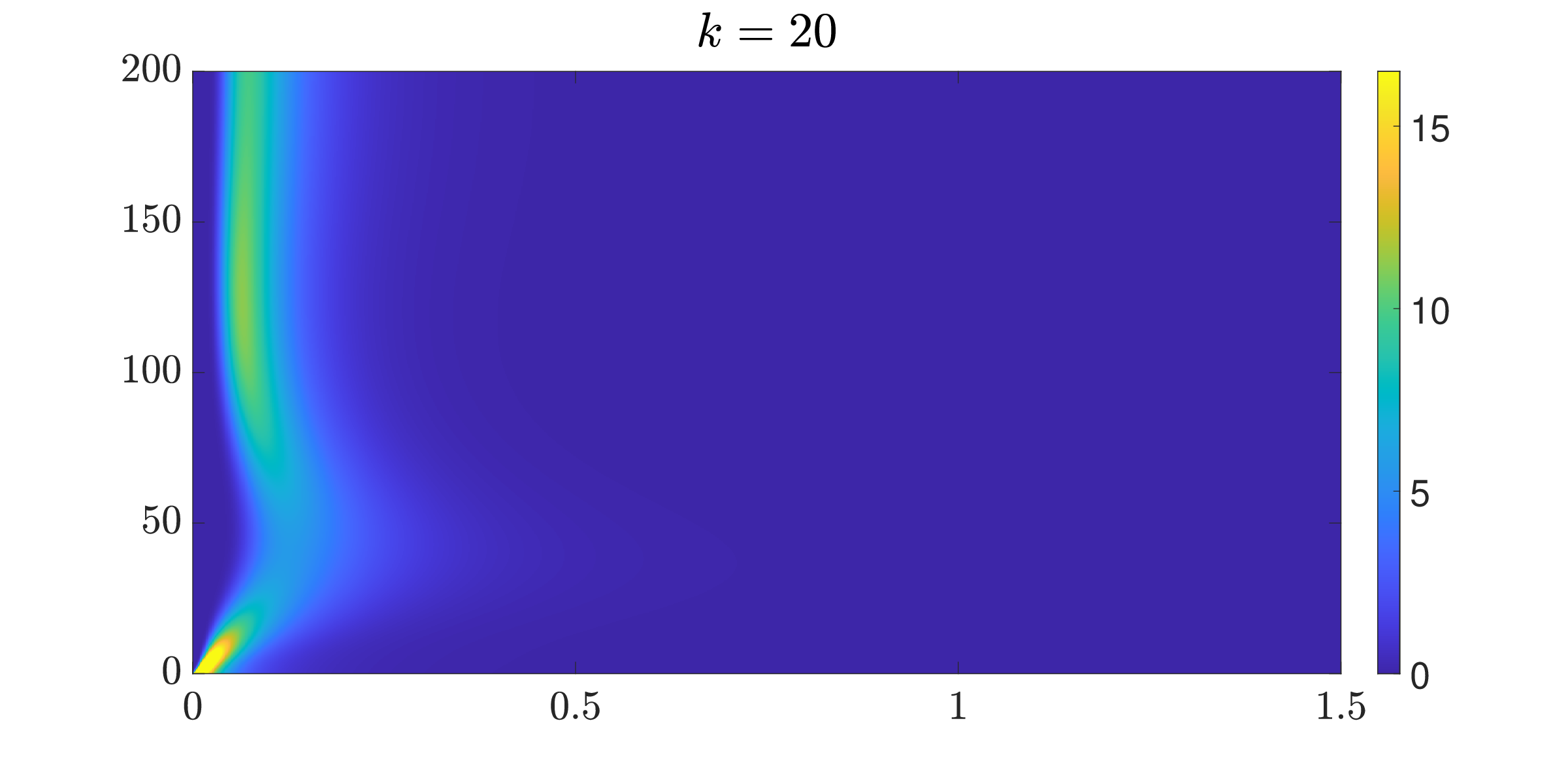}
    \hfill
    \includegraphics[width=0.32\textwidth]{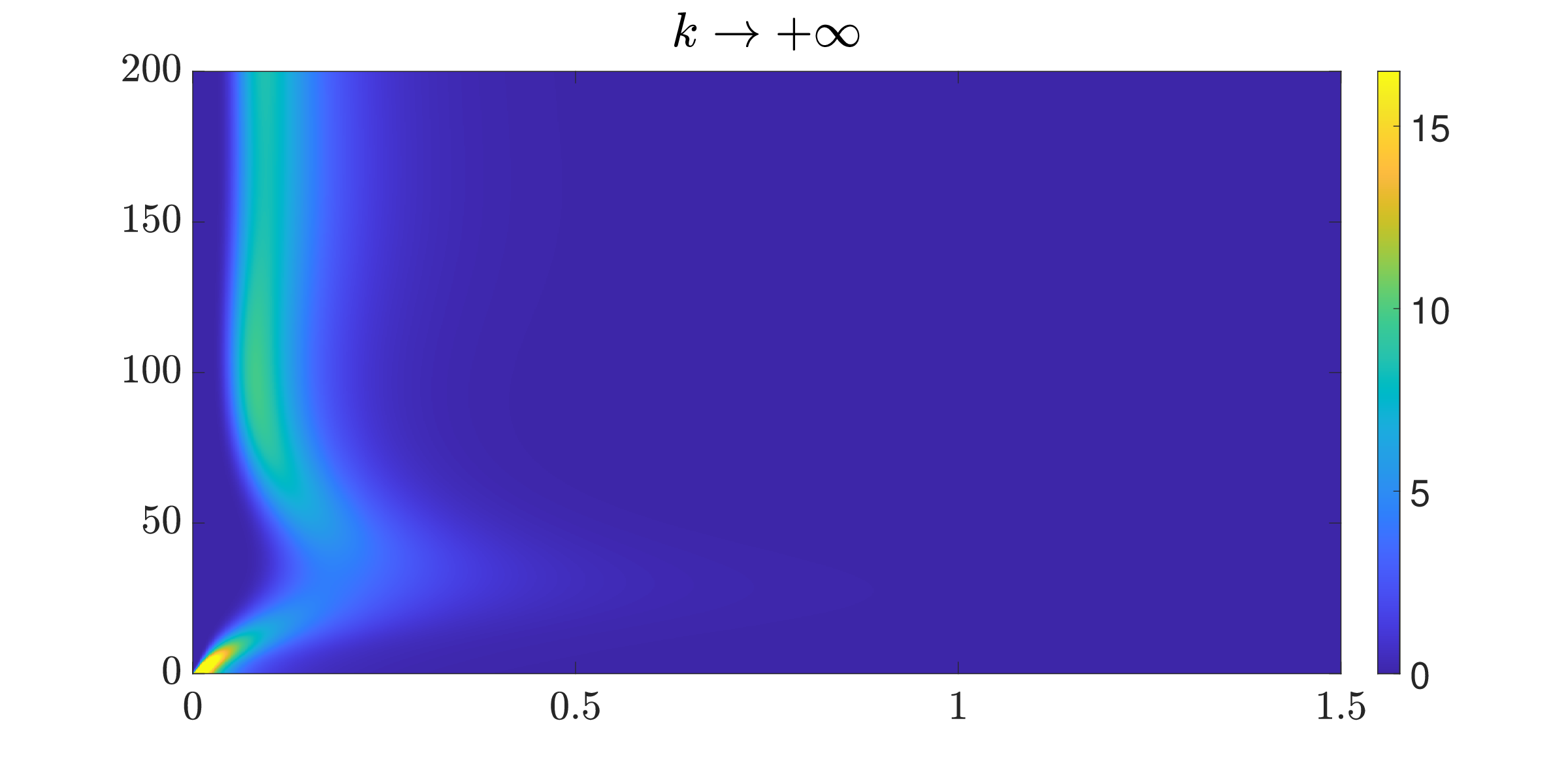}

    \vspace{0.3cm}

    \includegraphics[width=0.32\textwidth]{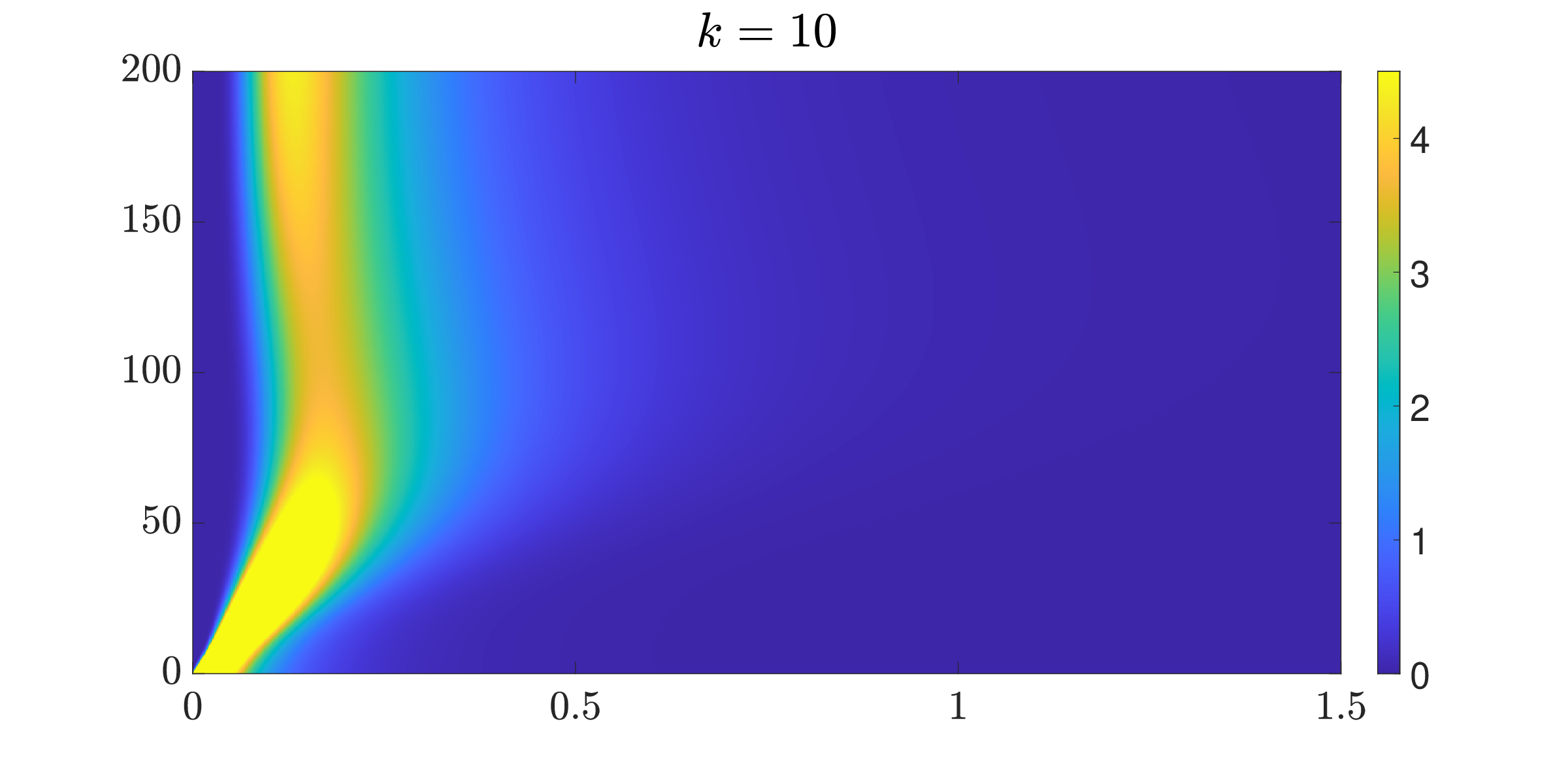}
    \hfill
    \includegraphics[width=0.32\textwidth]{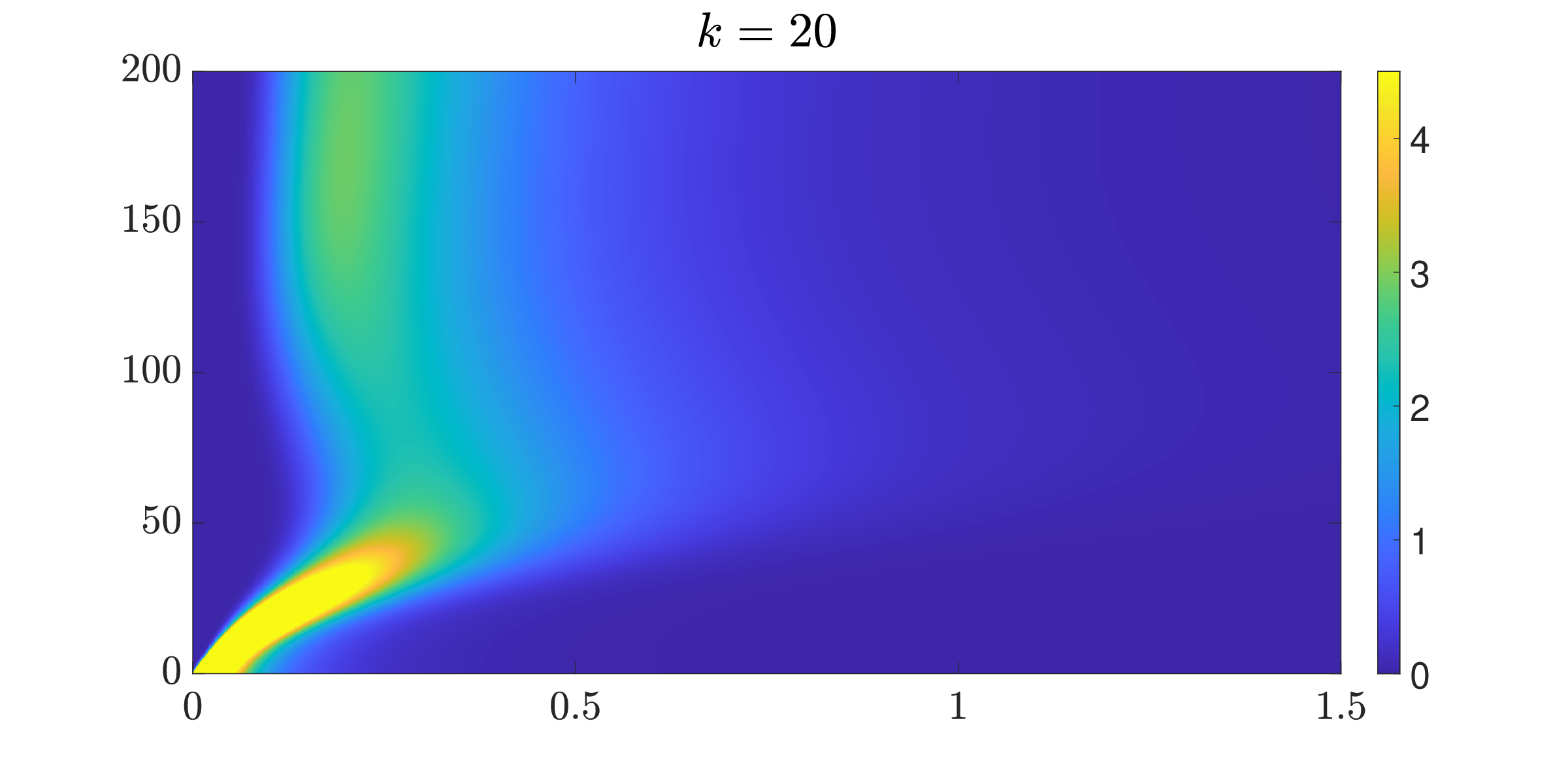}
    \hfill
    \includegraphics[width=0.32\textwidth]{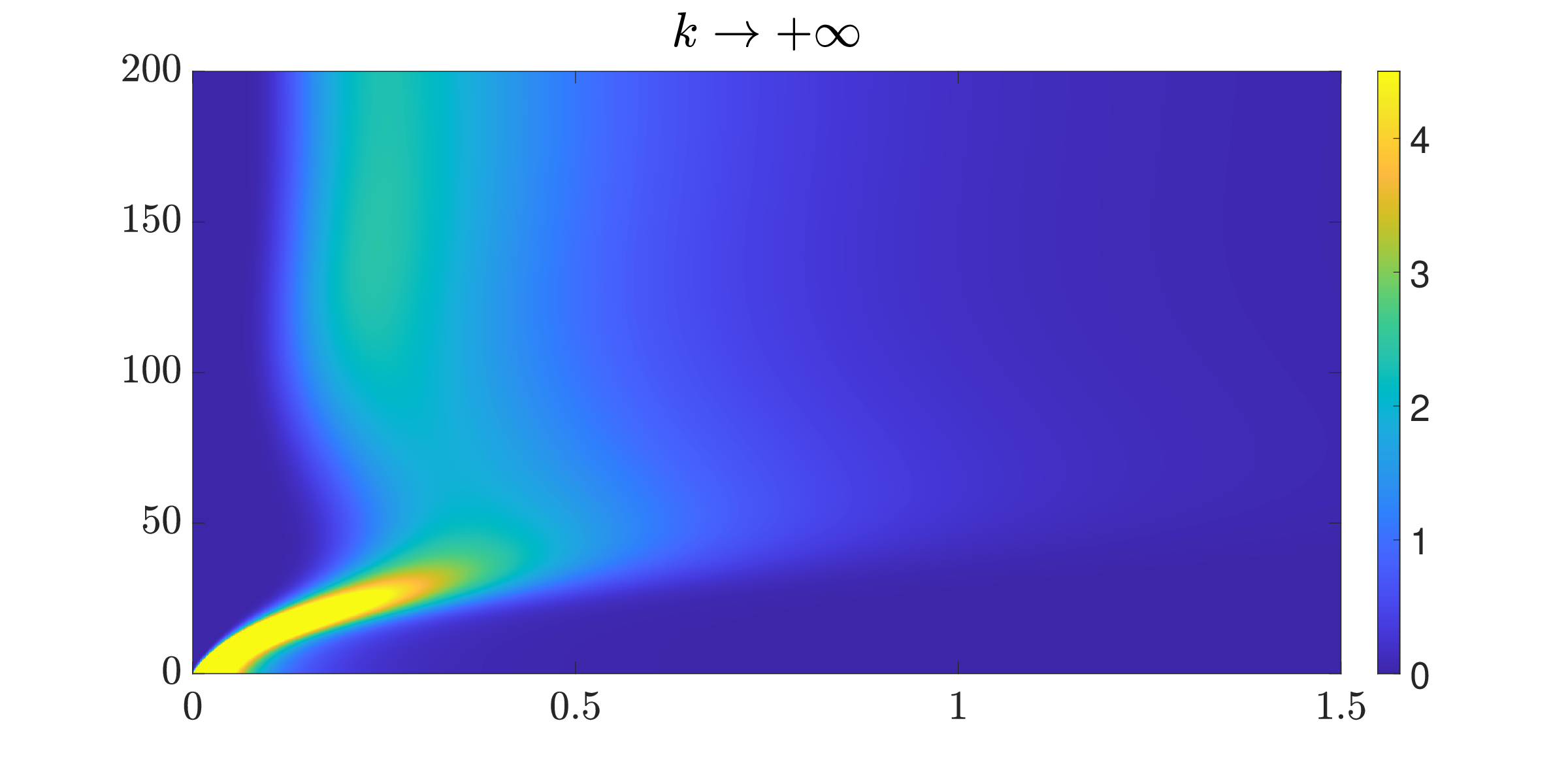}

    \caption{\textbf{Test I}. Evolution in the $(x,t)-$plane of the solutions $f_K(x,t)$ of the
    Fokker--Planck system for susceptible (top), infectious
    (middle), and recovered (bottom) individuals for three
    different values of the parameter $k$, namely $k=10$ (left), $k=20$ (middle),
    and $k\rightarrow +\infty$ (right). The control is assumed to be constant ($\delta=0.9$)}
    \label{fig:FP_xt_deltaconst_theta_2p0}
\end{figure}

\subsection{Case II: Time-dependent $\delta$}\label{sect:caseII}

We consider now the case $\delta=m_S(t)$. As discussed in Section \ref{sec:controls}, the system can exhibit a variety of scenarios depending on the value of $k$, as illustrated by the phase portraits shown in Figure \ref{phase_portrait}, where parameters are set as in \eqref{parameters_values}. For sufficiently low values of $k$, the epidemic dies out (top-left panel), whereas for sufficiently high values of the parameter, the system converges asymptotically to an endemic equilibrium (bottom-left panel), whose value differs from that obtained in the uncontrolled scenario (bottom-right panel). The most interesting behaviour occurs for intermediate values of $k$ (top-right panel), where a bi-stability phenomenon emerges. Specifically, the epidemic dies out for initial conditions corresponding to a sufficiently low prevalence of infection. Conversely, when the initial value of $m_I$ exceeds a critical threshold, delineated by the red curve, the system converges to the endemic equilibrium.\\
The time evolution of the means and variances, corresponding to the initial condition specified in \eqref{initial_conditions}, is shown in Figure \ref{delta_ms_theta_2p0}. These results confirm and further extend the observations made in the case of constant \(\delta\). In particular, the presence of the control mechanism produces a twofold effect on the epidemic dynamics. On the one hand, it mitigates the epidemic peak of infectious individuals and, under suitable parameter conditions, may even lead to disease extinction. On the other hand, this reduction in epidemics comes at the cost of a slower convergence towards the asymptotic state, resulting in a prolonged transient phase. In Figure \ref{CV_mS_theta_2p0} we represent the evolution of the coefficient of variation defined in \eqref{eq:CV_general}  We may observe how heterogeneity may increase due to control action as suggest by the index computed for the infected and removed population; this dependence of heterogeneity on \(k\) is further confirmed by the corresponding distribution functions, as illustrated in the Figure \ref{fig:FP_xt_deltamS_theta_2p0}. 

\begin{figure}
    \centering
    \includegraphics[width=\textwidth]{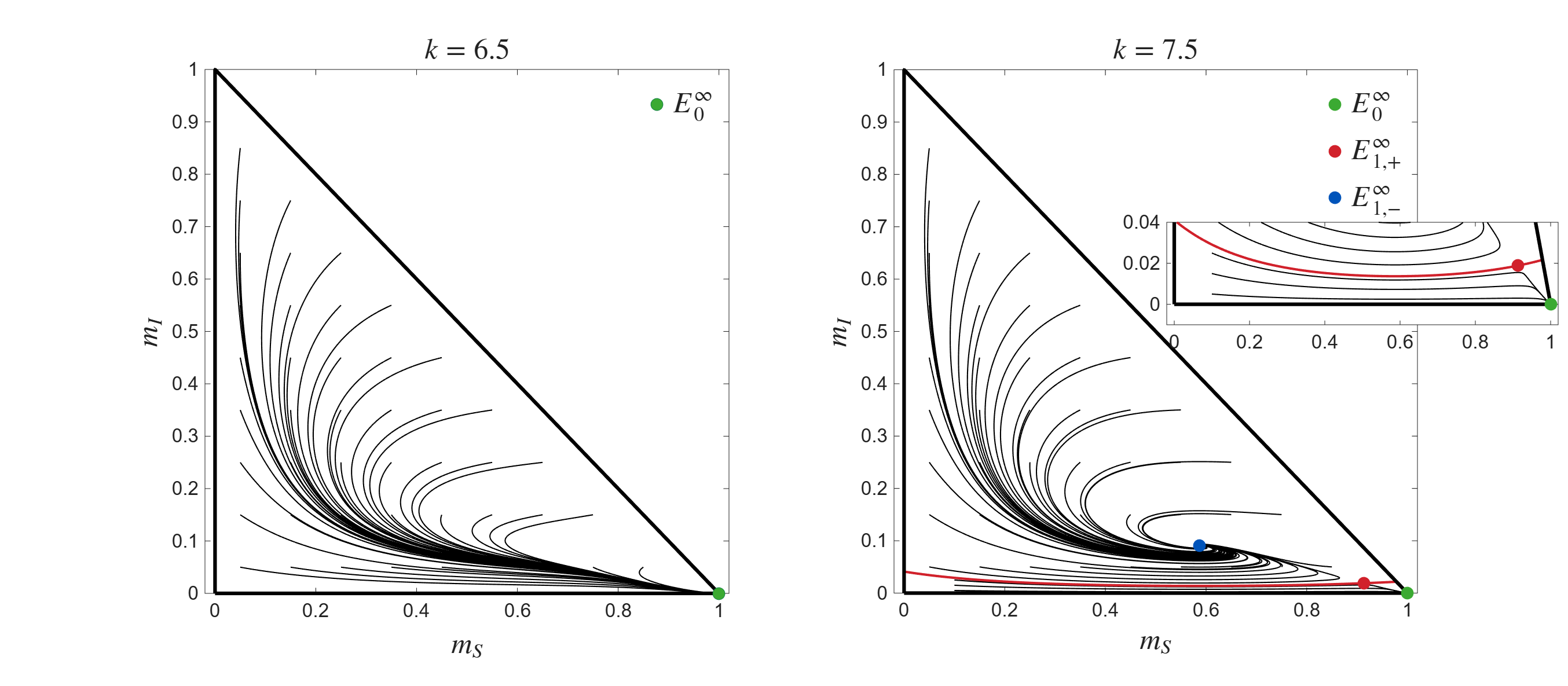}\par\smallskip
    \includegraphics[width=\textwidth]{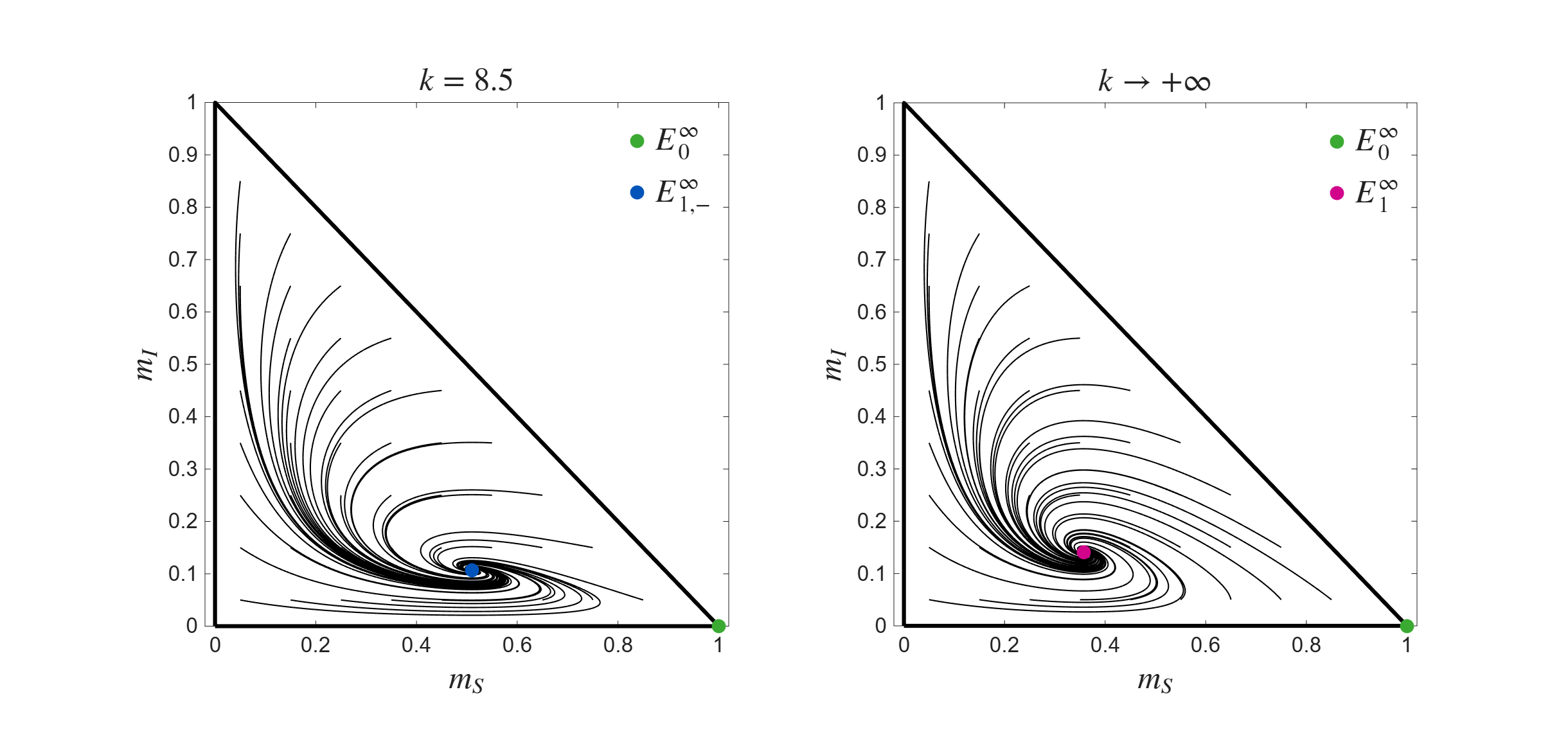}
    \caption{\textbf{Test II}. Phase portraits of the mean values for varying values of $k$, when $\delta=m_S$. The reinfection mechanism is active ($\alpha=1/50$), and the resource parameter is set to $\theta=2$. The bottom-left panel shows the uncontrolled case, with $E_1$ (magenta dot) indicating the corresponding endemic equilibrium.}
    \label{phase_portrait}
\end{figure}

\begin{figure}
    \centering
    \includegraphics[width=0.48\linewidth]{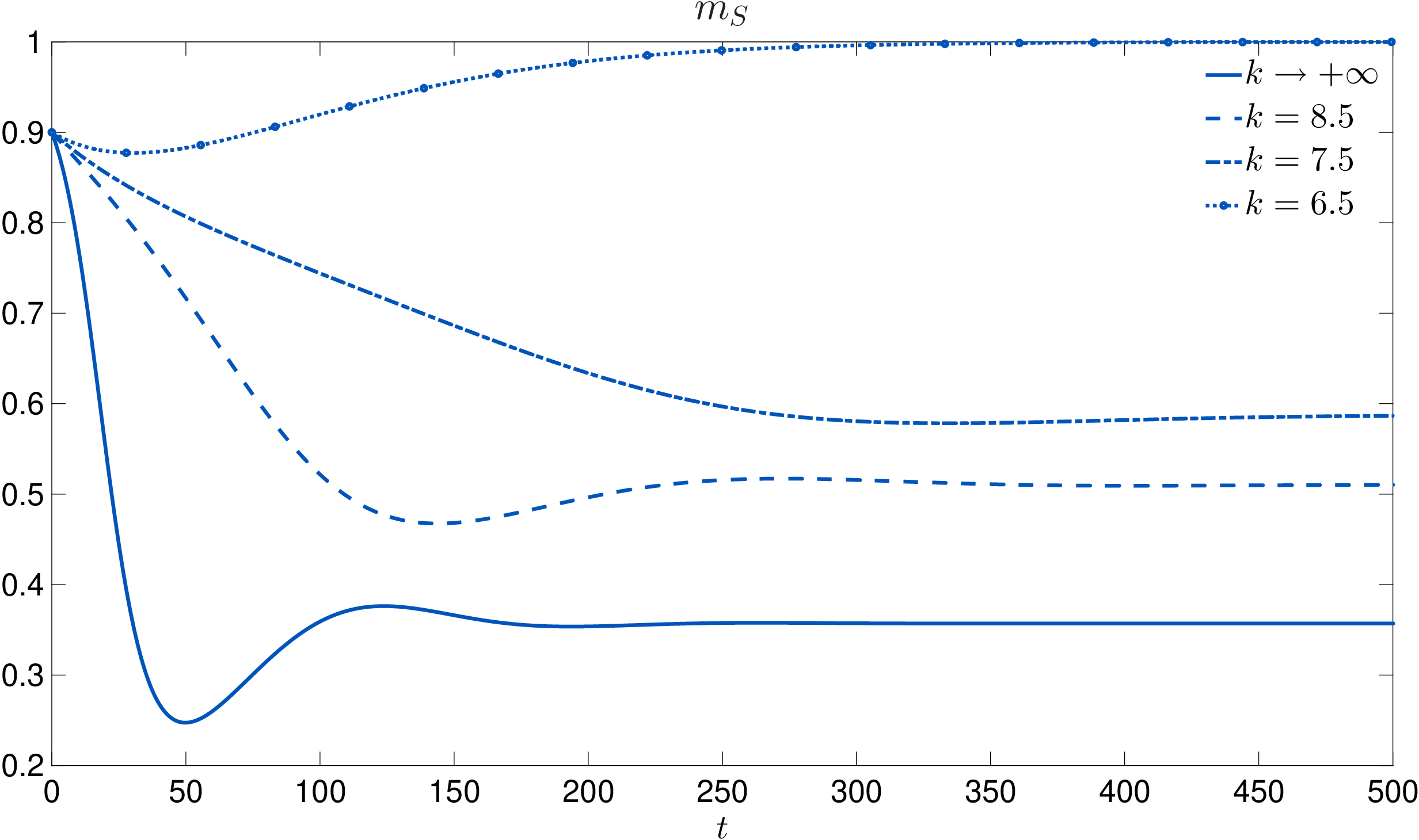}\hfill
    \includegraphics[width=0.48\linewidth]{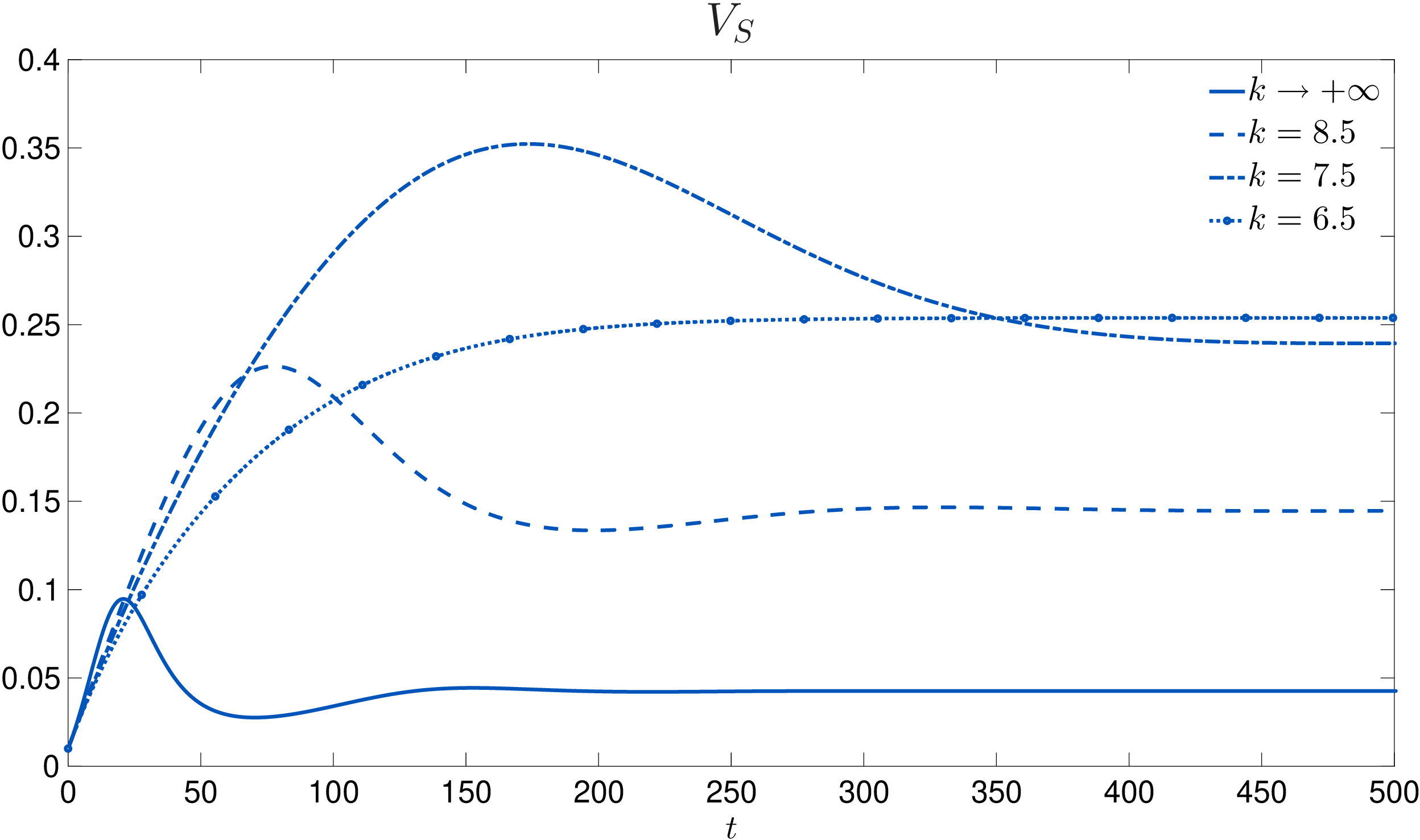}\par\smallskip
    \includegraphics[width=0.48\linewidth]{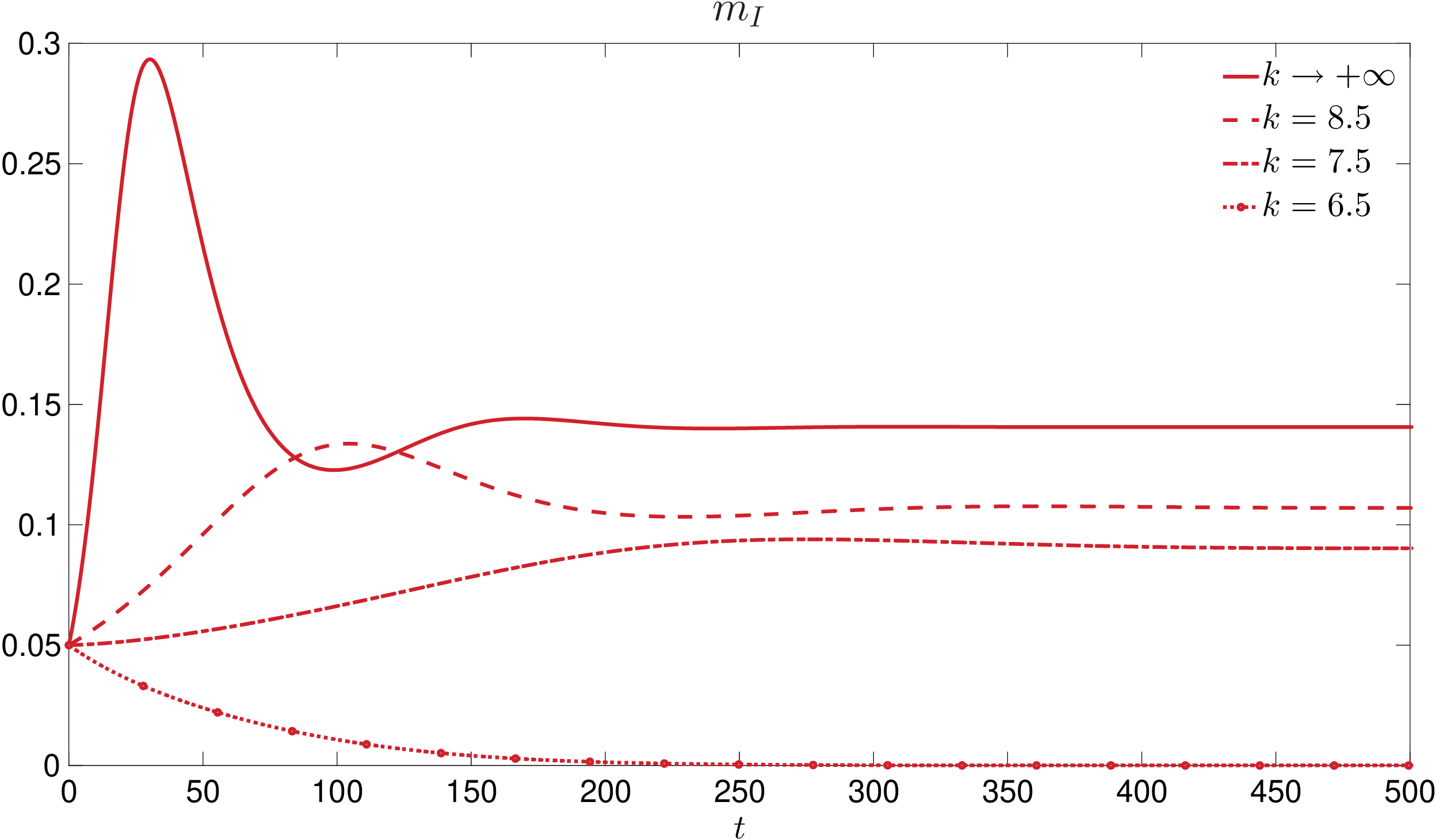}\hfill
    \includegraphics[width=0.48\linewidth]{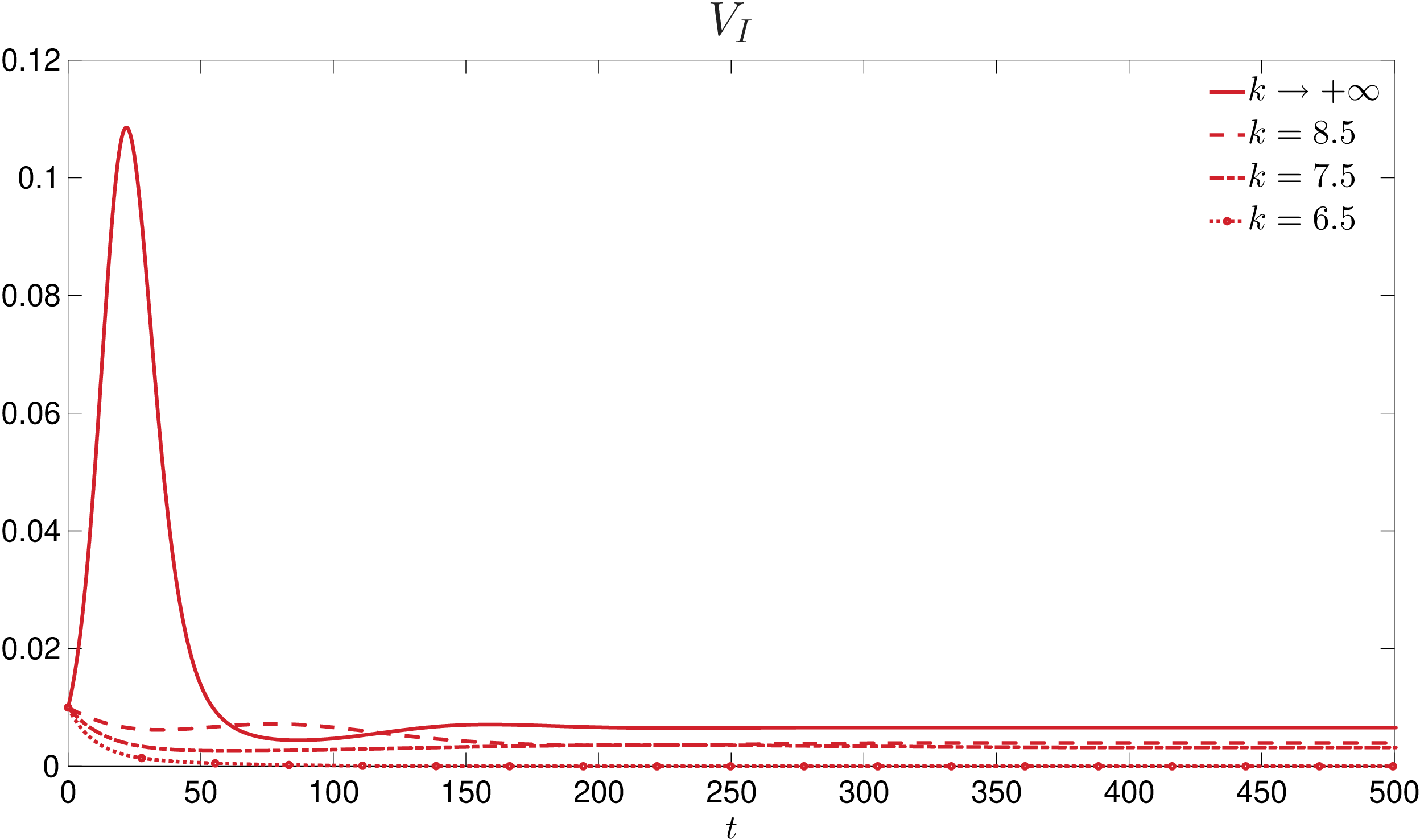}\par\smallskip
    \includegraphics[width=0.48\linewidth]{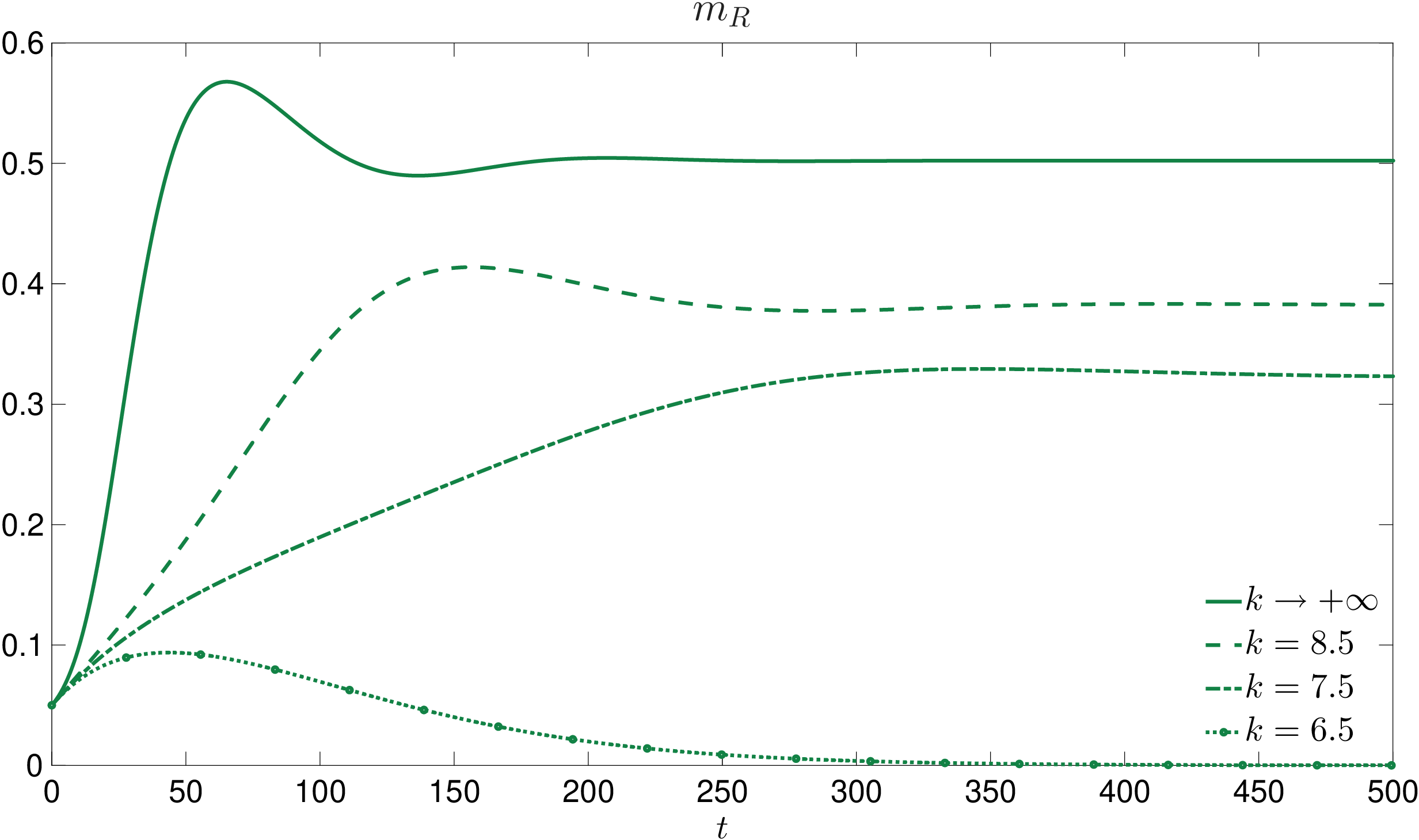}\hfill
    \includegraphics[width=0.48\linewidth]{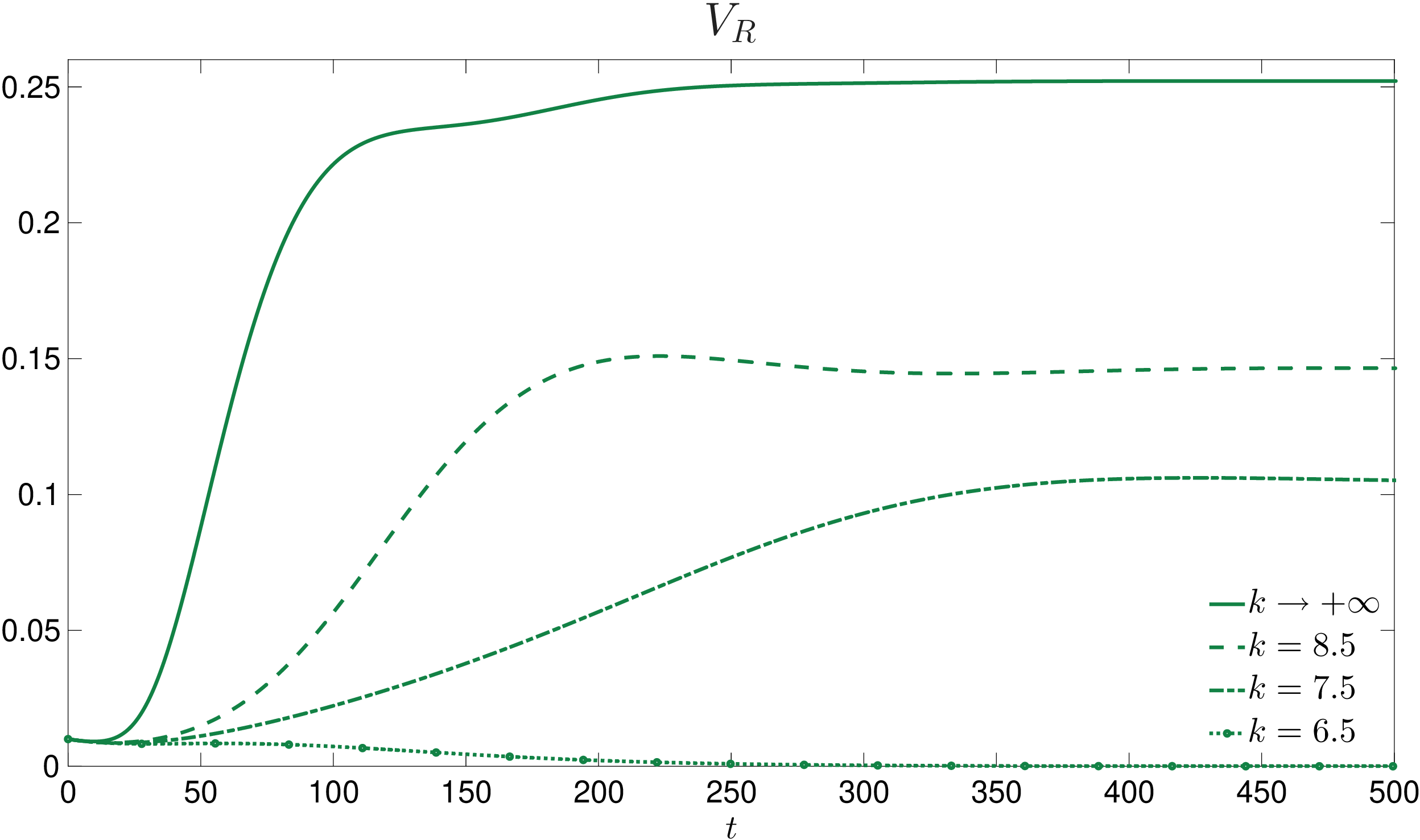}
    \caption{\textbf{Test II}. Time evolution of the mean (left) and variance (right) for susceptible (top), infectious (middle), and recovered (bottom) compartments, when the control is assumed to be time-dependent ($\delta=m_S$) and the re-infection process is active ($\alpha=1/50$). The parameter $\theta$ related to the availability of medical treatments is set equal to 2. Each panel compares the uncontrolled case with the
    controlled runs.}
    \label{delta_ms_theta_2p0}
\end{figure}

\begin{figure}[!h]
    \centering
    \includegraphics[width=0.32\linewidth]{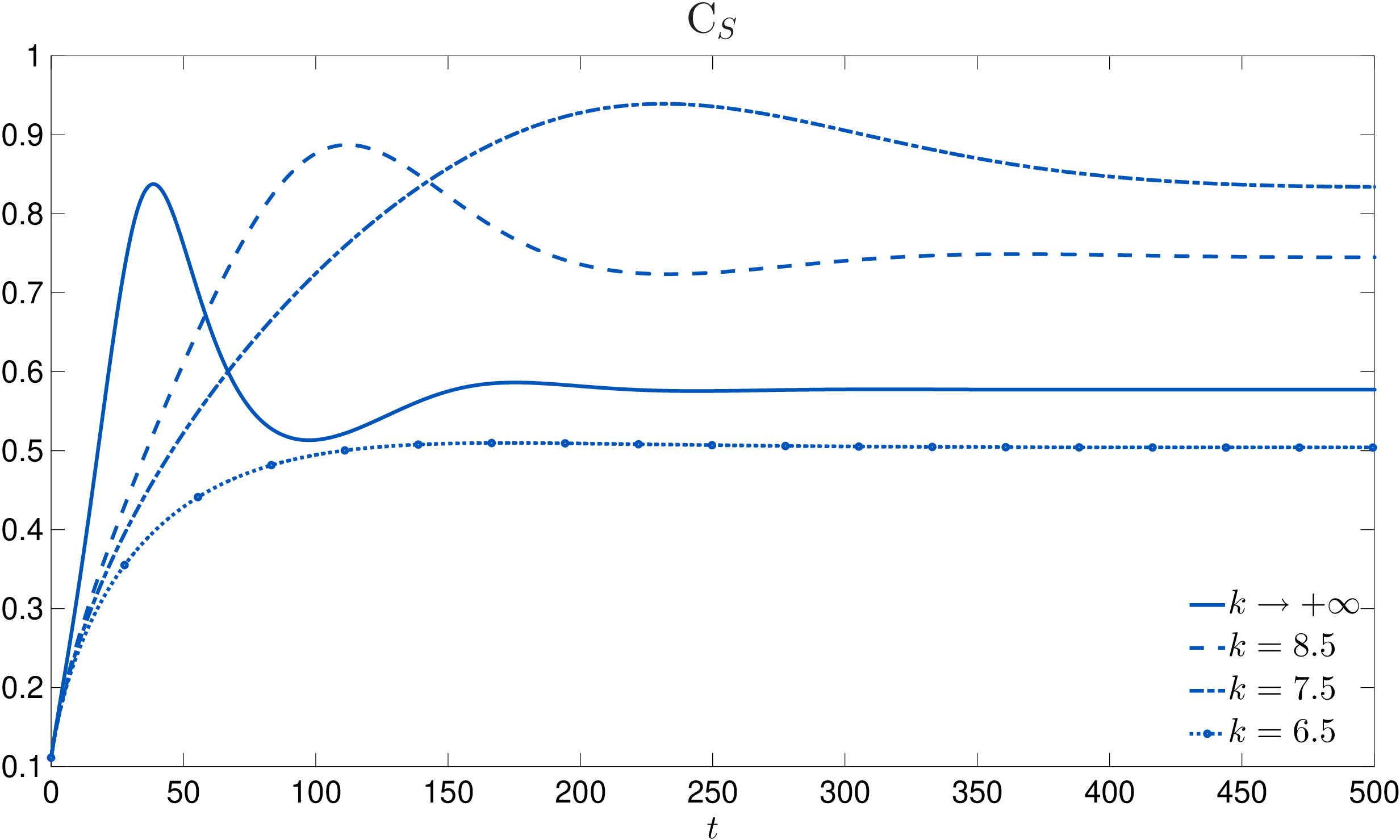}\hfill
    \includegraphics[width=0.32\linewidth]{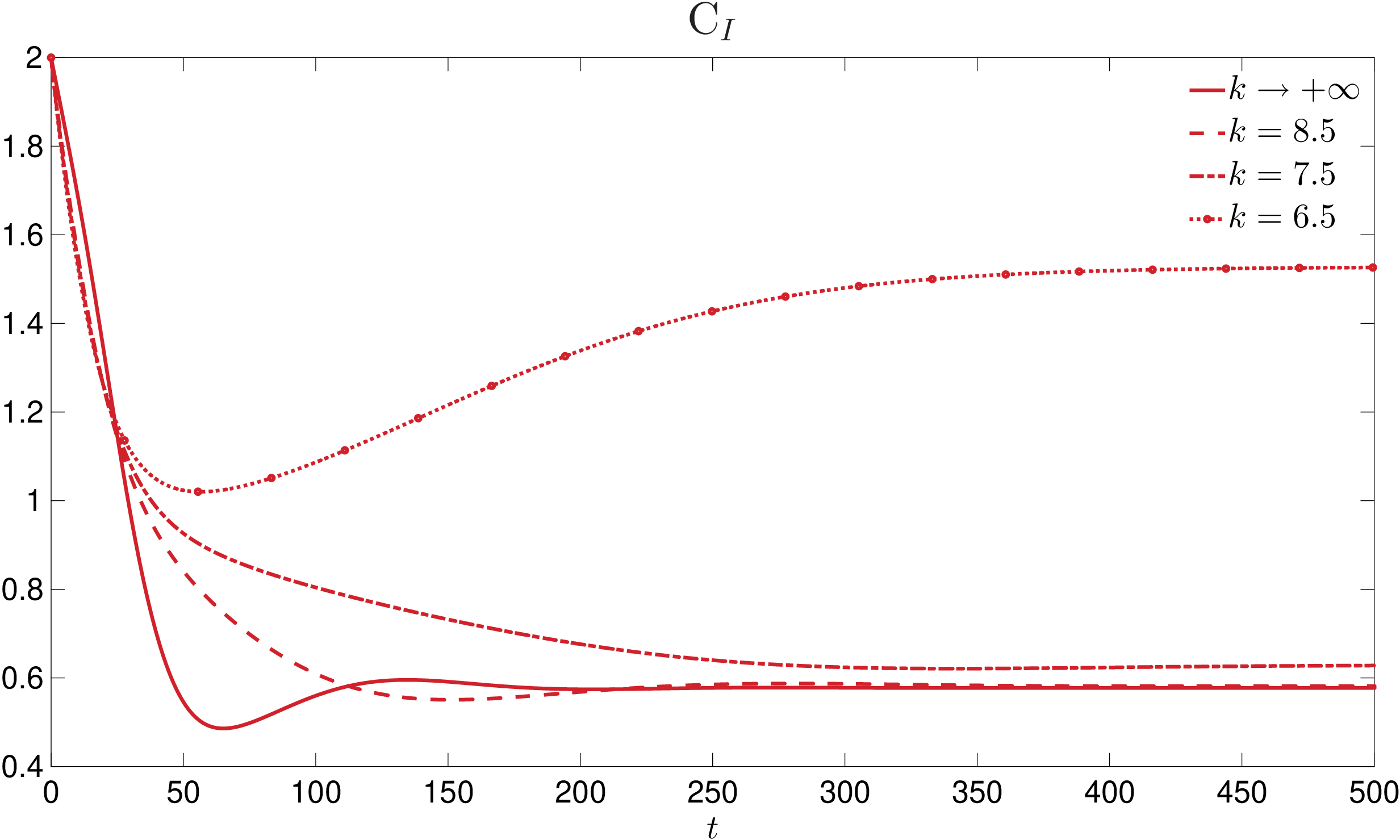}\hfill
    \includegraphics[width=0.32\linewidth]{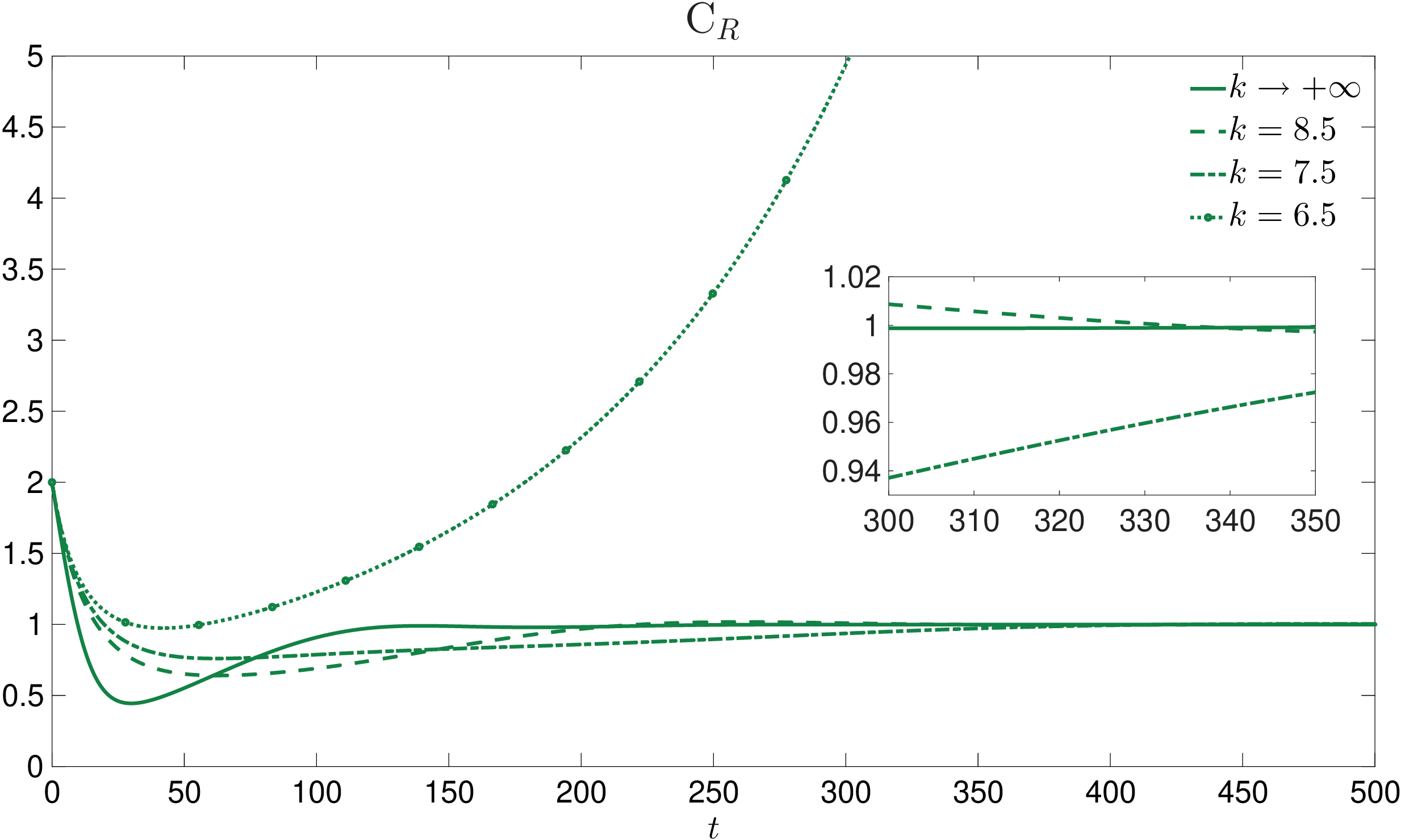}
    \caption{\textbf{Test II}. Time evolution of the coefficient of variation for susceptible (left), infectious (middle), and recovered (right) compartments, when the control is assumed to be time-dependent ($\delta=m_S$) and the re-infection process is active ($\alpha=1/50$). The parameter $\theta$ related to the availability of medical treatments is set equal to 2. Each panel compares the uncontrolled case with the
    controlled runs.}
    \label{CV_mS_theta_2p0}
\end{figure}

\begin{figure}[htbp]
    \centering

    \includegraphics[width=0.32\textwidth]{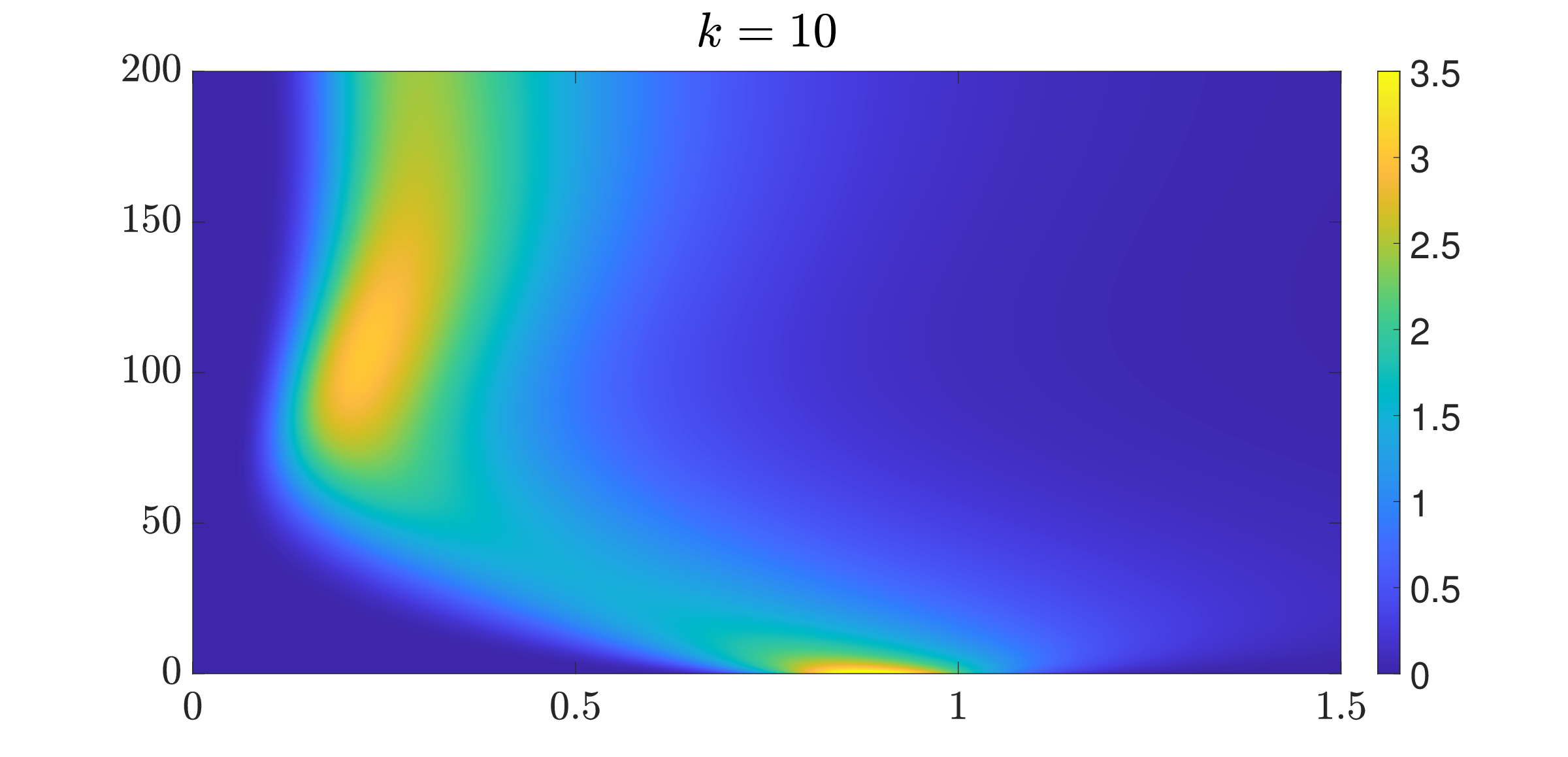}
    \hfill
    \includegraphics[width=0.32\textwidth]{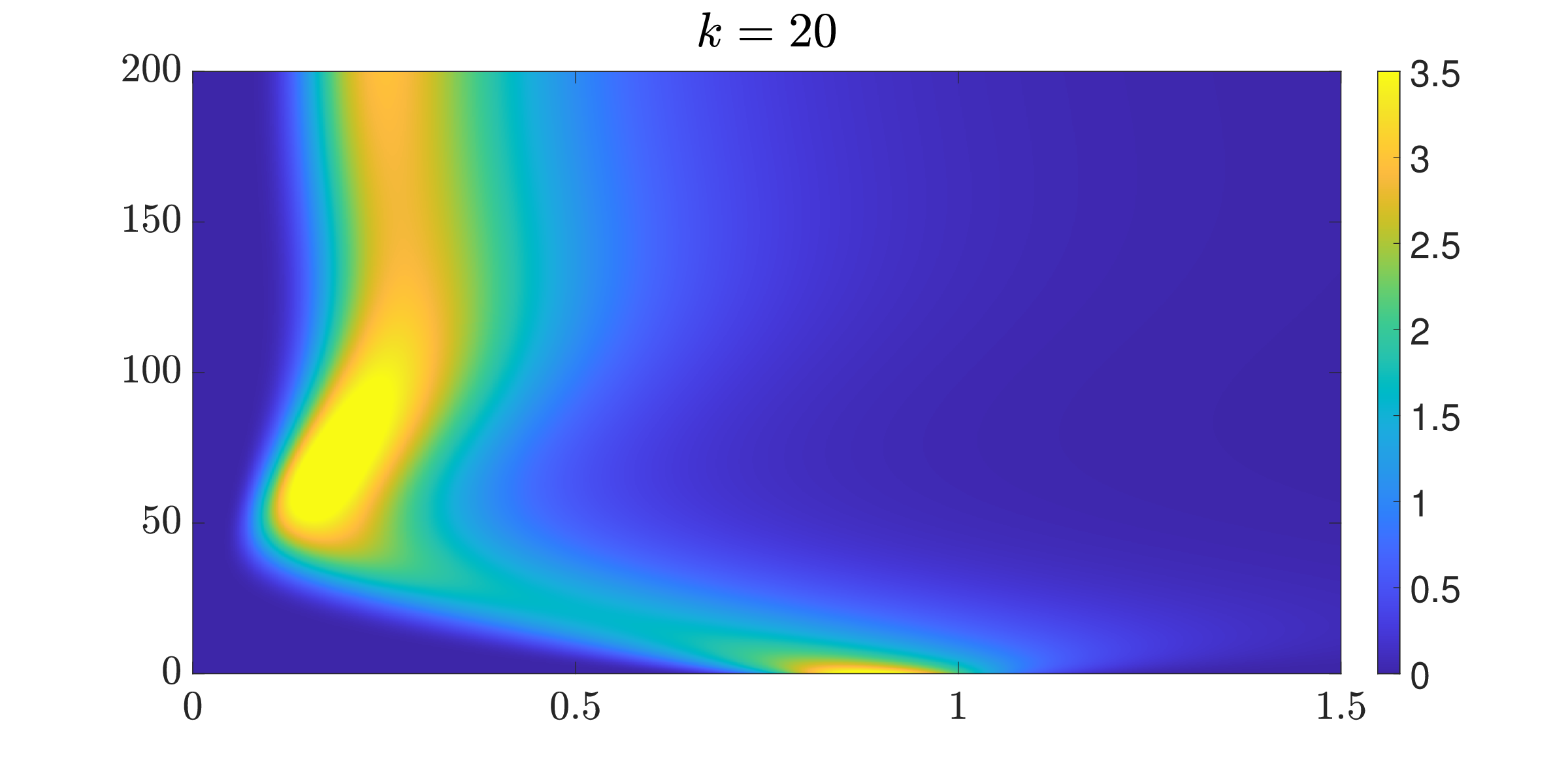}
    \hfill
    \includegraphics[width=0.32\textwidth]{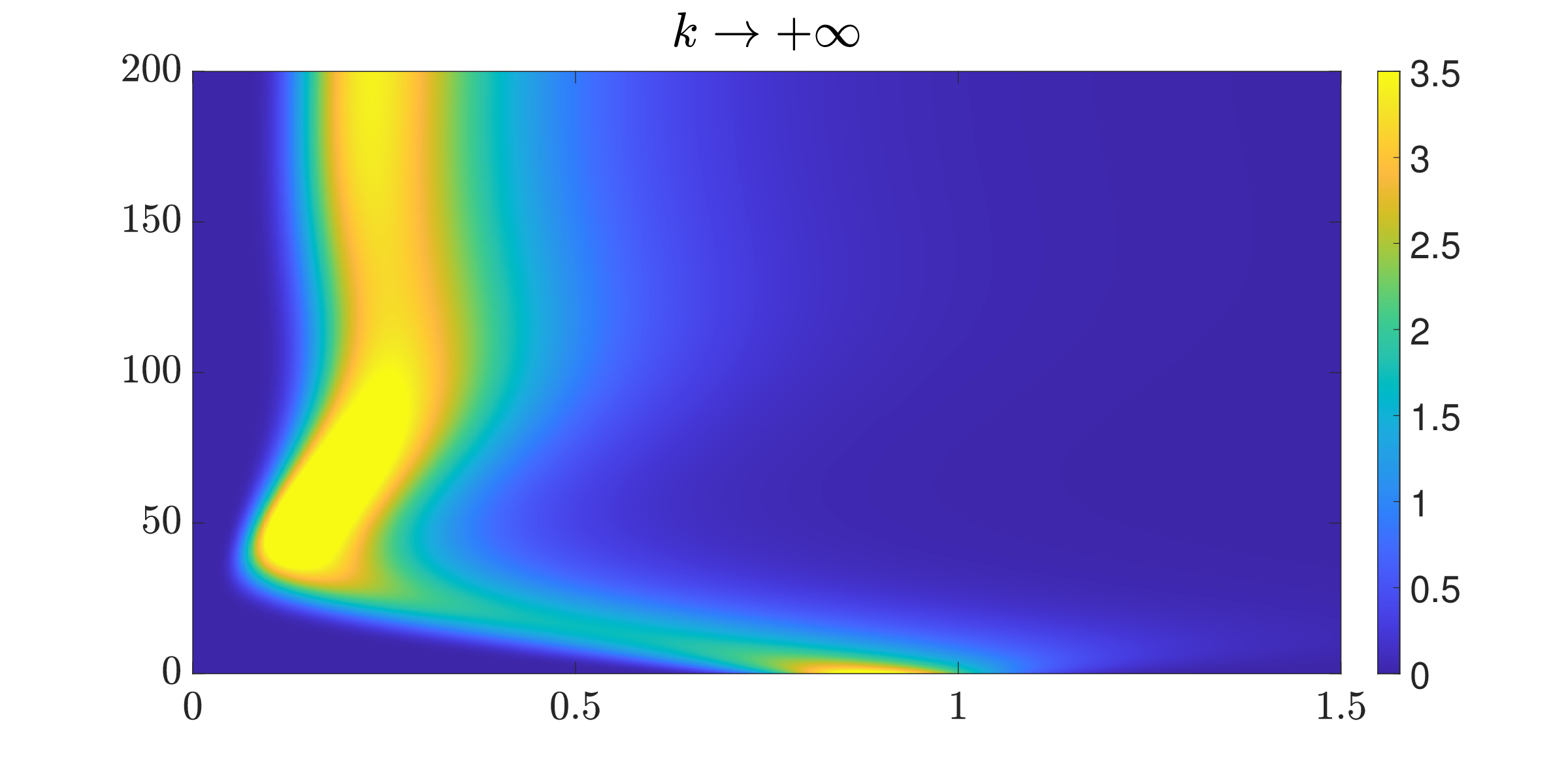}

    \vspace{0.3cm}

    \includegraphics[width=0.32\textwidth]{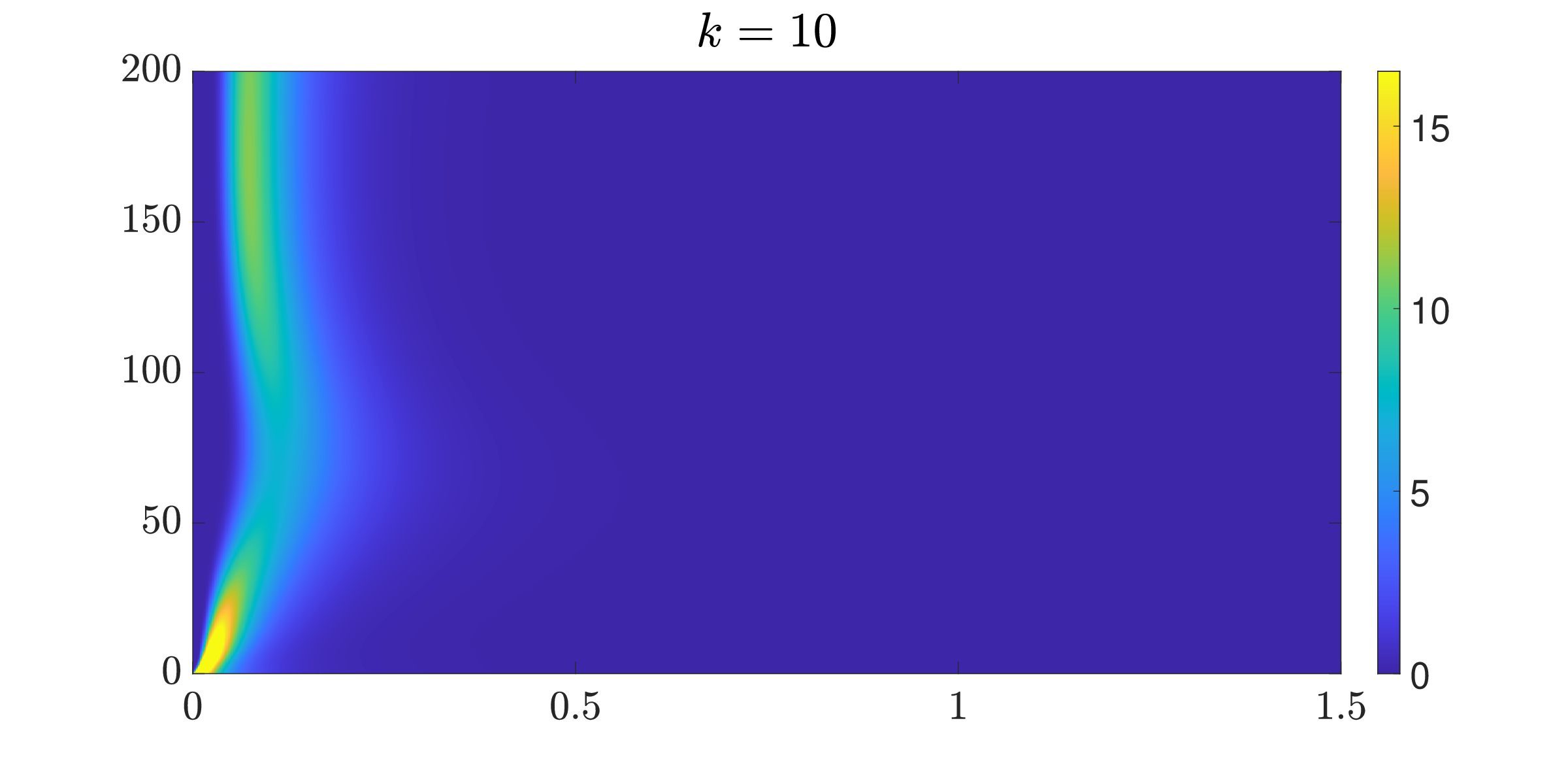}
    \hfill
    \includegraphics[width=0.32\textwidth]{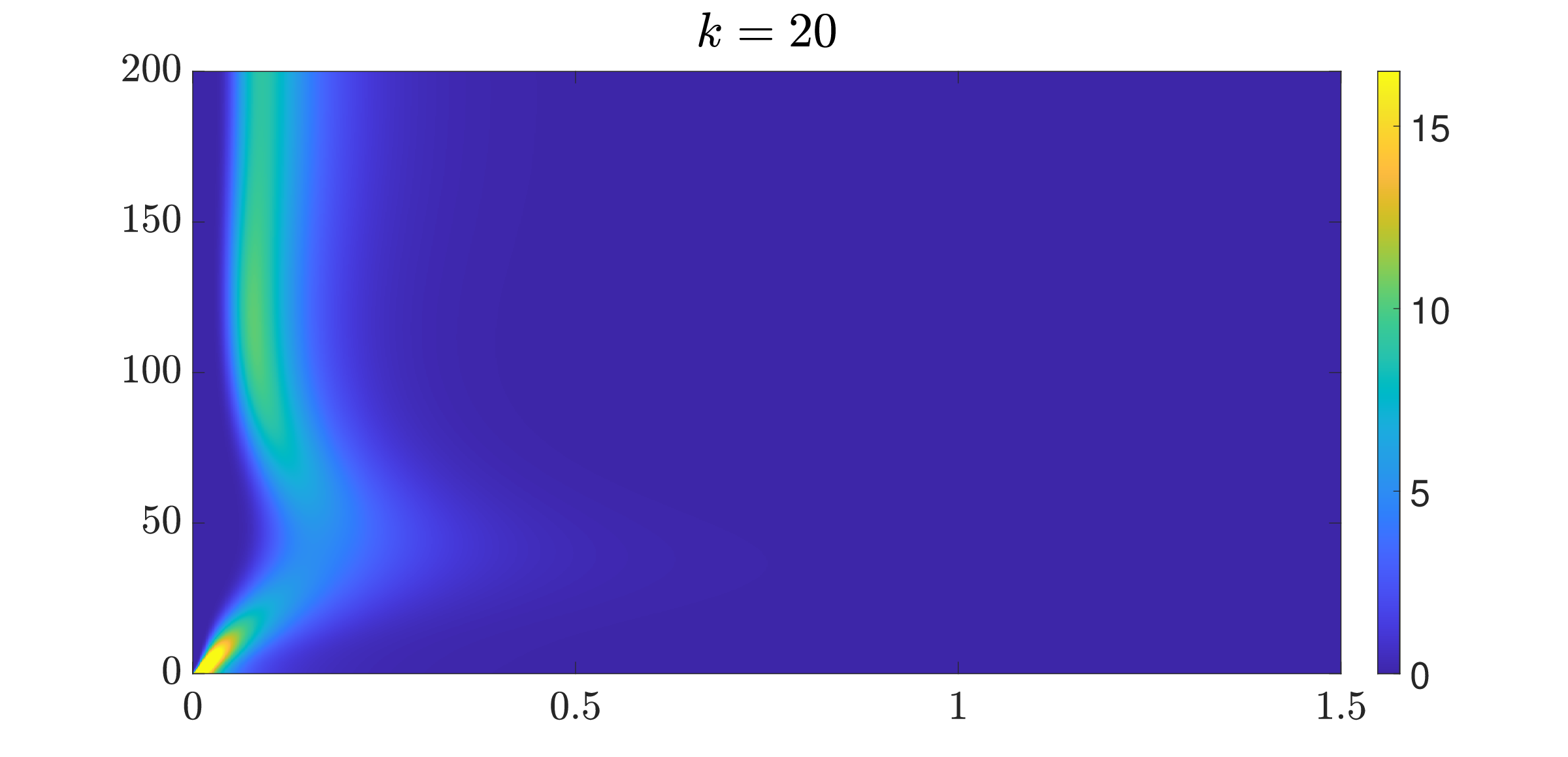}
    \hfill
    \includegraphics[width=0.32\textwidth]{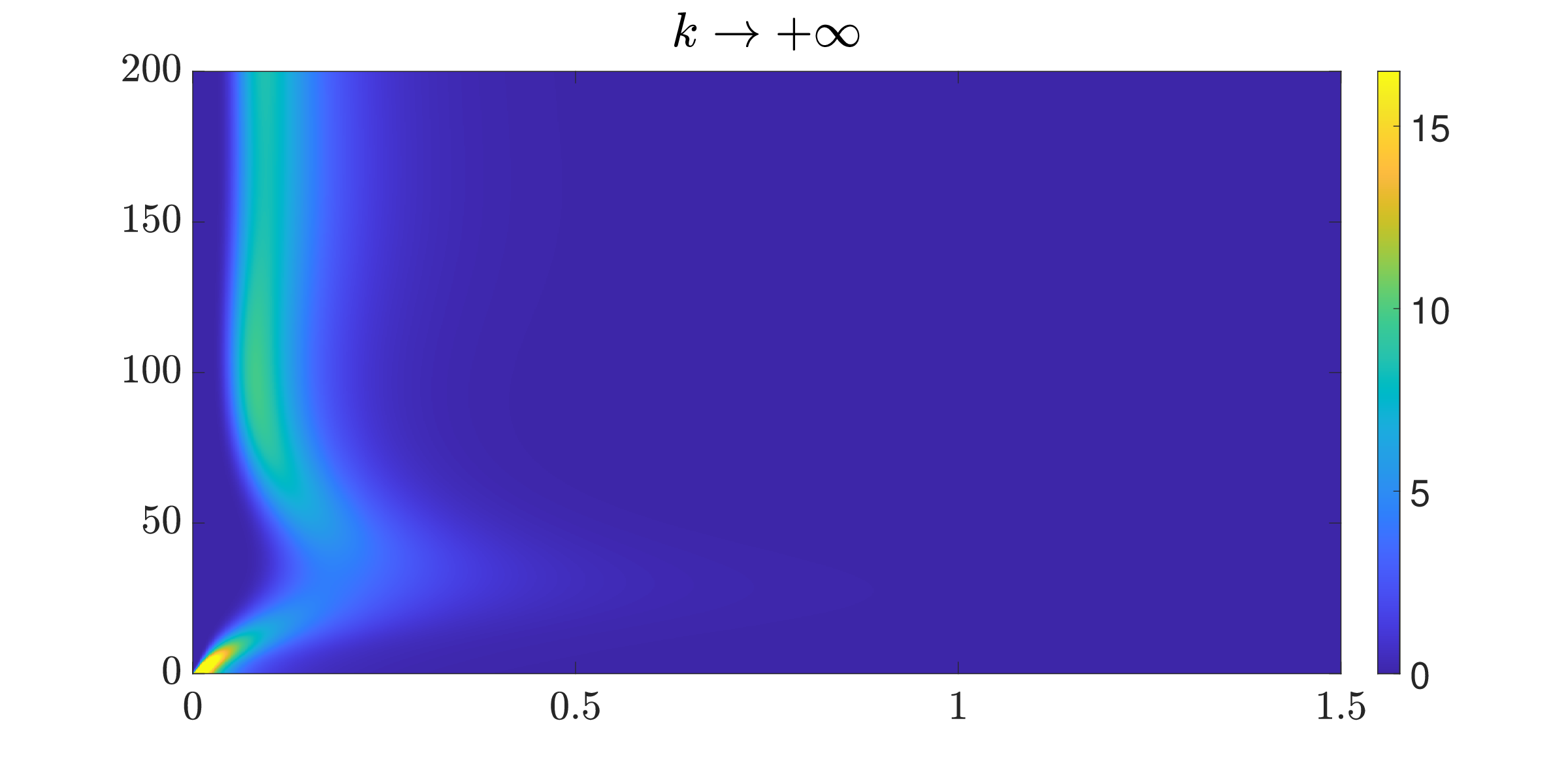}

    \vspace{0.3cm}

    \includegraphics[width=0.32\textwidth]{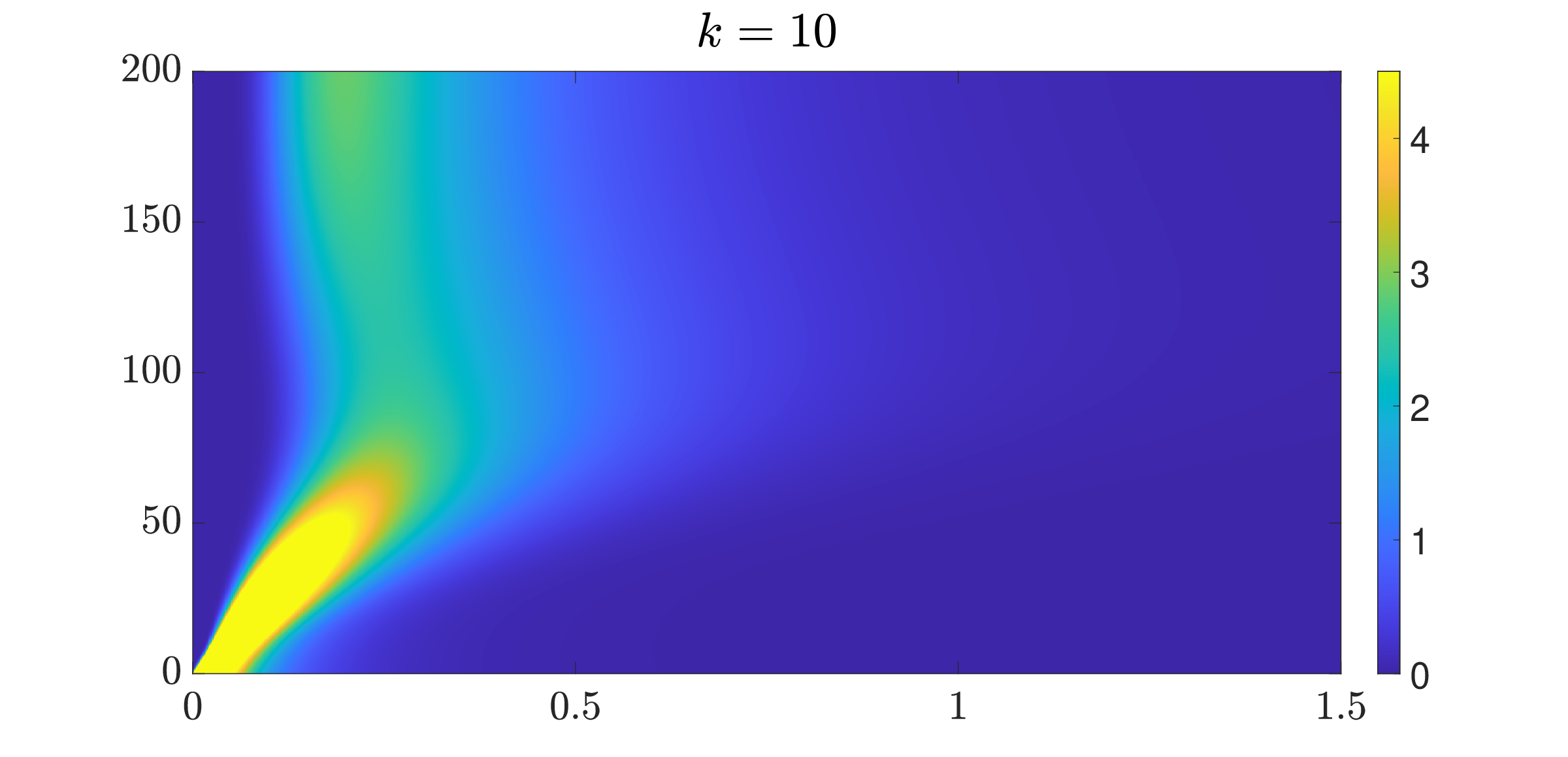}
    \hfill
    \includegraphics[width=0.32\textwidth]{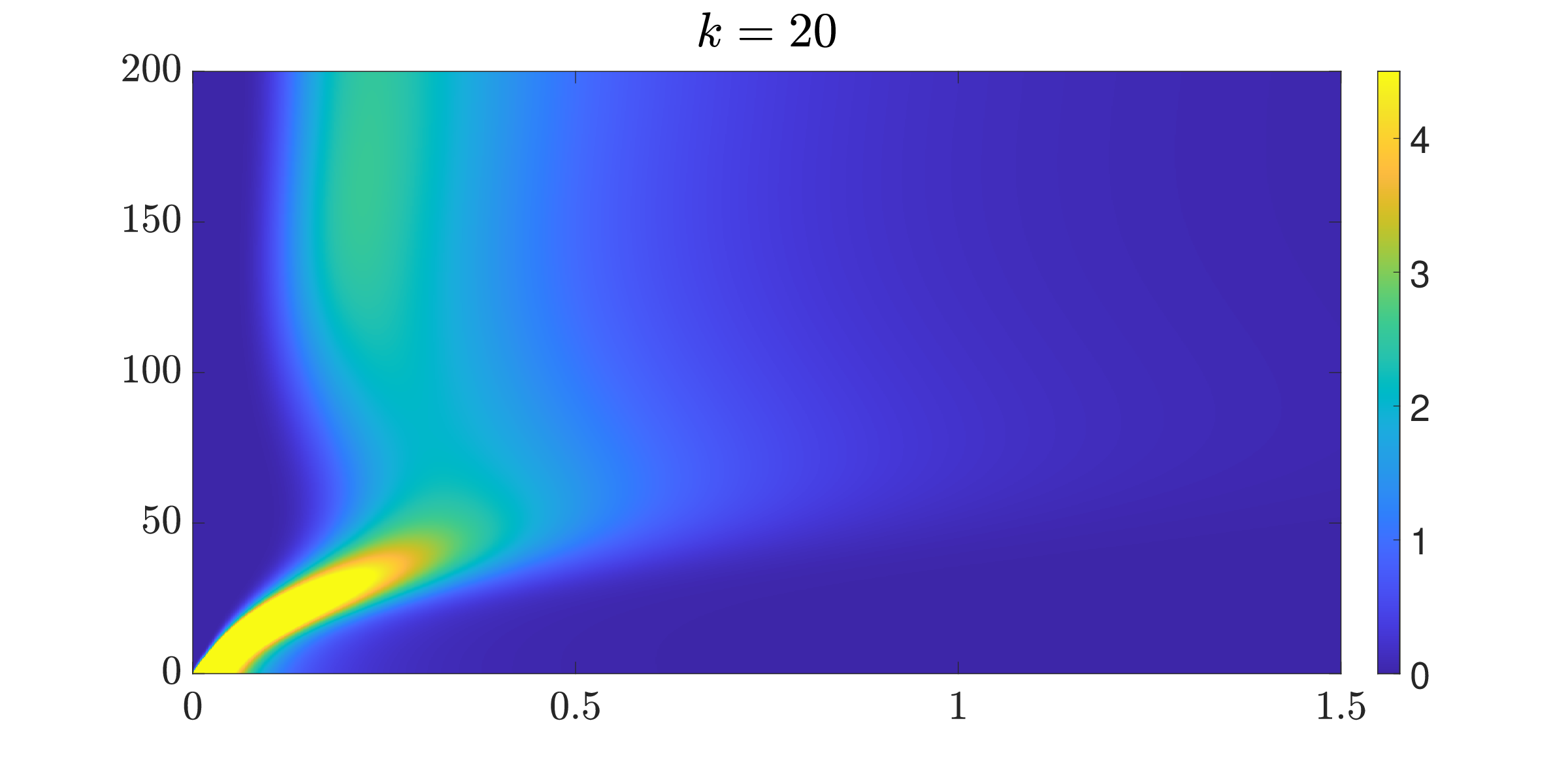}
    \hfill
    \includegraphics[width=0.32\textwidth]{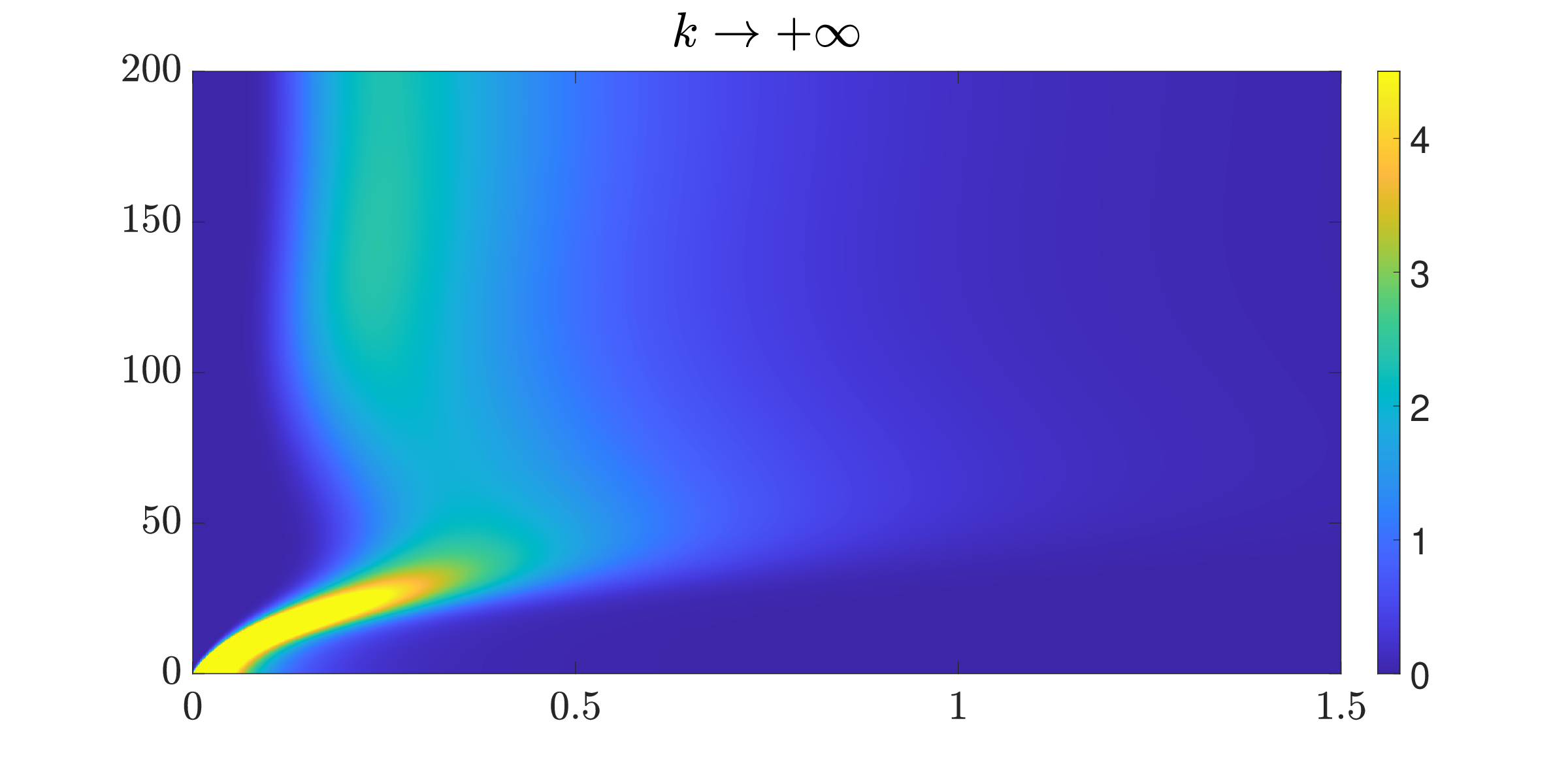}

    \caption{\textbf{Test II}. Evolution in the $(x,t)-$plane of the solutions $f_K(x,t)$ of the
    Fokker--Planck system for susceptible (top), infectious
    (middle), and recovered (bottom) individuals for three
    different values of the parameter $k$, namely $k=10$ (left), $k=20$ (middle),
    and $k\rightarrow +\infty$ (right). The control is assumed to be time-dependent ($\delta=m_S$).}
    \label{fig:FP_xt_deltamS_theta_2p0}
\end{figure}

\subsection{Case III: COVID-19 Pandemic in Italy}\label{sect:caseIII}

In this section, we assess the modelling framework introduced in the previous sections by applying it to the COVID-19 epidemic in Italy and evaluating its ability to reproduce the observed epidemiological data \cite{dpc_covid19}. As clearly illustrated in Figure \ref{fig:mappe_italia}, the spatial distribution of viral transmission and incidence exhibited substantial regional heterogeneity from the very early stages of the epidemic. This heterogeneity was evident both during the pre-lockdown phase (24 February–8 March, first row) and throughout the lockdown period (9 March–4 May, second and third rows), during which restrictive measures were implemented with the aim of controlling the spread of the infection.\\
\begin{figure}[!htbp]
    \centering

    \includegraphics[width=0.28\linewidth]{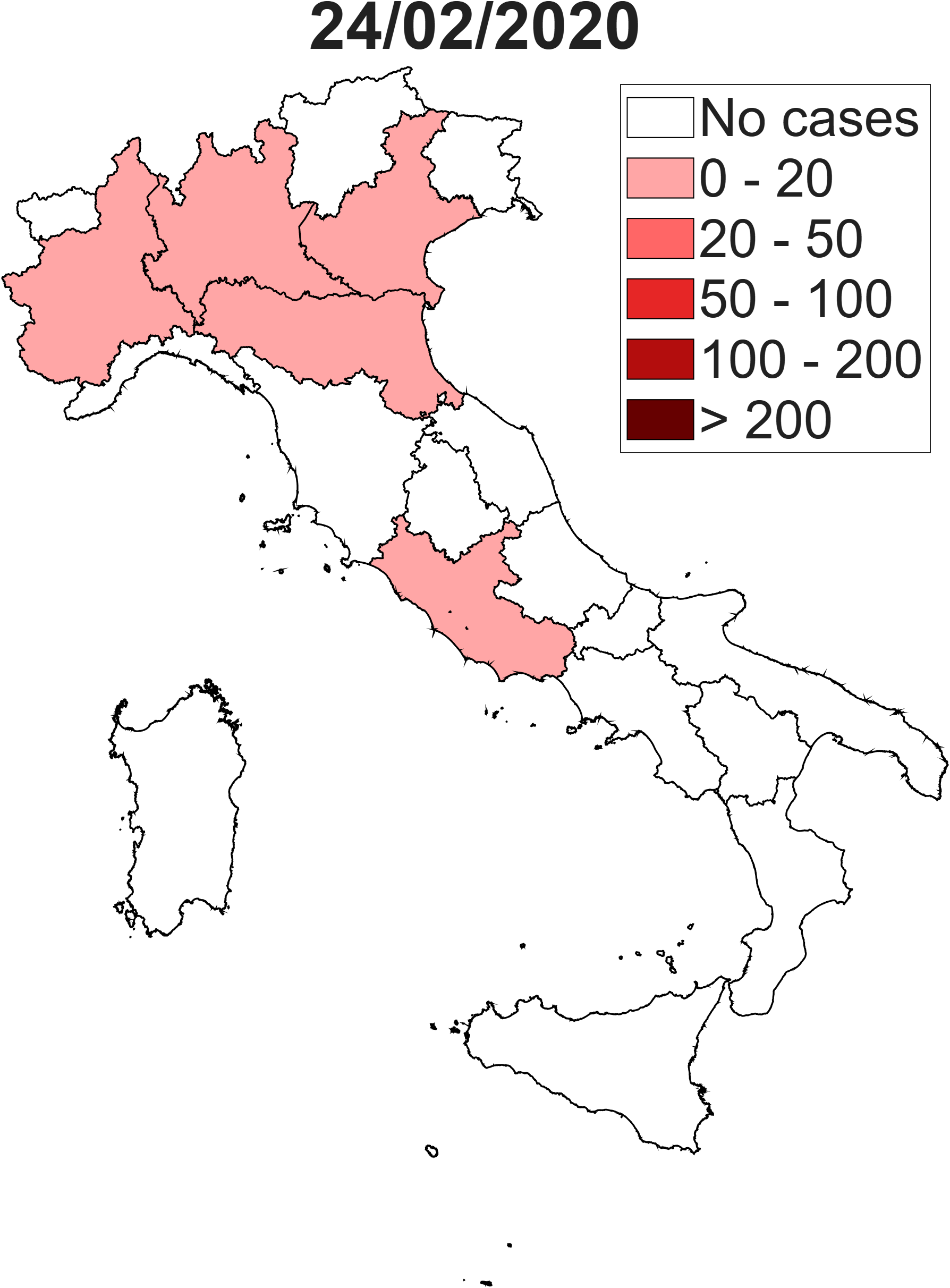}
    \hfill
    \includegraphics[width=0.28\linewidth]{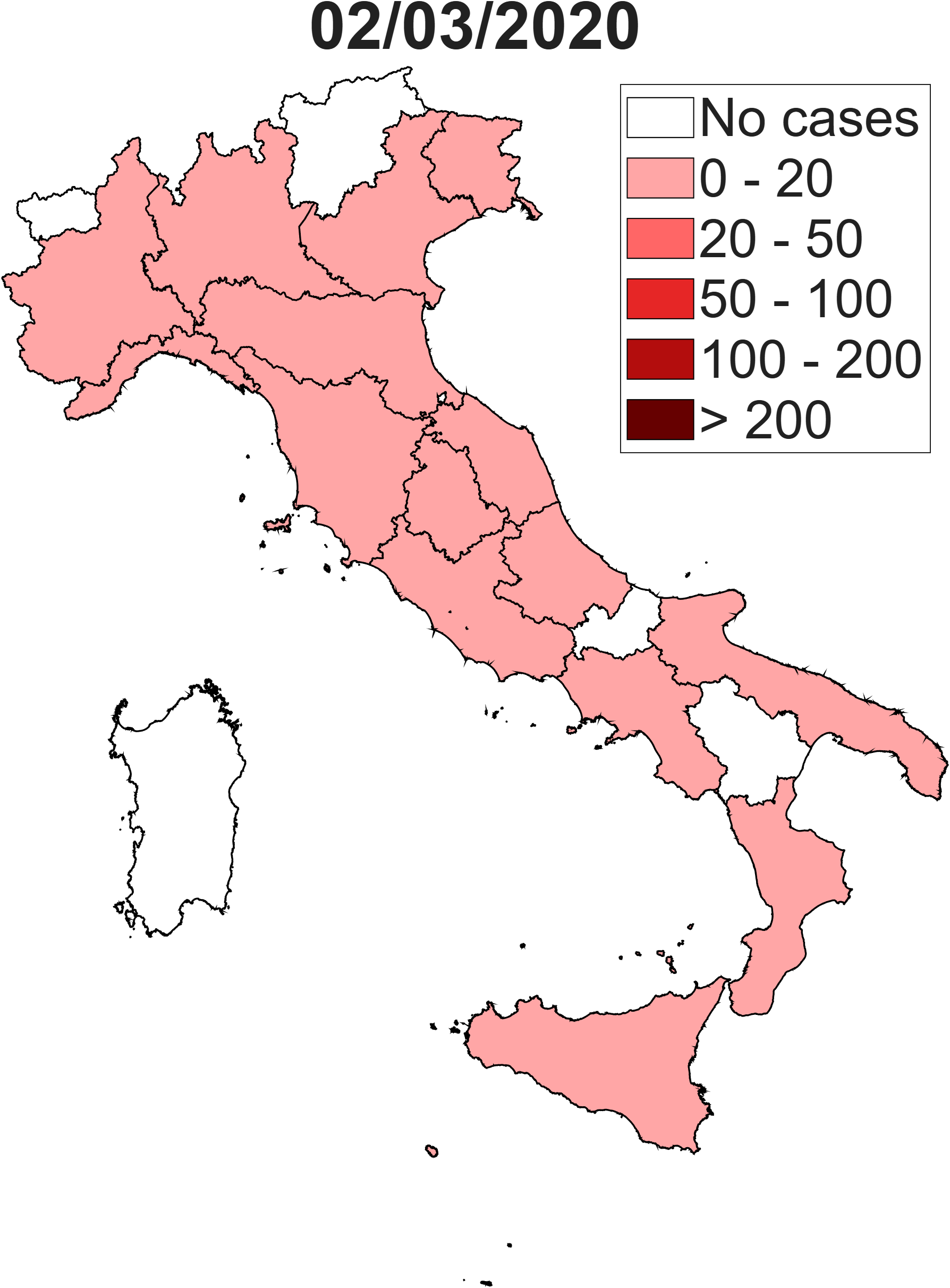}
    \hfill
    \includegraphics[width=0.28\linewidth]{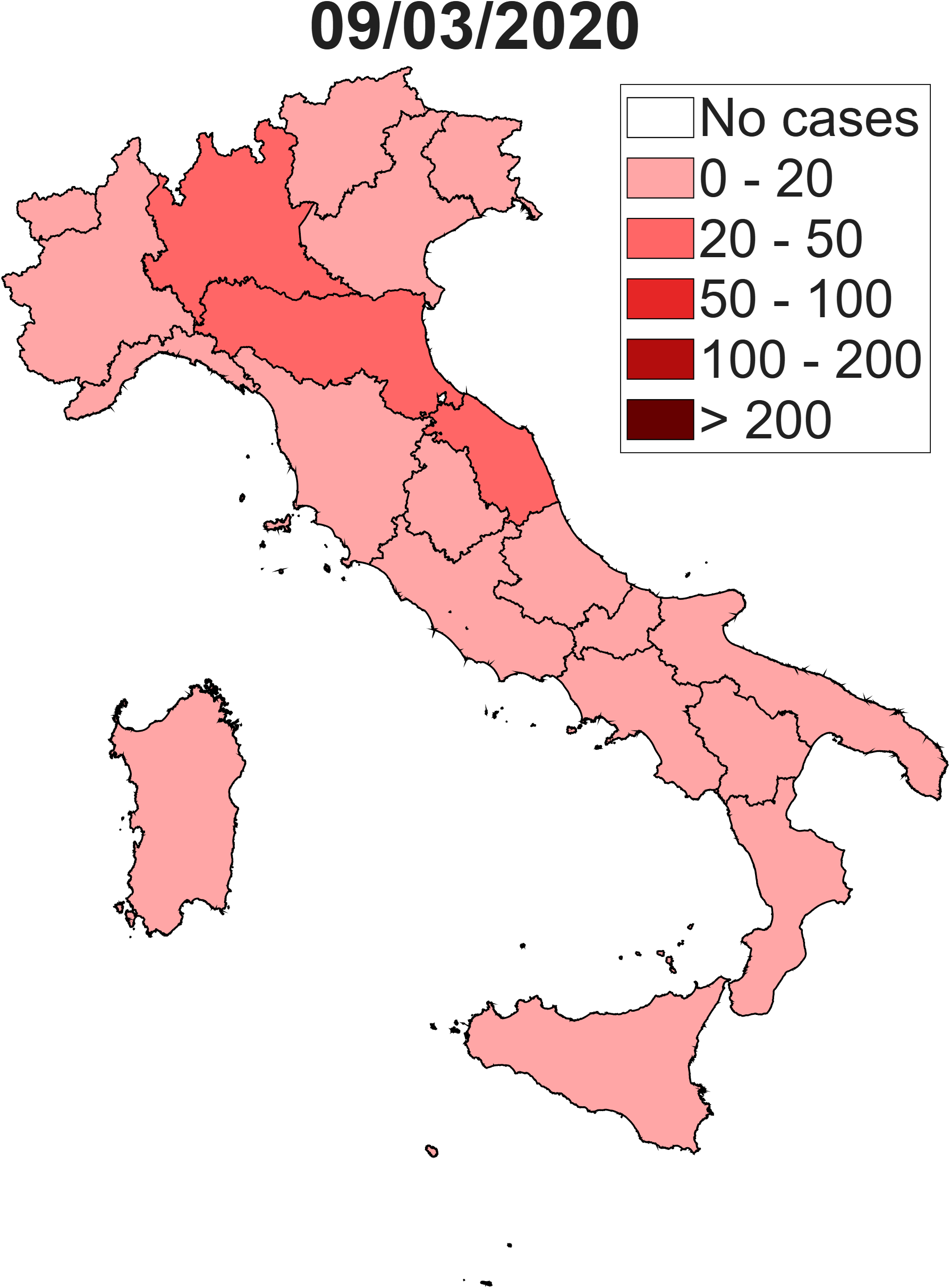}\\[0.4cm]

    \includegraphics[width=0.28\linewidth]{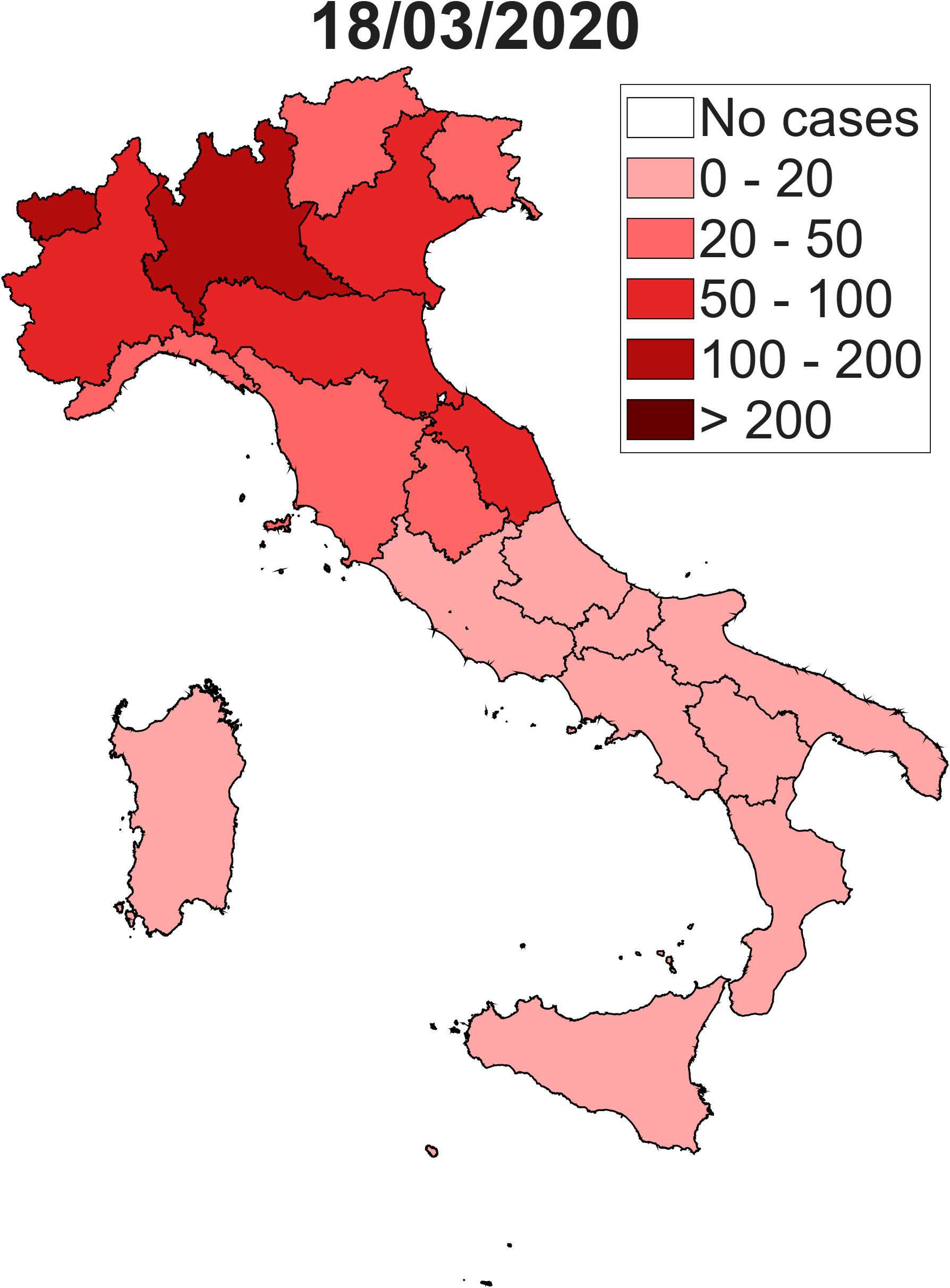}
    \hfill
    \includegraphics[width=0.28\linewidth]{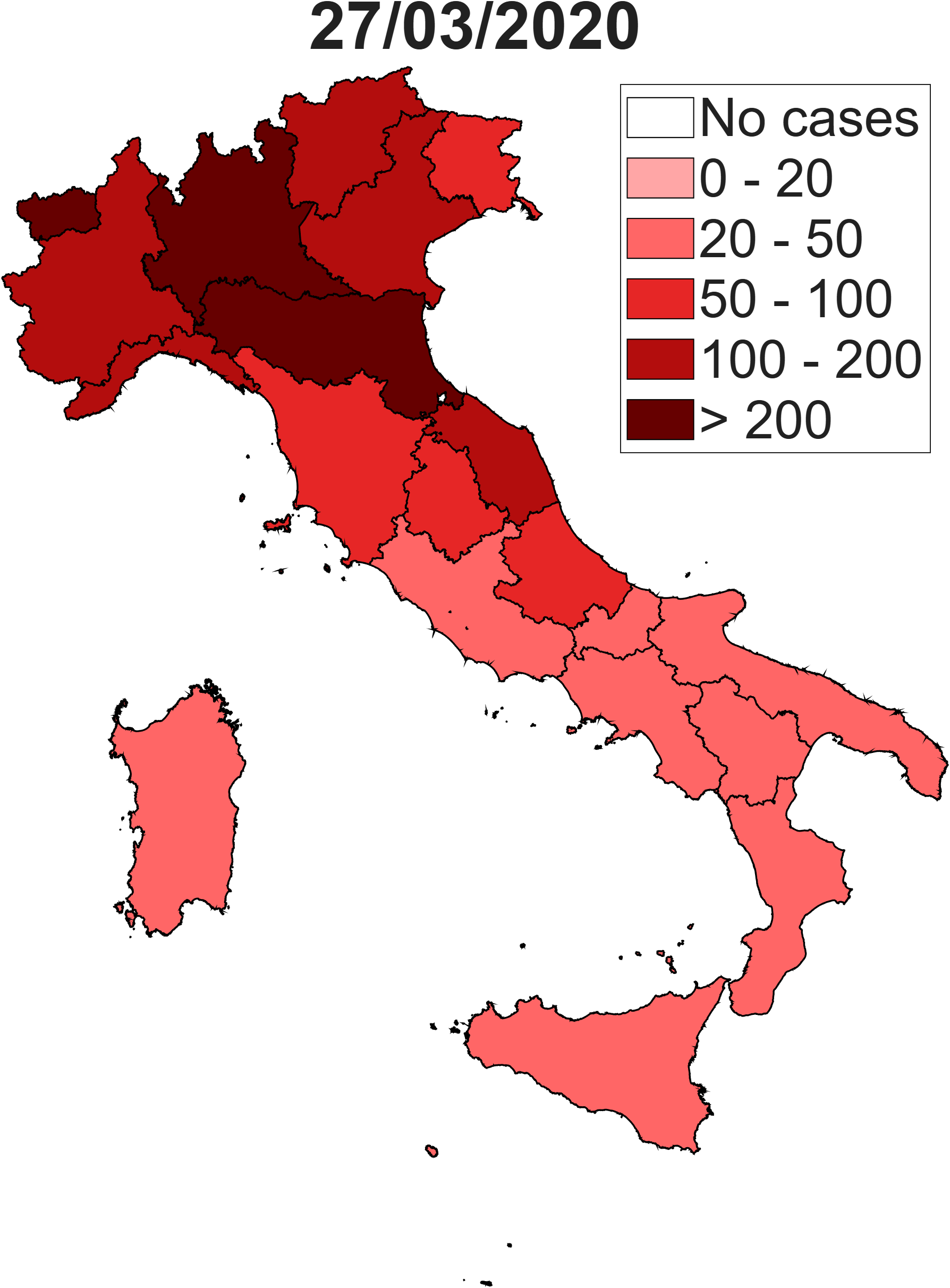}
    \hfill
    \includegraphics[width=0.28\linewidth]{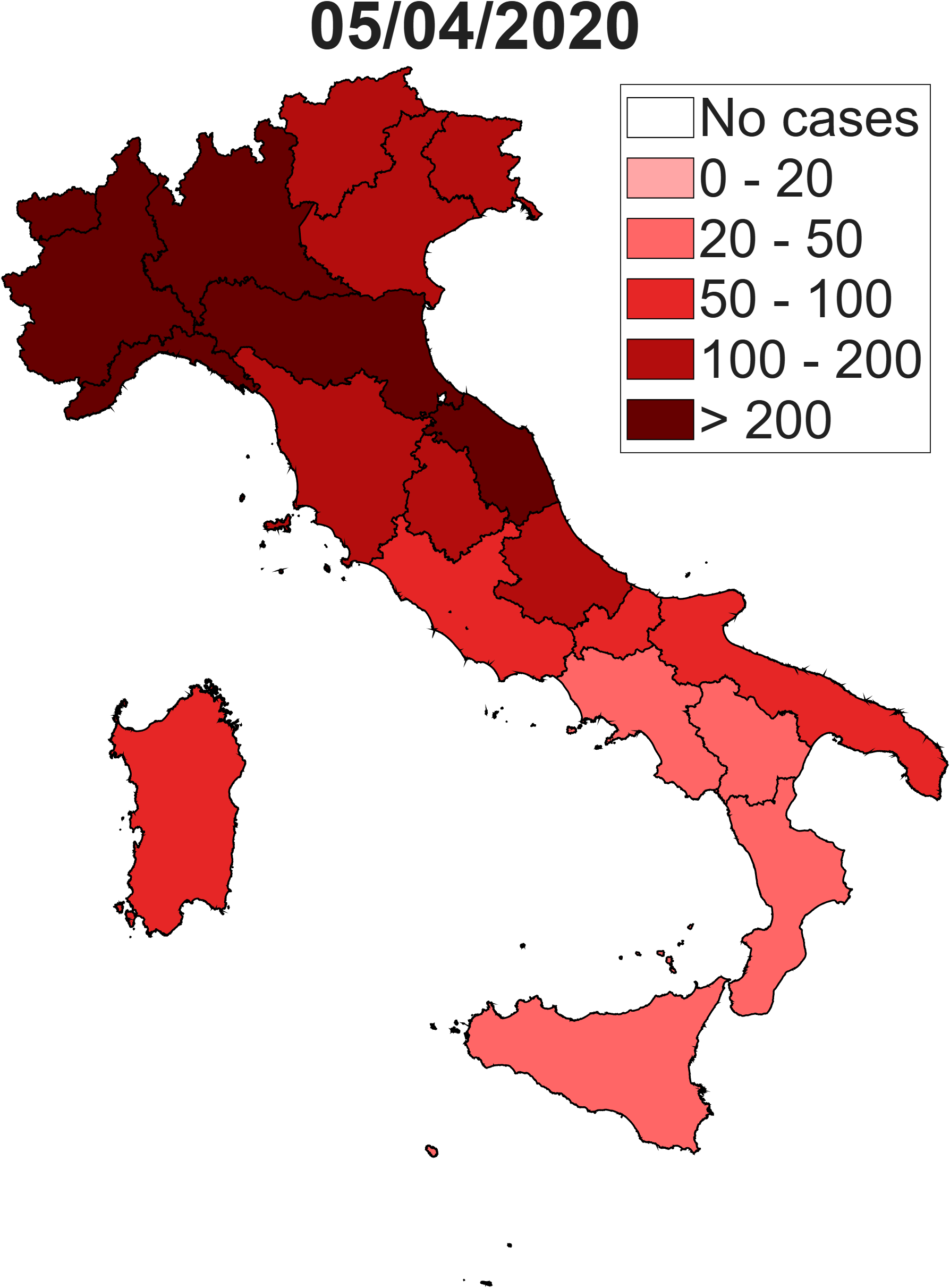}\\[0.4cm]

    \includegraphics[width=0.28\linewidth]{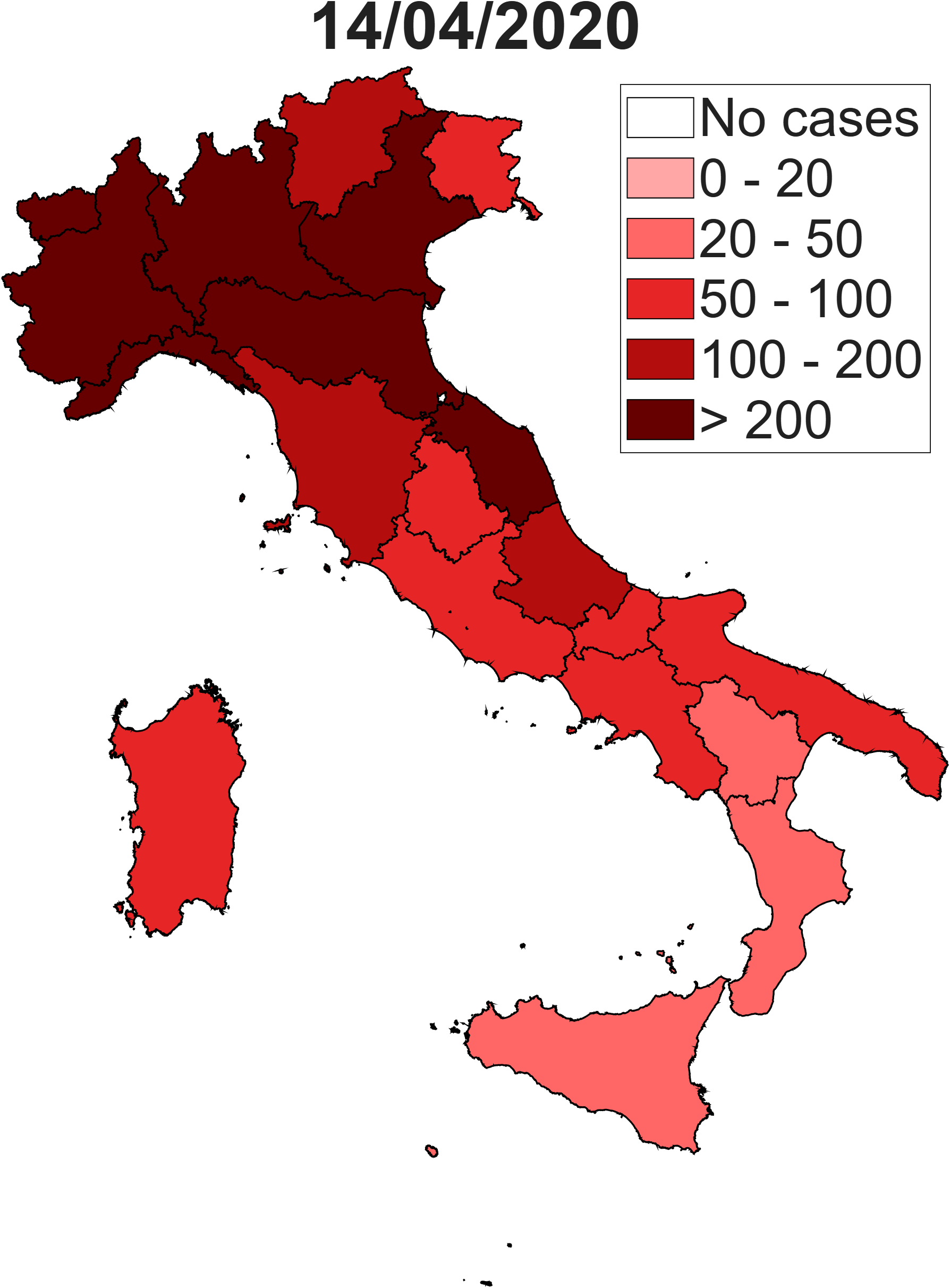}
    \hfill
    \includegraphics[width=0.28\linewidth]{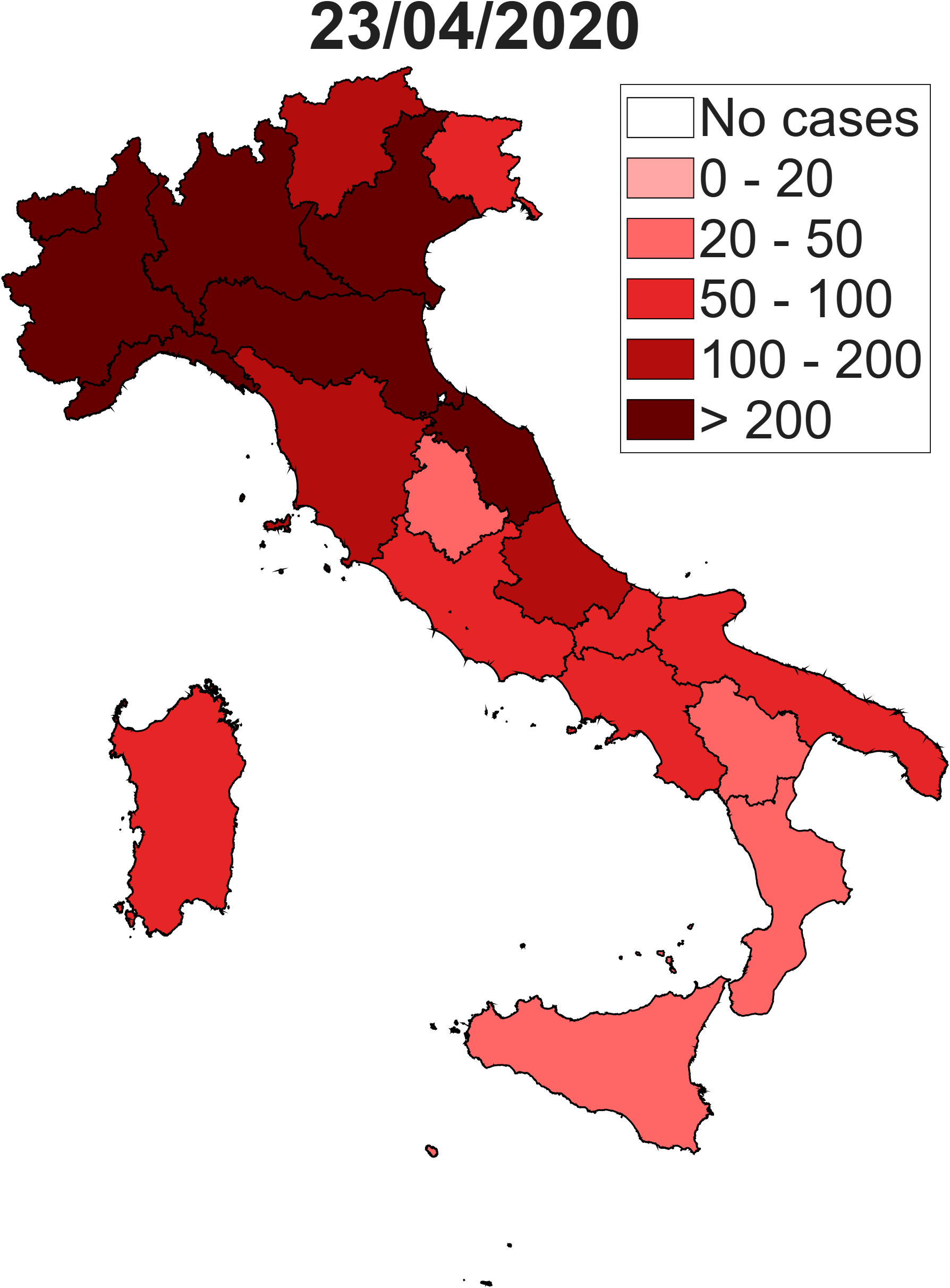}
    \hfill
    \includegraphics[width=0.28\linewidth]{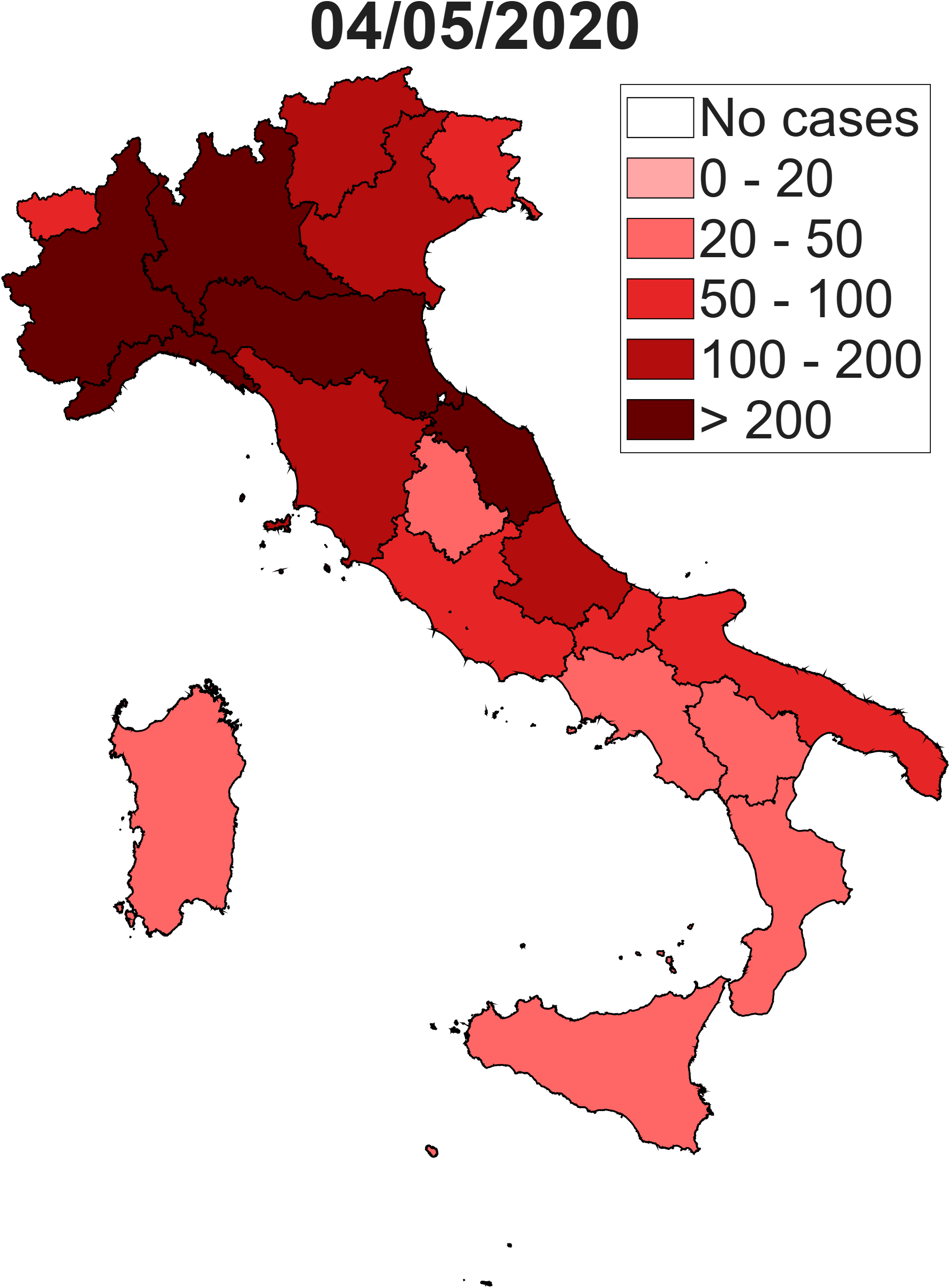}

    \caption{\textbf{Test III}. Regional COVID-19 incidence rates per 100,000 inhabitants across Italy from 28 February to 4 May 2020. Incidence levels are represented using a red colour gradient, ranging from light red (0–20 cases per 100,000 inhabitants) to dark red (more than 200 cases per 100,000 inhabitants), while white indicates regions with no reported cases. The third panel in the first row corresponds to the date on which lockdown measures came into effect, whereas the final panel depicts the epidemiological situation on the day preceding the first easing of restrictions.}
    \label{fig:mappe_italia}
\end{figure}
We begin by considering the pre-lockdown data, spanning the period from 24 February to 8 March 2020, to estimate the infection-related parameters, namely the infection rate $\beta$ and the recovery rate $\gamma$, together with the parameter $\theta$, which accounts for the availability of medical treatments. More specifically, the parameter values are determined by minimizing the relative errors 
$$e_\ell=\dfrac{\norm{y_\ell-\hat{y}_\ell}}{\hat{y}_\ell}$$
where $y_\ell$ represents the value of the $\ell-$th macroscopic variable predictded by the model ($y_\ell=m_\ell,V_\ell$, $\ell=S,I,R$) and $\hat{y}_\ell$ is the corresponding observed value. The nonlinear least-squares minimization is performed over the variables whose dynamics are directly influenced by these parameters.\\
\begin{figure}
    \centering
    \includegraphics[width=\textwidth]{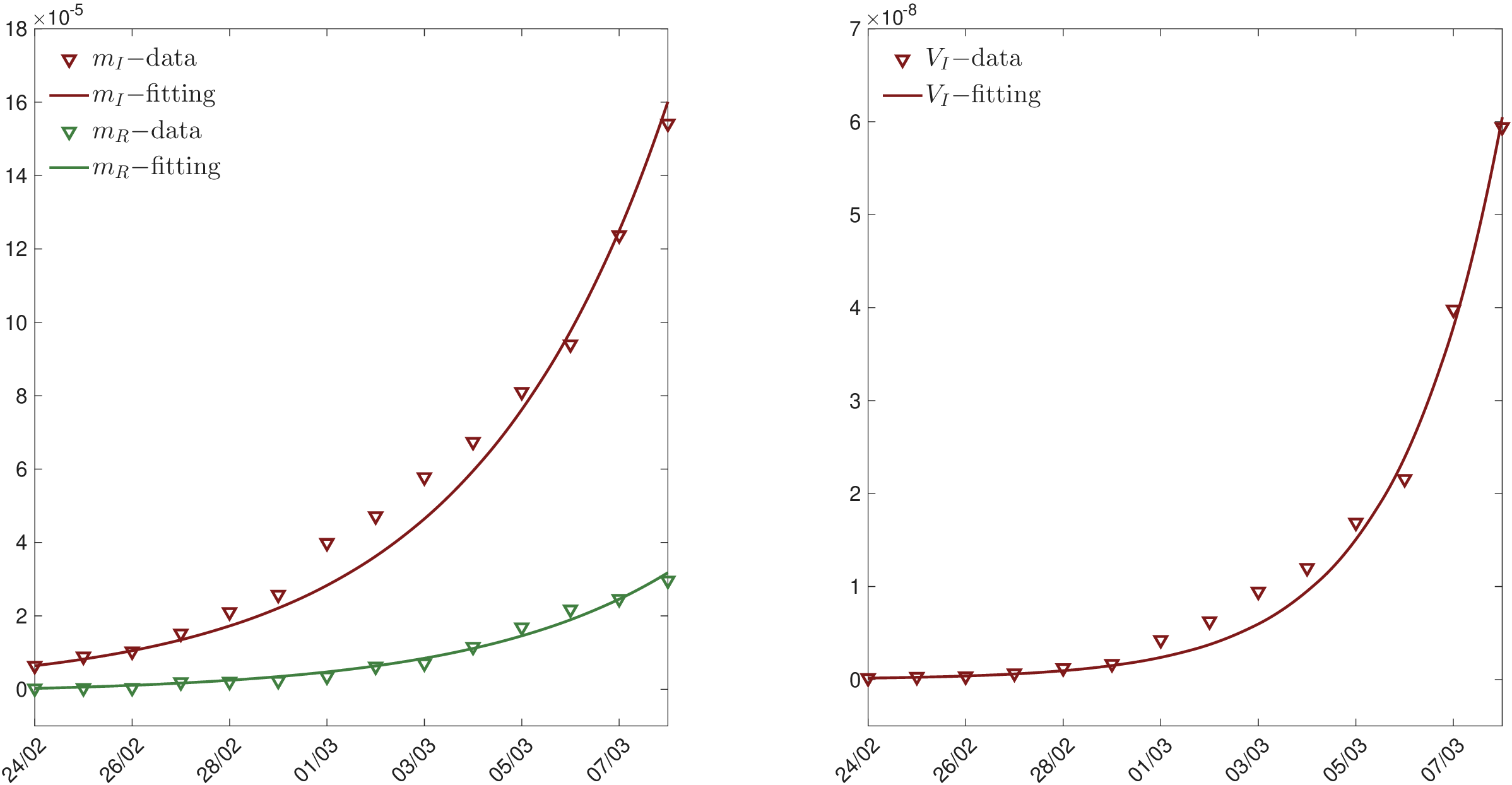}
    \caption{\textbf{Test III}. Comparison between the observed data and the corresponding model fits for the mean numbers of infected and recovered individuals (left panel) and the variance of the number of infected individuals (right panel) over the period 24 February–8 March 2020, preceding the implementation of lockdown measures.}
    \label{fig:fitting_pre}
\end{figure}
A comparison between the observed data and the corresponding predicted fitting curves is presented in Figure \ref{fig:fitting_pre}. Specifically, the left panel shows the time evolution of the mean numbers of infected and recovered individuals, while the right panel displays the variance of the infected population. Note that the susceptible population is fitted implicitly through the conservation. The temporal evolution of these variables is explicitly affected by the infection and recovery rates, as well as by the parameter $\theta$, which quantifies the availability of resources. The optimal estimates of these parameters, obtained through the fitting procedure, are reported in Table \ref{tab:parameters}.\\
\begin{table}[htbp]
    \centering
    \begin{tabular}{|c|c|}
        \hline
        Infection rate $\beta$ & \quad 0.2971\quad\quad\\
        \hline
        Recovery rate $\gamma$ & \quad 0.0506\quad\quad\\
        \hline
        Recovery time $1/\gamma$ & \quad $\sim 20$ days\quad\quad\\
        \hline
        Resources parameter $\theta$ & \quad 1.7512\quad\quad\\
        \hline
    \end{tabular}
    \caption{\textbf{Test III}. Parameter estimates for the infection rate $\beta$, recovery rate $\gamma$, and resource parameter $\theta$, obtained through data fitting over the period 24 February–8 March 2020.}
    \label{tab:parameters}
\end{table}
Beyond characterizing the average behavior of the infected population, the estimated parameters also make it possible to define a reasonable confidence band around the mean, extending at most one standard deviation above and below it. As illustrated in Figure \ref{fig:regional_trends}, this band encompasses the average infection trajectories observed across all regions.\\
\begin{figure}
    \centering
    \includegraphics[width=\textwidth]{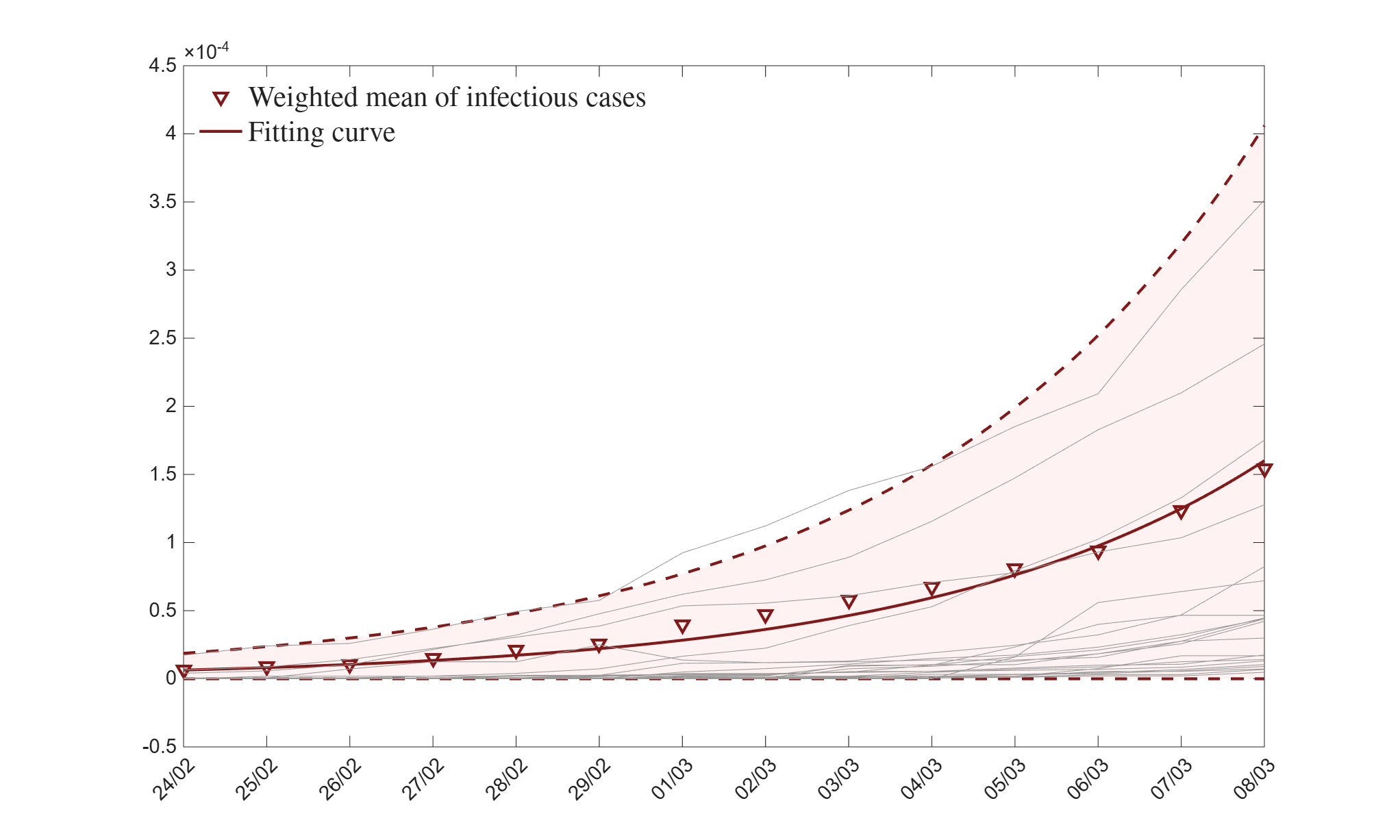}
    \caption{\textbf{Test III}. Comparison of the average trend of the infected individuals with regional trends over the period 24/02/2020–08/03/2020. At each time point, the shaded area individuates an interval centered on the mean and extending at most one standard deviation above and below it. The gray lines, all of which lie within this band, represent the individual regional trends in the number of infections.}
    \label{fig:regional_trends}
\end{figure}
We now turn to the lockdown phase and estimate the remaining parameters over the period from 9 March to 4 May 2020, adopting $\delta(t)=m_S(t)$; different choices of $\delta$ remain possible.\\
In order to better account for the heterogeneity in the spread of the epidemic at any time, and hence to more accurately capture the variability arising within the infectious compartment, we allow the parameters $\sigma_S$ and $\sigma_I$ to vary over time. Similarly, the control parameter $k$ is also considered as time-dependent, thus introducing an adaptive control mechanism; it is worth underlying that introducing a time dependence in these parameters does not affect the validity of the previous derivation, while allowing the resulting models to more accurately capture the dynamics of real-world scenarios.\\
The daily estimates of these parameters are obtained by solving a minimization problem analogous to the one described above, using a one-week sliding time window centered on each day under consideration. The resulting parameter estimates are shown in Figure \ref{fig:parameter_fitting}.\\
\begin{figure}
    \centering
    \includegraphics[width=\textwidth]{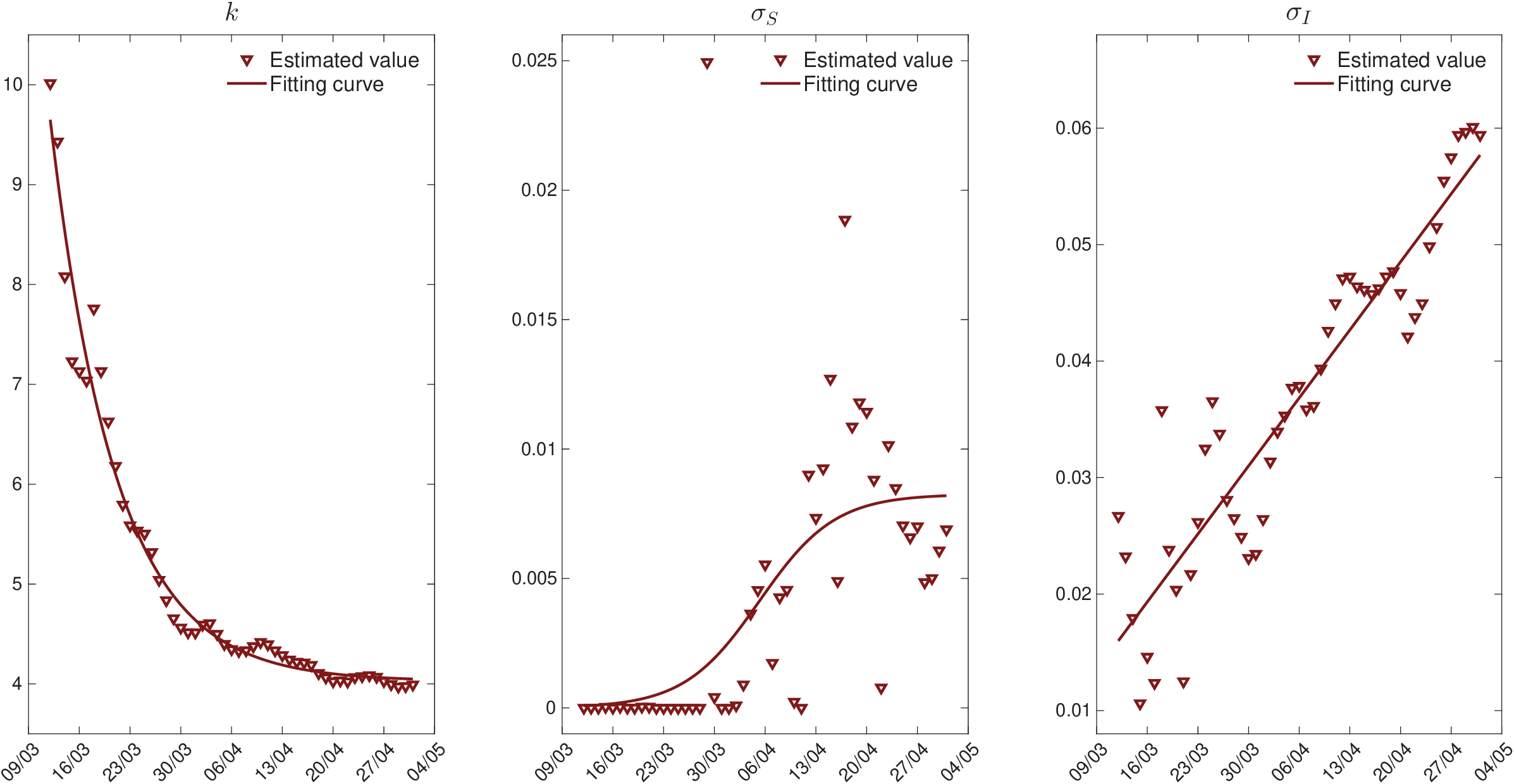}
    \caption{\textbf{Test III}. Estimates of the control parameter $k$ and the random-effect parameters $\sigma_S$ and $\sigma_I$, along with their corresponding smooth approximations, over the lockdown period (March 9 – May 4, 2020).}
    \label{fig:parameter_fitting}
\end{figure}
The parameter estimates clearly highlight the importance of adopting an adaptive control strategy and accounting for time-varying random effects to accurately capture the dynamics of the infected population, both in terms of its mean value and its variance. In particular, the parameter $k$ exhibits an exponential trend over time, resulting in a progressive reduction in the infection rate. Conversely, both $\sigma_S$ and $\sigma_I$ increase over time, with $\sigma_S$ showing particularly pronounced growth, spanning several orders of magnitude. Figure \ref{fig:parameter_fitting} also shows some possible approximations of the estimated parameters using smooth time-dependent functions; more precisely
$$k(t) \simeq a_1+b_1\exp(-c_1\,t)\,,\quad\sigma_S \simeq \dfrac{a_2}{1+\exp(-b_2(t-c_2))}\,,\quad\sigma_I \simeq a_3+b_3\,t\,,$$
where $a_1=4.0267$, $b_1=8.7581$, $c_1=0.1108$, $a_2=0.0083$, $b_2=0.1921$, $c_2=28.2126$, $a_3=0.0127$, $b_3=8.3385e-04$.\\
Figure shows the temporal evolution of the mean and variance of the simulated infected population, obtained using both the estimated values of the parameters and their smooth approximations; the resulting simulations exhibit good agreement with the observed data.

\begin{figure}[!h]
    \centering
    \includegraphics[width=\textwidth]{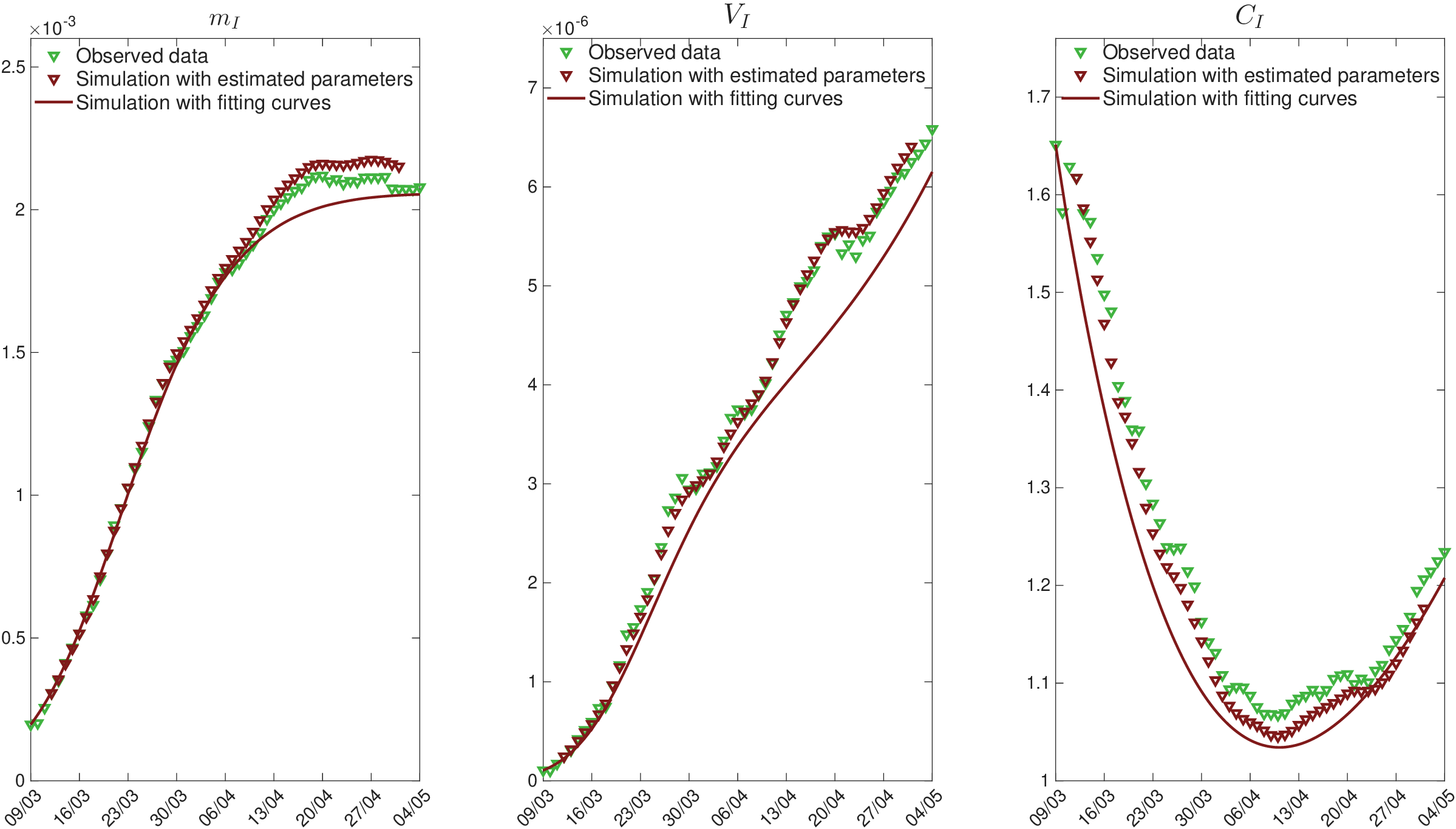}
    \caption{Comparison between observed data and time evolution of the mean, variance and coefficient of variation of the infected population, simulated using both the estimated values of the parameters and their smooth approximations, over the lockdown period (March 9 – May 4, 2020).}
    \label{fig:simulation_lockdown}
\end{figure}

\section*{Conclusions and Perspectives}

In this work, we introduced a control framework for the kinetic SIR-type model
recently proposed in \cite{10.1098/rspa.2025.0633}, where the control acts directly on the
individual-based interactions driving disease transmission. The
control is designed so that the time--evolution of the mean values of the densities $f_J(x,t)$, $J\in \mathcal C$, reproduces a controlled kinetic SIR-type system. In particular, setting
$\delta(t)=m_S(t)$ recovers, at the observable level, the
classes of instantaneous feedback controls derived in \cite{albi2021control}. In a suitable parameter regime, the controlled kinetic model reduces to system \eqref{FP1}--\eqref{FP3} of Fokker--Planck equations with control-modified drift
terms. Because the coefficients depend on the
compartments only through the mean values of the evolving densities, also the moments of higher  order $k\in \N$, with $k \ge 2$, evolve in
closed form, the quasi-equilibria turn out to be inverse Gamma densities, and the  (unique)
solutions to the initial value problem converge to the corresponding equilibria in the homogeneous
Sobolev norm $\dot H^{-p}$ with $\frac{1}{2}<p<1$.

The main takeaway of the analysis of system \eqref{FP1}--\eqref{FP3} is that an individual-based control shapes
the entire statistical distribution of the compartments, rather than only their
mean behaviour. Although the control always lowers the mean number of infectious
individuals and the basic reproduction number, its effect on the dispersion
of the infectious population can be ineffective in several cases. For a constant control, the
condition $1-\delta\theta>0$ (that is, a strategy compatible with available
healthcare resources) guarantees a simultaneous reduction in the variance
of the infectious compartment, making anomalous
deviations from the mean less likely. When this condition is
violated, a lower mean can coexist with larger variance and
higher skewness for every admissible penalisation $k>0$. For the
state-dependent target $\delta(t)=m_S(t)$, the dynamics are richer: depending on
$k$, the system can exhibit disease extinction, a controlled endemic state, or
bistability, where initial conditions select the asymptotic regime. In
all cases, stricter controls mitigate the epidemic peak at the cost of
slower convergence to equilibrium and a longer transient phase.

Calibration to the first wave of COVID-19 in Italy shows that the model
reproduces both the mean and the variance of the infectious population. In the
pre-lockdown phase, the heterogeneity around the mean
captures all regional trajectories. During the lockdown, the estimated
penalisation decreases (corresponding to
progressively more stringent control) whereas the diffusion coefficients increase, pointing to growing
heterogeneity in how individuals respond to containment measures.

Several extensions of this approach are natural next steps. The control
considered here targets the global mean $m_I(t)$ of the infected population, and acts uniformly across it, whereas the data in Figure~\ref{fig:mappe_italia} highlight strong
regional heterogeneity in transmission from the earliest stages of the
epidemic. A clear direction is therefore to design controls that better account for
local heterogeneity. Moreover, because
for inverse Gamma quasi-equilibria both the coefficient of variation and the
Gini index depend solely on the shape parameter, it appears natural to formulate controls
that explicitly target a heterogeneity index rather than the mean alone, for
instance by penalising deviations of the second moment or of a prescribed shape
parameter in the cost functional.

\section*{Data Availability Statement}
All data supporting the findings of this study are provided within the article.

\section*{Acknowledgements}
This work has been written within the activities of the GNFM
 group of INdAM (National Institute of High Mathematics). M.Z. acknowledges partial support
from the PRIN2022PNRR project No.P2022Z7ZAJ, European Union-NextGenerationEU. M.Z. acknowledges partial support by ICSC - Centro Nazionale di Ricerca in High Performance Computing, Big Data and Quantum Computing, funded by European Union-NextGenerationEU.

\appendix

\section{Proof of Theorem \ref{th:conv}}\label{app:A}

Proceeding as in \cite{10.1098/rspa.2025.0633,MR5097023} we have
\[
\dfrac{\partial}{\partial t}(f_S-f_S^q) = -\dfrac{\partial f_S^q}{\partial t} + \dfrac{\sigma^2_S m_I}{2} \dfrac{\partial^2}{\partial x^2}(x^2(f_S-f_S^q)) + \dfrac{\partial}{\partial x}\left[\left(\beta - \dfrac{\delta(t)}{k}\right)m_Ix - \alpha m_R (f_S-f_S^q),  \right]
\]
which reads in Fourier
\[
\begin{split}
&\dfrac{\partial (\hat f_S - \widehat{f^q_S})}{\partial t} = \\
&\quad-\dfrac{\partial \widehat{f_S^q}}{\partial t} + \dfrac{\sigma^2_S m_I}{2}\xi^2 \dfrac{\partial^2}{\partial \xi^2}(\hat{f}_S- \widehat{f_S^q})-\left(\beta - \dfrac{\delta(t)}{k} \right)m_I\xi\dfrac{\partial}{\partial \xi}(\hat{f}_S - \widehat{f_S^q}) - i\alpha m_R\xi(\hat{f}_S - \widehat{f_S^q}). 
\end{split}
\]
We find
\begin{equation}\label{eq:ineq_1}
\begin{split}
&\dfrac{d}{dt}\int_{\mathbb R}|\xi|^{-2p}|\hat{f}_S - \widehat{f_S^q}|^2d\xi \le \int_{\mathbb R}|\xi|^{-2p}\left|\dfrac{\partial \widehat{f_S^q}}{\partial t} \right| |\hat{f}_S- \widehat{f_S^q}|d\xi+ \\
& -(2p-1)m_I\left[\sigma_S^2\dfrac{3-2p}{4} + \left(\beta - \dfrac{\delta(t)}{k} \right) \right]\int_{\mathbb R}|\xi|^{-2p}|\hat{f}_S - \widehat{f_S^q}|^2 d\xi
\end{split}
\end{equation}
Beinf $f_S^q$ an inverse Gamma distribution, we have
\[
\int_{\mathbb R_+}\left|\dfrac{\partial f_S^q}{\partial t} \right|dx \le |\omega_S'(t)|B_S(t), \qquad B_S = \dfrac{\nu_S(t)}{\omega_S(t)}, 
\]
where $\nu_S,\omega_S$ have been defined in \eqref{eqqe1} and $\omega_S'$ is the derivative of $\omega_S$. For any $\alpha>0$ we can observe that $\omega_S$ is bounded and there exists a constant $D_S>0$ such that $B_S\le D_S$ for all $t\ge0$. Hence, we have
\[
\left|\dfrac{\partial \widehat{f_S^q}}{\partial t}(\xi,t) \right| \le \int_{\mathbb R_+}\left|\dfrac{\partial f_S^q(x,t)}{\partial t} \right|dx \le |\omega_S'|D_S, \qquad t\ge0. 
\]
Since $f_S,f_S^q$ are probability densities we have $\hat f_S(0,t), \widehat{f_S^q}(0,t)=1$ and therefore expanding in Taylor series we get
\[
|\hat f_S- \widehat{f_S^q}| \le|m_S + m_S^q||\xi|\le M_S |\xi|,
\]
being $M_S = \max_{t\ge0}\{m_S + m_S^q\}<+\infty$. As detailed in \cite{10.1098/rspa.2025.0633} we can find a constant $C_p>0$ such that 
\[
\int_{\mathbb R}|\xi|^{-2p}\left|\dfrac{\partial \widehat{f_S^q}}{\partial t} \right||\hat f_S - \widehat{f_S^q}|d\xi \le C_p M_S D_S|\omega_S'|\left(\int_{\mathbb R}|\xi|^{-2p}|\hat f_S - \widehat{f_S^q}| \right)^{\frac{2-2p}{3-2p}}. 
\]
Hence, setting $z_S = \int_{\mathbb R}|\xi|^{-2p}|\hat f_S - \widehat{f_S^q}|^2d\xi$, we get from \eqref{eq:ineq_1}
\[
\dfrac{d}{dt}z_S \le -(2p-1)\left(\sigma^2_S\dfrac{3-2p}{4}+\beta- \dfrac{\delta(t)}{k} \right)z_S + C_pM_SD_S|\omega_S'|z_S^{\frac{2-2p}{3-2p}}, 
\]
which yields
\[
z_S\le \left(z_S(0)^{\frac{1}{3-2p}} + \int_0^t b_S(\tau)\exp\left[\int_0^\tau a_S(s)ds\right]d\tau\right)\exp\left[ -\int_0^ta_S(\tau)d\tau\right],
\]
being 
\[
a_S(t) = \dfrac{2p-1}{3-2p}\left( \sigma^2_S \dfrac{3-2p}{4} + \beta - \frac{\delta}{k}\right)m_I, \qquad b_S = \dfrac{C_pM_S D_S |\omega_S'|}{3-2p}.
\]
We can observe that $\omega'_S$ is bounded and therefore $b_S$ is bounded as well. In addition, since $m_I$ is positive as $t\to +\infty$ the same holds for $a_S$. Thus, we get $z_S\to 0$ as $t\to +\infty$ and therefore
\begin{equation}
\label{eq:fS_asymp}
\| f_S - f_S^q\|_{\dot{H}_{-p}} \to 0, \qquad \textrm{as}\quad t\to +\infty, \qquad \dfrac{1}{2}<p<1. 
\end{equation}
Similarly, we can proceed as before to get the convergence 
\begin{equation}
\label{eq:fI_asymp}
\| f_I - f_I^q\|_{\dot{H}_{-p}} \to 0,\quad \| f_R - f_R^q\|_{\dot{H}_{-p}} \to 0 \qquad \textrm{as}\quad t\to +\infty, \qquad \dfrac{1}{2}<p<1. 
\end{equation}
To conclude we observe that 
\[
\sum_{J \in \mathcal C}\| f_J - f_J^\infty\|_{\dot{H}_{-p}} \le \sum_{J \in \mathcal C}\| f_J - f_J^q\|_{\dot{H}_{-p}}  + \sum_{J \in \mathcal C}\| f_J^q - f_J^\infty\|_{\dot{H}_{-p}}. 
\]
Then \eqref{eq:convergence_infty_L1} ensures that the second term on the right hand side vanishes asymptotically, while the first term vanishes from what we obtained in  \eqref{eq:fS_asymp}-\eqref{eq:fI_asymp}.
\bibliographystyle{plain} 
\bibliography{biblio}

\end{document}